\pdfoutput=1
\documentclass[a4paper,USenglish,cleveref,autoref,thm-restate]{lipics-v2021}

\title{A Mechanized Theory of Modularity}

\author{Jason Z. S. Hu}
  {Amazon, Seattle, WA, USA}{fdhzs2010@hotmail.com}{}{}

\authorrunning{J.\,Z.\,S. Hu}

\Copyright{Jason Z. S. Hu}



\category{}

\relatedversion{}

\nolinenumbers

\hideLIPIcs

\EventEditors{John Q. Open and Joan R. Access}
\EventNoEds{2}
\EventLongTitle{42nd Annual ACM/IEEE Symposium on Logic in Computer Science (LICS 2027)}
\EventShortTitle{LICS 2027}
\EventAcronym{LICS}
\EventYear{2027}
\EventDate{June 21--24, 2027}
\EventLocation{Montr\'eal, Canada}
\EventLogo{}
\SeriesVolume{42}
\ArticleNo{23}

\usepackage{booktabs}
\usepackage{amsmath}

\usepackage{amssymb}
\usepackage{tikz-cd}
\usepackage{ifthen}
\usepackage{xspace}
\usepackage{xparse}
\usepackage{xstring}
\usepackage{mathpartir}
\usepackage{cleveref}
\usepackage{enumitem}
\usepackage{stmaryrd}
\usepackage{multicol}
\usepackage{tikz-cd}
\usepackage{mathtools}
\usepackage{stackengine}
\usepackage{scalerel}
\usepackage{wasysym}
\makeatletter
\@ifclassloaded{lipics-v2021}{}{\usepackage{fontawesome}}
\makeatother
\usepackage{xcolor}
\usepackage{tcolorbox}
\usepackage{accents}
\usepackage{ulem}
\usepackage[frozencache,cachedir=_minted]{minted}
\usepackage{multirow}
\usepackage{array,longtable}
\usepackage{turnstile}

\usetikzlibrary{matrix}
\usetikzlibrary{calc}
\usetikzlibrary{positioning}
\usetikzlibrary{decorations.pathreplacing}


\DeclareFontFamily{OT1}{pzc}{}
\DeclareFontShape{OT1}{pzc}{m}{it}{<-> s * [1.10] pzcmi7t}{}
\DeclareMathAlphabet{\mathpzc}{OT1}{pzc}{m}{it}

\crefname{figure}{fig.}{fig.}
\Crefname{figure}{Fig.}{Fig.}
\Crefname{section}{Sec.}{Sec.}

\definecolor{light-gray}{gray}{0.85}

\allowdisplaybreaks

\DeclareUnicodeCharacter{21D2}{$\Rightarrow$}
\DeclareUnicodeCharacter{2113}{$\mathpzc{l}$}
\DeclareUnicodeCharacter{2248}{$\approx$}
\DeclareUnicodeCharacter{2200}{$\forall$}
\DeclareUnicodeCharacter{2218}{$\circ$}
\DeclareUnicodeCharacter{2294}{$\sqcup$}
\DeclareUnicodeCharacter{393}{$\Gamma$}
\DeclareUnicodeCharacter{3A8}{$\Psi$}
\DeclareUnicodeCharacter{3B1}{$\alpha$}
\DeclareUnicodeCharacter{3B2}{$\beta$}
\DeclareUnicodeCharacter{3B7}{$\eta$}
\DeclareUnicodeCharacter{3BB}{$\lambda$}
\DeclareUnicodeCharacter{3BC}{$\mu$}
\DeclareUnicodeCharacter{2080}{$_0$}
\DeclareUnicodeCharacter{2081}{$_1$}
\DeclareUnicodeCharacter{2082}{$_2$}
\DeclareUnicodeCharacter{2261}{$\equiv$}
\DeclareUnicodeCharacter{2E1}{$^l$}
\DeclareUnicodeCharacter{2B3}{$^r$}
\DeclareUnicodeCharacter{2032}{$'$}
\DeclareUnicodeCharacter{21D4}{$\Leftrightarrow$}
\DeclareUnicodeCharacter{224A}{$\approxeq$}
\DeclareUnicodeCharacter{27E8}{$\langle$}
\DeclareUnicodeCharacter{27E9}{$\rangle$}
\DeclareUnicodeCharacter{27F6}{$\longrightarrow$}
\DeclareUnicodeCharacter{220E}{$\blacksquare$}
\DeclareUnicodeCharacter{27FA}{$\Leftrightarrow$}
\DeclareUnicodeCharacter{22A4}{$\top$}
\DeclareUnicodeCharacter{22A5}{$\bot$}
\DeclareUnicodeCharacter{03A3}{$\Sigma$}
\DeclareUnicodeCharacter{03C0}{$\pi$}
\DeclareUnicodeCharacter{25A1}{$\square$}
\DeclareUnicodeCharacter{2237}{$::$}
\DeclareUnicodeCharacter{2308}{$\lceil$}
\DeclareUnicodeCharacter{2309}{$\rceil$}
\DeclareUnicodeCharacter{22A2}{$\vdash$}

\newcolumntype{L}{>{$}l<{$}}
\newcolumntype{R}{>{$}r<{$}}
\newcommand{\McTT}{\textsc{McTT}\xspace}
\newcommand{\McTTmod}{\textsc{McTT}\textsubscript{\textsc{Mod}}\xspace}
\AtBeginDocument{\providecommand{\pdfstringdefDisableCommands}[1]{}%
  \pdfstringdefDisableCommands{\def\McTT{McTT}\def\McTTmod{McTT-Mod}}}

\newcommand{\codelevel}{\textsc{c}\xspace}
\newcommand{\proglevel}{\textsc{d}\xspace}

\makeatletter
\@ifundefined{remark}{\theoremstyle{remark}}{}
\makeatother

\makeatletter
\def\namedlabel#1#2{\begingroup
   \def\@currentlabel{#2}%
   \label{#1}\endgroup
}
\makeatother

\makeatletter
\newcommand{\customlabel}[2]{%
   \protected@write \@auxout {}{\string \newlabel {#1}{{#2}{\thepage}{#2}{#1}{}} }%
   \hypertarget{#1}{}
}
\makeatother

\makeatletter
\DeclareFontFamily{U}{MnSymbolA}{}
\DeclareFontShape{U}{MnSymbolA}{m}{n}{
    <-6>  MnSymbolA5
   <6-7>  MnSymbolA6
   <7-8>  MnSymbolA7
   <8-9>  MnSymbolA8
   <9-10> MnSymbolA9
  <10-12> MnSymbolA10
  <12->   MnSymbolA12}{}
\DeclareFontShape{U}{MnSymbolA}{b}{n}{
    <-6>  MnSymbolA-Bold5
   <6-7>  MnSymbolA-Bold6
   <7-8>  MnSymbolA-Bold7
   <8-9>  MnSymbolA-Bold8
   <9-10> MnSymbolA-Bold9
  <10-12> MnSymbolA-Bold10
  <12->   MnSymbolA-Bold12}{}
\DeclareSymbolFont{MnSyA}{U}{MnSymbolA}{m}{n}
\SetSymbolFont{MnSyA}{bold}{U}{MnSymbolA}{b}{n}

\DeclareRobustCommand{\overleftharpoon}{\mathpalette{\overarrow@\leftharpoonfill@}}
\DeclareRobustCommand{\overrightharpoon}{\mathpalette{\overarrow@\rightharpoonfill@}}
\def\leftharpoonfill@{\arrowfill@\leftharpoondown\mn@relbar\mn@relbar}
\def\rightharpoonfill@{\arrowfill@\mn@relbar\mn@relbar\rightharpoonup}

\DeclareMathSymbol{\leftharpoondown}{\mathrel}{MnSyA}{'112}
\DeclareMathSymbol{\rightharpoonup}{\mathrel}{MnSyA}{'100}
\DeclareMathSymbol{\mn@relbar}{\mathrel}{MnSyA}{'320}
\makeatother

\DeclareFontFamily{U}{mathx}{}
\DeclareFontShape{U}{mathx}{m}{n}{<-> mathx10}{}
\DeclareSymbolFont{mathx}{U}{mathx}{m}{n}
\DeclareMathAccent{\widecheck}{0}{mathx}{"71}

\makeatletter
\minted@catchfiledef{\minted@tmp}{tools/mctt.style.minted}
\global\let\minted@styledef@mctt\minted@tmp
\AtBeginDocument{%
  \minted@detectconfig
  \ifx\minted@cachedir\@empty\else
    \ShellEscape{mkdir -p "\minted@cachedir"}%
  \fi}
\makeatother
\definecolor{mcttbg}{HTML}{F6F7F9}
\definecolor{mcttrule}{HTML}{C9D3E0}
\tcbuselibrary{breakable}

\newenvironment{mctt}
  {\VerbatimEnvironment
   \begin{tcolorbox}[breakable, colback=mcttbg, colframe=mcttrule, boxrule=0pt,
     leftrule=1.5pt, arc=0pt, outer arc=0pt, left=6pt, right=4pt, top=1pt,
     bottom=1pt, before skip=4pt, after skip=4pt]
   \begin{minted}[style=mctt, fontsize=\small]{tools/mctt_lexer.py:McttLexer}}
  {\end{minted}\end{tcolorbox}}
\makeatletter
\AddToHook{env/mctt/after}{\everypar{{\setbox0\lastbox}\everypar{}}}
\makeatother
\newmintinline[mcttinline]{tools/mctt_lexer.py:McttLexer}{style=mctt, breaklines}
\DeclareUnicodeCharacter{2192}{\ensuremath{\rightarrow}}
\DeclareUnicodeCharacter{03A0}{\ensuremath{\Pi}}
\DeclareUnicodeCharacter{03C9}{\ensuremath{\omega}}
\DeclareUnicodeCharacter{2254}{\ensuremath{\coloneqq}}
\DeclareUnicodeCharacter{203A}{\ensuremath{\rangle}}
\DeclareUnicodeCharacter{22C6}{\ensuremath{\star}}
\DeclareUnicodeCharacter{2115}{\ensuremath{\mathbb{N}}}

\newcommand{\vect}[1]{\overrightarrow{#1}}

\newcommand{\vGamma}{\vect \Gamma}

\newcommand{\STo}{\Rightarrow}

\newcommand{\Nat}{\ensuremath{\texttt{Nat}}}

\newcommand{\Nf}{\textsf{Nf}}
\newcommand{\Ne}{\textsf{Ne}}

\newcommand{\wk}{\textsf{wk}}

\newcommand{\Env}{\textsf{Env}}

\newcommand{\Exp}{\textsf{Exp}}

\newcommand{\Subst}{\textsf{Subst}}

\newcommand{\N}{\mathbb{N}}
\newcommand{\intp}[2]{\ensuremath{\llbracket #1 \rrbracket(#2)}}

\newcommand{\Rnf}{\textsf{R}^{\Nf}}
\newcommand{\Rne}{\textsf{R}^{\Ne}}
\newcommand{\Rty}{\textsf{R}^{\textsf{Ty}}}

\newcommand{\sep}{\;|\;}

\newcommand{\nbe}{\textsf{nbe}}

\newcommand\id{\ensuremath{\textsf{id}}}

\newcommand{\Se}{\texttt{Ty}}

\newcommand{\Ty}[1]{\ensuremath{\Se_{#1}}}
\newcommand{\tEl}{\texttt{El}}

\newcommand\Uc{\mathcal{U}}
\newcommand\El{\textbf{El}}

\newcommand{\at}[1]{\scalebox{0.75}{\color{gray}$\,@~#1$}}

\newcommand{\vertrule}[1][1ex]{\rule{.45pt}{#1}}

\newcommand{\tttstileA}{\ensuremath{\mathrel{\raisebox{0.01pt}{\vertrule[1.6ex]}\hspace{.15em}{\vertrule[1.6ex]}{\hspace{.1em}\vDash}}}}
\newcommand{\sttstileA}{\ensuremath{\mathrel{\raisebox{0.01pt}{\vertrule[1.6ex]}{\hspace{.1em}\vDash}}}}

\DeclareDocumentCommand{\genjudge}{ m m m } {
  \ensuremath{#1 #2 #3}
}

\DeclareDocumentCommand{\singlejudge}{ o m m } {
  \IfNoValueTF {#1}
  {\genjudge{\Gamma}{#2}{#3}}
  {\genjudge{#1}{#2}{#3}}
}

\DeclareDocumentCommand{\dualjudge}{o o m m m } {
  \IfNoValueTF {#1}
  {\IfNoValueTF {#2}
    {\genjudge{\Psi #3 \Gamma}{#4}{#5}}
    {\genjudge{\Psi #3 #2}{#4}{#5}}}
  {\IfNoValueTF {#2}
    {\genjudge{#1 #3 \Gamma}{#4}{#5}}
    {\genjudge{#1 #3 #2}{#4}{#5}}}
}

\DeclareDocumentCommand{\triplejudge}{o o o m m } {
  \IfNoValueTF {#1}
  {\IfNoValueTF {#2}
    {\IfNoValueTF {#3}
      {\genjudge{L \sep \Psi; \Gamma}{#4}{#5}}
      {\genjudge{#3 \sep \Psi; \Gamma}{#4}{#5}}}
    {\IfNoValueTF {#3}
      {\genjudge{L \sep \Psi; #2}{#4}{#5}}
      {\genjudge{#3 \sep \Psi; #2}{#4}{#5}}}}
  {\IfNoValueTF {#2}
    {\IfNoValueTF {#3}
      {\genjudge{L \sep #1; \Gamma}{#4}{#5}}
      {\genjudge{#3 \sep #1; \Gamma}{#4}{#5}}}
    {\IfNoValueTF {#3}
      {\genjudge{L \sep #1; #2}{#4}{#5}}
      {\genjudge{#3 \sep #1; #2}{#4}{#5}}}}  
}

\DeclareDocumentCommand{\dcjudge}{o o m m } {
  \dualjudge[#1][#2]{;}{#3}{#4}
}

\DeclareDocumentCommand{\dSemjudgebf}{ o o m } {
  \dcjudge[#1][#2]{\sttstileA}{#3}
}

\DeclareDocumentCommand{\judge}{ o m } {
  \singlejudge[#1]{\vdash}{#2}
}

\DeclareDocumentCommand{\gequiv}{ o m m } {
  \IfNoValueTF {#1}
  {\judge[L]{#2 \approx #3}}
  {\judge[#1]{#2 \approx #3}}
}

\DeclareDocumentCommand{\cont}{ o m } {
  \square (\judge[#1]{#2})
}

\DeclareDocumentCommand{\rjudge}{ o m } {
  \IfNoValueTF {#1}
  {\singlejudge[\vGamma]{\vdash_r}{#2}}
  {\singlejudge[#1]{\vdash_r}{#2}}
}

\DeclareDocumentCommand{\semjudge}{ o m } {
  \singlejudge[#1]{\vDash}{#2}
}

\DeclareDocumentCommand{\semweak}{ o m m } {
  \singlejudge[#1]{\vDash_w}{#2 : #3}
}

\DeclareDocumentCommand{\Semjudge}{ o m } {
  \singlejudge[#1]{\Vdash}{#2}
}

\DeclareDocumentCommand{\mjudge}{ o m } {
  \IfNoValueTF {#1}
  {\singlejudge[\vGamma]{\vdash}{#2}}
  {\singlejudge[#1]{\vdash}{#2}}
}

\DeclareDocumentCommand{\djudge}{ o o m } {
  \dualjudge[#1][#2]{;}{\vdash}{#3}
}

\DeclareDocumentCommand{\ljudge}{ o m m } {
  \IfNoValueTF {#1}
  {\genjudge{\Psi}{\vdash_{#2}}{#3}}
  {\genjudge{#1}{\vdash_{#2}}{#3}}
}

\DeclareDocumentCommand{\ljudgel}{ o m m } {
  \IfNoValueTF {#1}
  {\genjudge{\Gamma}{\vdash_{#2}}{#3}}
  {\genjudge{#1}{\vdash_{#2}}{#3}}
}

\DeclareDocumentCommand{\DTyp}{o m m} {
  \ensuremath{(\ljudgel[#1]{#2}{\at{#3}})}
}

\DeclareDocumentCommand{\DTrm}{o m m m} {
  \ensuremath{(\ljudgel[#1]{#2}{#3\at{#4}})}
}

\DeclareDocumentCommand{\CTyp}{o m} {
  \ensuremath{\square \DTyp[#1]{\codelevel}{#2}}
}

\DeclareDocumentCommand{\CTrm}{o m m} {
  \ensuremath{\square \DTrm[#1]{\codelevel}{#2}{#3}}
}

\DeclareDocumentCommand{\TPI}{m o m m m}{
  \ensuremath{(#1 : \DTyp[#2]{\proglevel}{#3}) \STo^{#4} #5}
}

\DeclareDocumentCommand{\lpgenjudge}{ o o m m } {
  \IfNoValueTF {#1}
  {\IfNoValueTF {#2}
    {\genjudge{L \sep \Psi}{#3}{#4}}
    {\genjudge{#2 \sep \Psi}{#3}{#4}}}
  {\IfNoValueTF {#2}
    {\genjudge{L \sep #1}{#3}{#4}}
    {\genjudge{#2 \sep #1}{#3}{#4}}}
}

\DeclareDocumentCommand{\pjudge}{ o o m } {
  \lpgenjudge[#1][#2]{\vdash}{#3}
}

\DeclareDocumentCommand{\ptyping}{o o m m } {
  \pjudge[#1][#2]{#3 : #4}
}

\DeclareDocumentCommand{\ptyequiv}{o o m m m } {
  \pjudge[#1][#2]{#3 \approx #4 : #5}
}

\DeclareDocumentCommand{\lpjudge}{ o o m m } {
  \pjudge[#1][#2]{_{#3}#4}
}

\DeclareDocumentCommand{\lpequiv}{ o o m m m } {
  \lpjudge[#1][#2]{#3}{#4 \approx #5}
}

\DeclareDocumentCommand{\lpcobj}{ o o m m m } {
  \lpjudge[#1][#2]{#3}{#4 : #5}
}

\DeclareDocumentCommand{\tjudge}{ o o o m } {
  \triplejudge[#1][#2][#3]{\vdash}{#4}
}

\DeclareDocumentCommand{\ltjudge}{o o o m m} {
  \tjudge[#1][#2][#3]{_{#4} #5}
}

\DeclareDocumentCommand{\lttypwf}{o o o m m m} {
  \ltjudge[#1][#2][#3]{#4}{#5 \at{#6}}
}

\DeclareDocumentCommand{\lttyping}{o o o m m m m} {
  \ltjudge[#1][#2][#3]{#4}{#5 : #6 \at{#7}}
}

\DeclareDocumentCommand{\lttypingd}{o o o m m m m} {
  \ltjudge[#1][#2][#3]{#4}{#5 : \Ty{#6}\;(\at{#7})}
}

\DeclareDocumentCommand{\ltsubst}{o o o m m m} {
  \ltjudge[#1][#2][#3]{#4}{#5 : #6}
}

\DeclareDocumentCommand{\ltsubstv}{o o o m m m} {
  \ltjudge[#1][#2][#3]{#4}{^{\#} #5 : #6}
}

\DeclareDocumentCommand{\ltsubeq}{o o o m m m m} {
  \ltjudge[#1][#2][#3]{#4}{#5 \approx #6 : #7}
}

\DeclareDocumentCommand{\lttypeq}{o o o m m m m} {
  \ltjudge[#1][#2][#3]{#4}{#5 \approx #6 \at{#7}}
}

\DeclareDocumentCommand{\lttyequiv}{o o o m m m m m} {
  \ltjudge[#1][#2][#3]{#4}{#5 \approx #6 : #7 \at{#8}}
}

\DeclareDocumentCommand{\lttyequivv}{o o o m m m m m} {
  \ltjudge[#1][#2][#3]{#4}{^{\#} #5 \approx #6 : #7 \at{#8}}
}

\DeclareDocumentCommand{\lttyequivd}{o o o m m m m m} {
  \ltjudge[#1][#2][#3]{#4}{#5 \approx #6 : \Ty{#7}\;(\at{#8})}
}

\DeclareDocumentCommand{\lsemjudge}{ o m m } {
  \IfNoValueTF {#1}
  {\genjudge{\Psi}{\sttstileA_{#2}}{#3}}
  {\genjudge{#1}{\sttstileA_{#2}}{#3}}
}

\DeclareDocumentCommand{\lsemvjudge}{ o m m } {
  \IfNoValueTF {#1}
  {\genjudge{\Psi}{\Vdash_{#2}}{#3}}
  {\genjudge{#1}{\Vdash_{#2}}{#3}}
}

\DeclareDocumentCommand{\lmjudge}{ o o m m } {
  \djudge[#1][#2]{_{#3} #4}
}

\DeclareDocumentCommand{\dpjudge}{ o o m } {
  \lpgenjudge[#1][#2]{\sttstileA}{#3}
}

\DeclareDocumentCommand{\dtjudge}{ o o o m } {
  \triplejudge[#1][#2][#3]{\tttstileA}{#4}
}

\DeclareDocumentCommand{\ldpjudge}{ o o m m m } {
  \dpjudge[#1][#2]{_{#3}^{#4} #5}
}

\DeclareDocumentCommand{\ldjudge}{ o o o m m m } {
  \dtjudge[#1][#2][#3]{_{#4}^{#5} #6}
}

\DeclareDocumentCommand{\dpSjudge}{ o o m } {
  \lpgenjudge[#1][#2]{\sttstileA}{#3}
}

\DeclareDocumentCommand{\dSjudge}{ o o o m } {
  \triplejudge[#1][#2][#3]{\sttstileA}{#4}
}

\DeclareDocumentCommand{\dsjudge}{ o o o m } {
  \triplejudge[#1][#2][#3]{\Vdash}{#4}
}

\DeclareDocumentCommand{\ldpSjudge}{ o o m m m } {
  \dpSjudge[#1][#2]{_{#3}^{#4} #5}
}

\DeclareDocumentCommand{\ldSjudge}{ o o o m m m } {
  \dSjudge[#1][#2][#3]{_{#4}^{#5} #6}
}

\DeclareDocumentCommand{\dsemjudge}{ o o m } {
  \dualjudge[#1][#2]{;}{\sttstileA}{#3}
}

\DeclareDocumentCommand{\dSemjudge}{ o o m } {
  \dualjudge[#1][#2]{;}{\Vdash}{#3}
}

\DeclareDocumentCommand{\wmjudge}{ o m } {
  \IfNoValueTF {#1}
  {\vGamma \vdash_{\! w} #2}
  {#1 \vdash_{\! w} #2}
}

\DeclareDocumentCommand{\msemjudge}{ o m } {
  \IfNoValueTF {#1}
  {\vGamma \vDash #2}
  {#1 \vDash #2}
}

\DeclareDocumentCommand{\mSemjudge}{ o m } {
  \IfNoValueTF {#1}
  {\vGamma \Vdash #2}
  {#1 \Vdash #2}
}

\DeclareDocumentCommand{\typing}{ o m m } {
  \judge[#1]{#2 : #3}
}

\DeclareDocumentCommand{\wkjudge}{ o m } {
  \IfNoValueTF {#1}
  {\Gamma \vdash_{\! w} #2}
  {#1 \vdash_{\! w} #2}
}

\DeclareDocumentCommand{\weakening}{ o m m } {
  \wkjudge[#1]{#2 : #3}
}

\DeclareDocumentCommand{\kweak}{ o m m } {
  \IfNoValueTF{#1}
  {\Gamma \vdash_{\! \mathsf{k}} #2 : #3}
  {#1 \vdash_{\! \mathsf{k}} #2 : #3}
}

\DeclareDocumentCommand{\rtyping}{ o m m } {
  \rjudge[#1]{#2 : #3}
}

\DeclareDocumentCommand{\semtyp}{ o m m } {
  \semjudge[#1]{#2 : #3}
}

\DeclareDocumentCommand{\semvtyp}{ o m m } {
  \IfNoValueTF {#1}
  {\semtyp[\Psi]{ #2}{#3}}
  {\semtyp[#1]{ #2}{#3}}
}

\DeclareDocumentCommand{\Semtyp}{ o m m } {
  \Semjudge[#1]{#2 : #3}
}

\DeclareDocumentCommand{\tyequiv}{ o m m m } {
  \judge[#1]{#2 \approx #3 : #4}
}

\DeclareDocumentCommand{\semtyeq}{ o m m m } {
  \semjudge[#1]{#2 \approx #3 : #4}
}

\DeclareDocumentCommand{\semvtyeq}{ o m m m } {
  \IfNoValueTF {#1}
  {\semjudge[\Psi]{ #2 \approx #3 : #4}}
  {\semjudge[#1]{ #2 \approx #3 : #4}}
}

\DeclareDocumentCommand{\lSemtypPrime}{ o o m m m } {
  \dSemjudgebf[#1][#2]{_{#3} #4 : #5}
}

\DeclareDocumentCommand{\mtyping}{ o m m } {
  \mjudge[#1]{#2 : #3}
}

\DeclareDocumentCommand{\lmtyping}{ o m m m } {
  \mjudge[#1]{_{#2} #3 : #4}
}

\DeclareDocumentCommand{\dtyping}{ o o m m } {
  \djudge[#1][#2]{#3 : #4}
}

\DeclareDocumentCommand{\ltyping}{ o o m m m } {
  \djudge[#1][#2]{_{#3} #4 : #5}
}

\DeclareDocumentCommand{\wmtyping}{ o m m } {
  \wmjudge[#1]{#2 : #3}
}

\DeclareDocumentCommand{\mSemtyp}{ o m m } {
  \mSemjudge[#1]{#2 : #3}
}

\DeclareDocumentCommand{\lsemtyp}{ o o m m m } {
  \dsemjudge[#1][#2]{_{#3} #4 : #5}
}

\DeclareDocumentCommand{\lsemvtyp}{ o o m m m } {
  \dSemjudge[#1][#2]{_{#3} #4 : #5}
}

\DeclareDocumentCommand{\lSemtyp}{ o o m m m } {
  \dSemjudge[#1][#2]{_{#3} #4 : #5}
}

\DeclareDocumentCommand{\mrarr}{ o m m } {
  \mjudge[#1]{#2 > #3}
}

\DeclareDocumentCommand{\wmrarr}{ o m m } {
  \wmjudge[#1]{#2 > #3}
}

\DeclareDocumentCommand{\mtyequiv}{ o m m m } {
  \mjudge[#1]{#2 \approx #3 : #4}
}

\DeclareDocumentCommand{\dtyequiv}{ o o m m m } {
  \djudge[#1][#2]{#3 \approx #4 : #5}
}

\DeclareDocumentCommand{\ltyequiv}{ o o m m m m } {
  \djudge[#1][#2]{_{#3} #4 \approx #5 : #6}
}

\DeclareDocumentCommand{\ltygneeq}{ o o m m m } {
  \djudge[#1][#2]{_1 #3 \sim #4 : #5}
}

\DeclareDocumentCommand{\ltygteq}{ o o m m m } {
  \djudge[#1][#2]{_1 #3 \simeq #4 : #5}
}

\DeclareDocumentCommand{\ltyred}{ o o m m m } {
  \djudge[#1][#2]{_1 #3 \rightsquigarrow #4 : #5}
}

\DeclareDocumentCommand{\ltyreds}{ o o m m m } {
  \djudge[#1][#2]{_1 #3 \rightsquigarrow^\ast #4 : #5}
}

\DeclareDocumentCommand{\dtconv}{ o o m m m } {
  \djudge[#1][#2]{_1 #3 \ \hat{\Longleftrightarrow}\ #4 : #5}
}

\DeclareDocumentCommand{\dtconvnf}{ o o m m m } {
  \djudge[#1][#2]{_1 #3 \Longleftrightarrow #4 : #5}
}

\DeclareDocumentCommand{\dtconvne}{ o o m m m } {
  \djudge[#1][#2]{_1 #3 \longleftrightarrow #4 : #5}
}

\DeclareDocumentCommand{\ttypred}{ o o o m m m m } {
  \ltjudge[#1][#2][#3]{#4}{ #5 \rightsquigarrow #6 \at{#7}}
}

\DeclareDocumentCommand{\ttypreds}{ o o o m m m m } {
  \ltjudge[#1][#2][#3]{#4}{ #5 \rightsquigarrow^\ast #6 \at{#7}}
}

\DeclareDocumentCommand{\ttrmred}{ o o o m m m m m } {
  \ltjudge[#1][#2][#3]{#4}{ #5 \rightsquigarrow #6 : #7 \at{#8}}
}

\DeclareDocumentCommand{\ttrmreds}{ o o o m m m m m } {
  \ltjudge[#1][#2][#3]{#4}{ #5 \rightsquigarrow^\ast #6 : #7 \at{#8}}
}

\DeclareDocumentCommand{\tconvtyp}{ o o o m m m m } {
  \ltjudge[#1][#2][#3]{#4}{ #5 \ \hat{\Longleftrightarrow}\ #6 \at{#7}}
}

\DeclareDocumentCommand{\tconvtypnf}{ o o o m m m m } {
  \ltjudge[#1][#2][#3]{#4}{ #5 \Longleftrightarrow #6 \at{#7}}
}

\DeclareDocumentCommand{\tconvtypne}{ o o o m m m m } {
  \ltjudge[#1][#2][#3]{#4}{ #5 \longleftrightarrow #6 \at{#7}}
}

\DeclareDocumentCommand{\tconvctx}{o o m m m}{
  \lpjudge[#1][#2]{#3}{#4 \ \hat{\Longleftrightarrow}\ #5}
}

\DeclareDocumentCommand{\tconvtrm}{ o o o m m m m m } {
  \ltjudge[#1][#2][#3]{#4}{ #5 \ \hat{\Longleftrightarrow}\ #6 : #7 \at{#8}}
}

\DeclareDocumentCommand{\tconvtrmnf}{ o o o m m m m m } {
  \ltjudge[#1][#2][#3]{#4}{ #5 \Longleftrightarrow #6 : #7 \at{#8}}
}

\DeclareDocumentCommand{\tconvtrmne}{ o o o m m m m m } {
  \ltjudge[#1][#2][#3]{#4}{ #5 \ \hat{\longleftrightarrow}\ #6 : #7 \at{#8}}
}

\DeclareDocumentCommand{\tconvtrmnee}{ o o o m m m m m } {
  \ltjudge[#1][#2][#3]{#4}{ #5 \longleftrightarrow #6 : #7 \at{#8}}
}

\DeclareDocumentCommand{\tconvsub}{ o o o m m m m } {
  \ltjudge[#1][#2][#3]{#4}{ #5 \ \hat{\Longleftrightarrow}\ #6 : #7}
}

\DeclareDocumentCommand{\lttypgneeq}{ o o o m m m m } {
  \ltjudge[#1][#2][#3]{#4}{#5 \sim #6 \at{#7}}
}

\DeclareDocumentCommand{\lttypgeq}{ o o o m m m m } {
  \ltjudge[#1][#2][#3]{#4}{#5 \simeq #6 \at{#7}}
}

\DeclareDocumentCommand{\lttrmgneeq}{ o o o m m m m m } {
  \ltjudge[#1][#2][#3]{#4}{#5 \sim #6 : #7 \at{#8}}
}

\DeclareDocumentCommand{\lttrmgeq}{ o o o m m m m m } {
  \ltjudge[#1][#2][#3]{#4}{#5 \simeq #6 : #7 \at{#8}}
}

\DeclareDocumentCommand{\ltctxgeq}{o o m m m}{
  \lpjudge[#1][#2]{#3}{#4 \simeq #5}
}

\DeclareDocumentCommand{\ltsubgeq}{ o o o m m m m } {
  \ltjudge[#1][#2][#3]{#4}{ #5 \simeq #6 : #7}
}

\DeclareDocumentCommand{\lsemtyp}{ o o m m m } {
  \dsemjudge[#1][#2]{_{#3} #4 : #5}
}

\DeclareDocumentCommand{\dsemtyeq}{ o o m m m } {
  \dsemjudge[#1][#2]{#3 \approx #4 : #5}
}

\DeclareDocumentCommand{\ldtypwf}{ o o o m m m m } {
  \ldjudge[#1][#2][#3]{#4}{#5}{#6 \at{#7}}
}

\DeclareDocumentCommand{\ldtypeq}{ o o o m m m m m } {
  \ldjudge[#1][#2][#3]{#4}{#5}{#6 \approx #7 \at{#8}}
}

\DeclareDocumentCommand{\ldtyeqnat}{ o o o m m m } {
  \ldjudge[#1][#2][#3]{#4}{}{#5 \approx #6 : \Nat}
}

\DeclareDocumentCommand{\ldtynfeqnat}{ o o o m m m } {
  \ldjudge[#1][#2][#3]{#4}{}{#5 \simeq #6 : \Nat}
}

\DeclareDocumentCommand{\ldtynfeqm}{ o o o m m m } {
  \ldjudge[#1][#2][#3]{}{}{#4 \simeq #5 : #6}
}

\DeclareDocumentCommand{\ldtyping}{ o o o m m m m m } {
  \ldjudge[#1][#2][#3]{#4}{#5}{#6 : #7 \at{#8}}
}

\DeclareDocumentCommand{\ldtyequivt}{ o o o m m m m m m } {
  \ldjudge[#1][#2][#3]{#4}{#5}{#6 \approx #7 : #8 \at{#9}}
}

\DeclareDocumentCommand{\ldtyequiv}{ o o o m m m m m } {
  \ldjudge[#1][#2][#3]{#4}{#5}{#6 \approx #7 : \tEl(#8)}
}

\DeclareDocumentCommand{\ldctxwf}{ o o m m m } {
  \ldpjudge[#1][#2]{#3}{#4}{#5}
}

\DeclareDocumentCommand{\ldctxeq}{ o o m m m m } {
  \ldpjudge[#1][#2]{#3}{#4}{#5 \approx #6}
}

\DeclareDocumentCommand{\ldsubeq}{ o o o m m m m m } {
  \ldjudge[#1][#2][#3]{#4}{#5}{#6 \approx #7 : #8}
}

\DeclareDocumentCommand{\ldsubst}{ o o o m m m m } {
  \ldjudge[#1][#2][#3]{#4}{#5}{#6 : #7}
}

\DeclareDocumentCommand{\spjudge}{ o o m } {
  \lpgenjudge[#1][#2]{\Vdash}{#3}
}

\DeclareDocumentCommand{\stjudge}{ o o o m } {
  \triplejudge[#1][#2][#3]{\Vdash}{#4}
}

\DeclareDocumentCommand{\lspjudge}{ o o m m } {
  \spjudge[#1][#2]{_{#3} #4}
}

\DeclareDocumentCommand{\lsjudge}{ o o o m m } {
  \stjudge[#1][#2][#3]{_{#4} #5}
}

\DeclareDocumentCommand{\lsgctx}{ o m } {
  \IfNoValueTF {#1}
  {\genjudge{L}{\Vdash}{#2}}
  {\genjudge{#1}{\Vdash}{#2}}
}

\DeclareDocumentCommand{\lstypwf}{ o o o m m m } {
  \lsjudge[#1][#2][#3]{#4}{#5 \at{#6}}
}

\DeclareDocumentCommand{\lstypeq}{ o o o m m m m } {
  \lsjudge[#1][#2][#3]{#4}{#5 \approx #6 \at{#7}}
}

\DeclareDocumentCommand{\lstyping}{ o o o m m m m } {
  \lsjudge[#1][#2][#3]{#4}{#5 : #6 \at{#7}}
}

\DeclareDocumentCommand{\lstyequiv}{ o o o m m m m m } {
  \lsjudge[#1][#2][#3]{#4}{#5 \approx #6 : #7 \at{#8}}
}

\DeclareDocumentCommand{\lsgsubeq}{ o o m m m } {
  \lspjudge[#1][#2]{}{#3 \approx #4 : #5}
}

\DeclareDocumentCommand{\lsgsubst}{ o o m m } {
  \lspjudge[#1][#2]{}{#3 : #4}
}

\DeclareDocumentCommand{\lsctxwf}{ o o m m } {
  \lspjudge[#1][#2]{#3}{#4}
}

\DeclareDocumentCommand{\lsctxeq}{ o o m m m } {
  \lspjudge[#1][#2]{#3}{#4 \approx #5}
}

\DeclareDocumentCommand{\lssubeq}{ o o o m m m m } {
  \lsjudge[#1][#2][#3]{#4}{#5 \approx #6 : #7}
}

\DeclareDocumentCommand{\lssubst}{ o o o m m m } {
  \lsjudge[#1][#2][#3]{#4}{#5 : #6}
}

\DeclareDocumentCommand{\ldStypeq} { o o m m m m m m } {
  \ldSjudge[#1][#3][#2]{#4}{#5}{#6 \approx #7 \at{#8}}
}

\DeclareDocumentCommand{\ldStyequiv} { o o m m m m m m } {
  \ldSjudge[#1][#3][#2]{#4}{#5}{#6 \approx #7 : \tEl(#8)}
}

\DeclareDocumentCommand{\ldStypwfge} { o o o m m m m } {
  \ldjudge[#1][#2][#3]{\ge #4}{#5}{#6 \at{#7}}
}

\DeclareDocumentCommand{\ldStypingge} { o o o m m m m m } {
  \ldjudge[#1][#2][#3]{\ge #4}{#5}{#6 : #7 \at{#8}}
}

\DeclareDocumentCommand{\ldStypeqge} { o o o m m m m m } {
  \ldjudge[#1][#2][#3]{\ge #4}{#5}{#6 \approx #7 \at{#8}}
}

\DeclareDocumentCommand{\ldStyequivge} { o o o m m m m m m } {
  \ldjudge[#1][#2][#3]{\ge #4}{#5}{#6 \approx #7 : #8 \at{#9}}
}

\DeclareDocumentCommand{\ldSctxeqge} { o o m m m m } {
  \ldpSjudge[#1][#2]{\ge #3}{#4}{#5 \approx #6}
}

\DeclareDocumentCommand{\ldSctxwfge} { o o m m m } {
  \ldpSjudge[#1][#2]{\ge #3}{#4}{#5}
}

\DeclareDocumentCommand{\ldSsubeqge} { o o o m m m m m } {
  \ldjudge[#1][#2][#3]{\ge #4}{#5}{#6 \approx #7 : #8}
}

\DeclareDocumentCommand{\ldSsubstge} { o o o m m m m } {
  \ldjudge[#1][#2][#3]{\ge #4}{#5}{#6 : #7}
}

\DeclareDocumentCommand{\ldSctxeq} { o o m m m m } {
  \ldpSjudge[#1][#2]{#3}{#4}{#5 \approx #6}
}

\DeclareDocumentCommand{\ltSjudge}{ o o o m m m } {
  \triplejudge[#1][#2][#3]{\vDash_{#4}^{#5} #6}
}

\DeclareDocumentCommand{\ltStypwf} { o o m m m m m } {
  \ltSjudge[#1][#3][#2]{#4}{#5}{#6 \at{#7}}
}

\DeclareDocumentCommand{\ltStypeq} { o o m m m m m m } {
  \ltSjudge[#1][#3][#2]{#4}{#5}{#6 \approx #7 \at{#8}}
}

\DeclareDocumentCommand{\ltSctxwf} { o m m } {
  \lpgenjudge[#2][#1]{\vDash_{p}^{p}}{#3}
}

\DeclareDocumentCommand{\ltSctxeq} { o m m m } {
  \lpgenjudge[#2][#1]{\vDash_{p}^{p}}{#3 \approx #4}
}

\DeclareDocumentCommand{\ldSsubeq} { o o m m m m m m } {
  \ldSjudge[#1][#3][#2]{#4}{#5}{#6 \approx #7 : #8}
}

\DeclareDocumentCommand{\ldSgctx}{ o m } {
  \IfNoValueTF {#1}
  {\genjudge{L}{\sttstileA}{#2}}
  {\genjudge{#1}{\sttstileA}{#2}}
}

\DeclareDocumentCommand{\ldSgctxeq}{ o m m } {
  \IfNoValueTF {#1}
  {\genjudge{L}{\vDash}{#2 \approx #3}}
  {\genjudge{#1}{\vDash}{#2 \approx #3}}
}

\DeclareDocumentCommand{\ldSgsubst}{ o o m m } {
  \lpgenjudge[#1][#2]{\sttstileA}{#3 : #4}
}

\DeclareDocumentCommand{\ldSgsubeq}{ o o m m m } {
  \lpgenjudge[#1][#2]{\sttstileA}{#3 \approx #4 : #5}
}

\DeclareDocumentCommand{\ldssubst} { o o o m m m  } {
  \dsjudge[#1][#2][#3]{_{#4} #5 : #6}
}

\DeclareDocumentCommand{\ldstypwf} { o o o m m m  } {
  \dsjudge[#1][#2][#3]{_{#4} #5 \at{#6}}
}

\DeclareDocumentCommand{\ldstyping} { o o o m m m m } {
  \dsjudge[#1][#2][#3]{_{#4} #5 : #6 \at{#7}}
}

\DeclareDocumentCommand{\ltsemjudge} { o o o m m m } {
  \triplejudge[#1][#2][#3]{\sttstile{}{}_{#4}^{#5}}{#6}
}

\DeclareDocumentCommand{\ltsemtypwf} { o o o m m m m } {
  \ltsemjudge[#1][#2][#3]{#4}{#5}{#6 \at{#7}}
}

\DeclareDocumentCommand{\ltsemtyping} { o o o m m m m m } {
  \ltsemjudge[#1][#2][#3]{#4}{#5}{#6 : #7 \at{#8}}
}

\DeclareDocumentCommand{\ltsemsubst} { o o o m m m m } {
  \ltsemjudge[#1][#2][#3]{#4}{#5}{#6 : #7}
}

\DeclareDocumentCommand{\lsemtyeqp}{ o o m m m m m } {
  \dsemjudge[#1][#2]{_{#3}^{#4} {#5} \approx #6 : #7}
}

\DeclareDocumentCommand{\lsemtyeq}{ o o m m m m } {
  \dsemjudge[#1][#2]{_1^{#3} {#4} \approx #5 : #6}
}

\DeclareDocumentCommand{\lsemtypingc}{ o o m m } {
  \dsemjudge[#1][#2]{_0^0 {#3} : #4}
}

\DeclareDocumentCommand{\lsemtypingp}{ o o m m } {
  \dualjudge[#1][#2]{;}{\vDash_1^0}{#3 : #4}
}

\DeclareDocumentCommand{\lsemvtyeq}{ o o m m m m } {
  \dSemjudge[#1][#2]{_{#3} #4 \approx #5 : #6}
}

\DeclareDocumentCommand{\msemtyeq}{ o m m m } {
  \msemjudge[#1]{#2 \approx #3 : #4}
}
\DeclareDocumentCommand{\msemtyp}{ o m m } {
  \msemjudge[#1]{#2 : #3}
}

\DeclareDocumentCommand{\mgluty}{ o m o m } {
  \IfNoValueTF {#3}
  {\mjudge[#1]{#2 \; \circledR \; #4}}
  {\mjudge[#1]{#2 \; \circledR_{#3} \; #4}}
}

\DeclareDocumentCommand{\mglutm}{ o m m m o m } {
   \IfNoValueTF {#5}
   {\mjudge[#1]{#2 : #3 \; \circledR \; #4 \in \El(#6)}}
   {\mjudge[#1]{#2 : #3 \; \circledR_{#5} \; #4 \in \El_{#5}(#6)}}
 }

 \DeclareDocumentCommand{\mglunat}{ o m m } {
   \mjudge[#1]{#2 : \Nat \; \circledR \; #3 \in Nat}
 }

\DeclareDocumentCommand{\mglutms}{ o m m m } {
  \mjudge[#1]{#2 : #3 \; \circledR \; #4}
}

\DeclareDocumentCommand{\mglutyu}{ o m o m } {
  \IfNoValueTF {#3}
  {\mjudge[#1]{#2 \; \overline{\circledR} \; #4}}
  {\mjudge[#1]{#2 \; \overline{\circledR}_{#3} \; #4}}
}

\DeclareDocumentCommand{\mglutmu}{ o m m m o m } {
  \IfNoValueTF {#5}
  {\mjudge[#1]{#2 : #3 \; \overline{\circledR} \; #4 \in \El(#6)}}
  {\mjudge[#1]{#2 : #3 \; \overline{\circledR}_{#5} \; #4 \in \El_{#5}(#6)}}
}

\DeclareDocumentCommand{\mglutmd}{ o m m m o m } {
  \IfNoValueTF {#5}
  {\mjudge[#1]{#2 : #3 \; \underline{\circledR} \; #4 \in \El(#6)}}
  {\mjudge[#1]{#2 : #3 \; \underline{\circledR}_{#5} \; #4 \in \El_{#5}(#6)}}
}

\newcommand{\labeledit}[1]{\label{#1}}

\DeclareDocumentCommand{\subty}{ o m m } {
  \IfNoValueTF {#1}
  {\Gamma \vdash #2 \subseteq #3}
  {#1 \vdash #2 \subseteq #3}
}

\newcommand{\cat}[1]{\textsf{#1}}
\newcommand{\kw}[1]{\mathsf{#1}}

\newcommand{\LUniv}[1]{\kw{Type}@\{\omega^2{+}#1\}}
\newcommand{\Univ}[1]{\kw{Type}@\{#1\}}
\newcommand{\LevelT}[1]{\kw{Level}@#1}
\newcommand{\llit}[2]{\omega{\cdot}#1{+}#2}
\newcommand{\succl}[1]{\kw{succl}\;#1}
\newcommand{\maxl}[2]{\kw{maxl}\;#1\;#2}

\newcommand{\EmptyT}{\bot}

\newcommand{\ix}[1]{\##1}
\newcommand{\PiT}[2]{\Pi\,#1.\,#2}
\newcommand{\Lam}[2]{\lambda\,#1.\,#2}
\newcommand{\Let}[3]{\kw{let}\;#1 \leftarrow #2\;\kw{in}\;#3}
\newcommand{\LetMod}[2]{\kw{let}\;\kw{mod}\;#1\;\kw{in}\;#2}
\newcommand{\cdefe}[2]{#1 \leftarrow #2}
\newcommand{\cmode}[1]{\kw{mod}\;#1}
\newcommand{\sbext}[1]{\id, #1}
\newcommand{\liftn}[2]{q^{#2}(#1)}

\newcommand{\RecT}[1]{\kw{Record}_{#1}}
\newcommand{\Tuple}[2]{\kw{record}\;#1\;\{#2\}}
\newcommand{\Proj}[2]{\pi_{#2}\,#1}

\newcommand{\Mem}[2]{#1.#2}
\newcommand{\MLit}[1]{#1}
\newcommand{\Unit}[2]{(#1)\,#2}
\newcommand{\BodyO}[1]{\{#1\}^{\circ}}
\newcommand{\BodyC}[1]{\{#1\}^{\bullet}}
\newcommand{\Alias}[1]{#1}
\newcommand{\Open}[2]{\kw{open}\;#1\;(#2)}
\newcommand{\Ent}[2]{#1 \mapsto #2}

\newcommand{\fopq}{\mathord{\text{\tikz[baseline=-0.1ex]{\draw[line width=0.35pt] (0,0) rectangle (0.6em,0.6em); \fill (0,0) -- (0.6em,0) -- (0.6em,0.6em) -- cycle;}}}}
\newcommand{\ftrans}{\mathord{\text{\tikz[baseline=-0.1ex]{\draw[line width=0.35pt] (0,0) rectangle (0.6em,0.6em);}}}}
\newcommand{\fabs}{\mathord{\text{\tikz[baseline=-0.1ex]{\fill (0,0) rectangle (0.6em,0.6em);}}}}
\newcommand{\fpriv}{\mathord{\text{\LEFTcircle}}}
\newcommand{\fpub}{\mathord{\text{\Circle}}}
\newcommand{\fprivate}{\mathord{\text{\CIRCLE}}}
\newcommand{\EDef}[4]{\kw{def}^{#1}_{#2}\;#3 \leftarrow #4}
\newcommand{\EAx}[2]{\kw{axiom}_{#1}\;#2}
\newcommand{\EMod}[2]{\kw{mod}_{#1}\;#2}
\newcommand{\ERec}[3]{\kw{record}_{#1}\;#2\;#3}

\newcommand{\fkmod}{\kw{mod}}
\newcommand{\fkrec}[1]{\kw{record}\;#1}

\newcommand{\telof}[1]{\lVert #1 \rVert}
\newcommand{\ctxpi}[2]{\Pi\,#1.\,#2}
\newcommand{\ctxfn}[2]{\lambda\,#1.\,#2}

\newcommand{\Dterm}[2]{#1 \leftarrow #2}
\newcommand{\Dneut}[1]{#1}
\newcommand{\Dopen}[2]{\Unit{#1}{\BodyO{#2}}}
\newcommand{\Dclosed}[4]{\langle \Unit{#2}{\BodyC{#3}} \rangle_{#1}\,#4}
\newcommand{\mty}[1]{\kw{type}(#1)}
\newcommand{\mred}[1]{\kw{body}(#1)}

\newcommand{\mtele}[1]{\kw{tele}(#1)}
\newcommand{\munit}[1]{\kw{unit}(#1)}
\newcommand{\mat}[2]{#1\;#2}
\newcommand{\mread}[3]{\kw{read}_{#1.#2}(#3)}
\newcommand{\mabs}[2]{(#1) #2}

\newcommand{\mentry}[2]{#1.#2}

\newcommand{\GC}{\Theta \mathbin{;} \Xi}
\newcommand{\GCpre}{\GC \mathbin{;}}
\newcommand{\GCj}{\GC}
\newcommand{\omitGC}{\renewcommand{\GCpre}{}\renewcommand{\GCj}{}}
\newcommand{\Jc}[1]{\GCpre #1}
\newcommand{\wfctx}[1]{\vdash \Jc{#1}}
\newcommand{\hastype}[3]{\Jc{#1} \vdash #2 : #3}
\newcommand{\tyeq}[4]{\Jc{#1} \vdash #2 \approx #3 : #4}
\newcommand{\subtyp}[3]{\Jc{#1} \vdash #2 \subseteq #3}
\newcommand{\isuniv}[2]{\Jc{#1} \vdash_{\mathsf{u}} #2}
\newcommand{\wfext}[2]{\Jc{#1} \vdash_{\mathsf{x}} #2}
\newcommand{\exteq}[3]{\Jc{#1} \vdash_{\mathsf{x}} #2 \approx #3}
\newcommand{\wfunit}[2]{\Jc{#1} \vdash_{\mathsf{U}} #2}
\newcommand{\uniteq}[3]{\Jc{#1} \vdash_{\mathsf{U}} #2 \approx #3}
\newcommand{\wfmod}[2]{\Jc{#1} \vdash_{\mathsf{m}} #2}
\newcommand{\modeq}[3]{\Jc{#1} \vdash_{\mathsf{m}} #2 \approx #3}
\newcommand{\wfentry}[2]{\GCj \vdash_{#1} #2}
\newcommand{\wfbody}[4]{\GCj \vdash^{#2}_{#1} \Unit{#3}{#4}}
\newcommand{\wfbodyG}[4]{\GC \vdash^{#2}_{#1} \Unit{#3}{#4}}
\newcommand{\wfgs}[2]{\vdash_{\mathsf{g}} #1 \mathbin{;} #2}
\newcommand{\denote}[3]{\Jc{#1} \vdash #2 \leadsto #3}
\newcommand{\wftype}[2]{\Jc{#1} \vdash #2}
\newcommand{\udenote}[3]{\Jc{#1} \vdash #2 \Downarrow #3}
\newcommand{\udenotep}[4]{\Jc{#1} \vdash_{#2} #3 \Downarrow #4}

\newcommand{\lkmod}[3]{#1 \ni \ix{#2} \leftarrow \cmode{#3}}
\newcommand{\gclk}[2]{\GC \ni #1 \mapsto #2}

\newcommand{\Dup}[2]{{\uparrow^{#1}}(#2)}
\newcommand{\Ddown}[2]{{\downarrow^{#1}}(#2)}
\newcommand{\Dlz}[1]{l_{#1}}
\newcommand{\DLU}[1]{\mathsf{U}@\{\omega^2{+}#1\}}
\newcommand{\DU}[1]{\mathsf{U}@\{#1\}}
\newcommand{\DL}[1]{\mathsf{L}@#1}
\newcommand{\Dlv}[2]{#1 \sqcup #2}
\newcommand{\DPi}[3]{\Pi(#1, #2, #3)}

\newcommand{\DMem}[2]{#1 \mathbin{\triangleright} #2}

\newcommand{\Dglob}[1]{\mathsf{glob}(#1)}
\newcommand{\Dproj}[2]{\pi_{#1}\,#2}
\newcommand{\DMg}[2]{\mathsf{g}(#1, #2)}
\newcommand{\DMl}[3]{\langle #1 \vdash #2, #3 \rangle}
\newcommand{\Dsuc}[1]{\mathsf{suc}(#1)}
\newcommand{\Dmax}[2]{\mathsf{max}(#1, #2)}
\newcommand{\Dreal}[1]{\lfloor #1 \rfloor}

\newcommand{\envm}[2]{#1^{\mathsf{m}}(#2)}

\newcommand{\intpm}[2]{\ensuremath{\llbracket #1 \rrbracket^{\mathsf{m}}(#2)}}
\newcommand{\intpc}[3]{\ensuremath{\llbracket #1 \vdash #2 \rrbracket^{\mathsf{c}}(#3)}}
\newcommand{\intpb}[2]{\ensuremath{\llbracket #1 \rrbracket^{\mathsf{b}}(#2)}}
\newcommand{\dapp}[2]{#1 \cdot #2}
\newcommand{\mapp}[2]{#1 \cdot_{\mathsf{m}} #2}
\newcommand{\tsel}[2]{\mathsf{sel}_{\mathsf{t}}(#1, #2)}
\newcommand{\msel}[2]{\mathsf{sel}_{\mathsf{m}}(#1, #2)}

\newcommand{\initenv}[1]{\rho_{#1}}

\newcommand{\us}[1]{#1}
\newcommand{\ulg}[1]{\omega^2{+}#1}
\newcommand{\PUniv}[1]{\mathcal{U}_{#1}}

\newcommand{\PLvl}{\textsf{Lvl}}
\newcommand{\PLv}[1]{\textsf{Lvl}_{#1}}

\newcommand{\PMod}{\textsf{Mod}}
\newcommand{\inper}[3]{#1 \approx #2 \in #3}
\newcommand{\inperr}[4]{#1 \approx #2 \in #3 \searrow #4}
\newcommand{\psubt}[3]{#1 <:_{#3} #2}
\newcommand{\plvle}[2]{#1 \sqsubseteq #2}
\newcommand{\ctxper}[3]{#1 \approx #2 \searrow #3}
\newcommand{\pchain}[2]{\{#1\} \subseteq #2}
\newcommand{\semeq}[4]{#1 \vDash #2 \approx #3 : #4}

\newcommand{\semmod}[3]{#1 \vDash_{\mathsf{m}} #2 \approx #3}

\newcommand{\Uglu}[1]{\mathcal{U}^{*}_{#1}}
\newcommand{\glum}{\mathrel{\text{\textregistered}}}
\newcommand{\gluty}[3]{#1 \vdash #2 \glum #3}
\newcommand{\gluel}[5]{#1 \vdash #2 : #3 \glum #4 \in #5}
\newcommand{\gluret}[3]{#1 \in \Uglu{#2} \searrow #3}
\newcommand{\wkk}[3]{#1 \vdash_{\mathsf{k}} #2 : #3}
\newcommand{\glusb}[4]{#1 \vdash #2 \glum #3 \in #4}
\newcommand{\gluctx}[2]{#1 \searrow #2}
\newcommand{\sound}[3]{#1 \Vdash #2 : #3}
\newcommand{\ainfer}[3]{\Jc{#1} \vdash #2 \Rightarrow #3}
\newcommand{\acheck}[3]{\Jc{#1} \vdash #2 \Leftarrow #3}
\newcommand{\asubtyp}[3]{\Jc{#1} \vdash_{\mathsf{a}} #2 \subseteq #3}
\newcommand{\awfmod}[2]{\Jc{#1} \vdash_{\mathsf{a}} #2}
\newcommand{\runcmd}[6]{#1 \mathbin{;} #2 \vdash_{#3} #4 \Longrightarrow #5 \mathbin{;} #6}
\newcommand{\runcmds}[6]{#1 \mathbin{;} #2 \vdash_{#3} #4 \Longrightarrow^{*} #5 \mathbin{;} #6}

\newcommand{\rocqbase}{https://hustmphrrr.github.io/McTT/ext/mutual-and-nested/}
\definecolor{rocqlink}{HTML}{1F5FA8}
\newcommand{\rocq}[3]{\href{\rocqbase Mctt.#1.html\#\detokenize{#2}}{\textcolor{rocqlink}{#3}}}
\newcommand{\rocqpage}[2]{\href{\rocqbase Mctt.#1.html}{\textcolor{rocqlink}{#2}}}

\makeatletter
\def\@listI{\leftmargin\leftmargini
            \parsep\z@ \@plus\p@
            \topsep 3\p@ \@plus1\p@ \@minus1\p@
            \itemsep \parsep}
\let\@listi\@listI
\@listi
\makeatother

\makeatletter
\g@addto@macro\normalsize{%
  \abovedisplayskip 5\p@ \@plus2\p@ \@minus2\p@
  \belowdisplayskip \abovedisplayskip
  \belowdisplayshortskip 3\p@ \@plus2\p@ \@minus1\p@}
\g@addto@macro\small{%
  \abovedisplayskip 4\p@ \@plus2\p@ \@minus2\p@
  \belowdisplayskip \abovedisplayskip
  \belowdisplayshortskip 3\p@ \@plus2\p@ \@minus1\p@}
\makeatother
\normalsize

\begin{document}

\maketitle

\begin{abstract}
  Modularity is key to organizing code, providing abstraction, and enabling reuse. %
All proof assistants provide modularity features in some form, but often only in the
front end, and foundational studies of type theories typically exclude these features
from their cores. %
We present \McTTmod, an end-to-end verified proof assistant implemented in Rocq, with
three modularity features in its core: Agda-style parameterized modules with aliases,
universe polymorphism with first-class cumulative levels, and records with companion
modules. %
Using normalization by evaluation over an untyped domain model, we prove that \McTTmod
enjoys normalization, decidability of type checking, and
consistency. %
We thereby show that the interactions among these modularity features do not
jeopardize these properties. %

\end{abstract}

\section{Introduction}\labeledit{sec:intro}

Modularity is a key concept in every software system. %
As early as 1972, Parnas~\cite{DBLP:journals/cacm/Parnas72a} pointed out that splitting a
system into modules not only decomposes the development into multiple files, but also
encapsulates a design decision in each module. %
In modern software practice, module systems serve multiple purposes. %
The most rudimentary use of modules is to \emph{organize} code, thereby improving
users' understanding and easing maintenance. %
A module packages related definitions and functions together and exposes a common set
of interfaces. %
Users are thus able to understand and work on a functional subset without
understanding the whole system. %
Moreover, modules provide \emph{abstraction} layers. %
A module allows maintainers to freely swap implementation details, as long as the
interface contracts are respected. %
It is not an exaggeration to say that modern software rests on the abstraction that module systems provide. %
Finally, modules also enable \emph{code reuse}. %
The functional programming community has explored higher-order functions and
parameterized modules~\cite{DBLP:journals/cj/Hughes89,DBLP:conf/lfp/MacQueen84} to
improve code reuse, and
higher-order modules~\cite{DBLP:conf/popl/Leroy95,DBLP:conf/popl/DreyerCH03} support
further reuse by parameterizing modules over modules. %
Type classes, in turn, offer a convenient, light-weight form of ad-hoc polymorphism and have been
adopted in many systems~\cite{DBLP:conf/popl/WadlerB89}. %

Modularity is equally important, if not more so, in proof assistants. %
Mathematics is modular by nature: one develops operations and properties around
definitions, introduces further definitions on top of existing ones, and iterates. %
Many formalized mathematical libraries therefore benefit from the
modularity provided by their proof
assistants~\cite{assia_mahboubi_2021_4457887,DBLP:conf/tphol/GarillotGMR09,DBLP:journals/mscs/SpittersW11,DBLP:conf/cpp/X20}. %
Modularity is even more important in software verification projects, as software
evolves over time, and proofs must change along with the programs they
verify~\cite{DBLP:journals/ftpl/RingerPSGT19,DBLP:journals/tocs/KleinAEMSKH14,DBLP:conf/cpp/WoosWATEA16,DBLP:conf/kbse/CelikPG17}. %
All mainstream proof assistants provide some form of module system. %
Rocq~\cite{rocq} implements an ML-style module system with signatures and
functors~\cite{DBLP:conf/tphol/Chrzaszcz03}, together with sections; %
Agda~\cite{agda,DBLP:conf/tphol/BoveDN09} implements a light-weight system of
parameterized modules, whose parameters are ordinary telescopes, just like the arguments of
functions~\cite[Ch.~4]{norell_towards_2007}; %
and Lean~\cite{DBLP:conf/cade/Moura021} has no parameterized modules, but instead
provides namespaces, akin to Rocq's sections, whose \texttt{variable}s are abstracted
over the definitions that use them. %

Though modules are a necessity in practical systems, foundational studies of type
theories often exclude modularity from their cores. %
Type-theoretic studies and their mechanizations are typically based on terms and types
under a de Bruijn-indexed local context, together with the features they focus on. %
In an implementation, by contrast, these features unavoidably interact with modules. %
Established properties such as normalization, decidability of type checking, and
consistency therefore do not technically cover the complications introduced by module
systems. %
In practice, modularity features are often perceived as ``front-end'' features: they
are either handled by the elaborator, or added to the kernel as trusted components
without formal justification. %
Notable exceptions include the work of
Pollack, Coquand et al., and Luo~\cite{DBLP:journals/fac/Pollack02,DBLP:conf/tlca/CoquandPT03,DBLP:conf/types/Luo08},
which study records as modules. %
Nevertheless, none of them studies the interaction among top-level modules, universe
polymorphism, and records, the very features that the kernels of modern proof
assistants handle directly. %

In this paper, we direct our attention to \McTT~\cite{DBLP:journals/pacmpl/0001GHP25},
an experimental platform for implementing type theory in Rocq. %
It implements a normalization-by-evaluation (NbE) algorithm \`a
la Abel~\cite{abel_normalization_2013}, based on an untyped domain model, together with
a verified type-checking algorithm. %
In its original form, it supports a full cumulative universe hierarchy, together with
$\Pi$ types and natural numbers as its basic data types. %
Notable results of \McTT are the completeness and soundness theorems of NbE:
equivalent terms compute to equal normal forms, and every well-formed term is
equivalent to its normal form. %
We introduce \McTTmod, an extension of \McTT with three important modularity features:
an Agda-style parameterized module system, universe polymorphism, and dependently
typed records. %

\subsection{Global and Local Parameterized Modules}\label{sec:intro:modules}

Inspired by Agda, we equip \McTT with a light-weight and convenient parameterized
module system. %
A module can be defined either at the top level or locally, e.g.\ in a let binding, and
a module file \mcttinline{X} is loaded with the command \mcttinline{import X}. %
Like a function, a module can take an arbitrary telescope, and modules can be nested
arbitrarily. %
The telescopes of modules are organized as in Agda: \mcttinline{X.foo} interpolates the
telescope of the module \mcttinline{X} as function parameters of \mcttinline{foo}. %
Telescopes can also be discharged by supplying the arguments either to the module
directly or to the member access, so that \mcttinline{(X y z).foo} is valid and
equivalent to \mcttinline{X.foo y z}. %
Their equivalence is guaranteed by the soundness theorem of NbE. %
In addition, \McTTmod supports module aliases such as \mcttinline{module Xy := X y} and
\mcttinline{module Xyz := Xy z}, which are convenient when the aliased module
applications are used frequently. %
\McTTmod's modules resemble Agda's only superficially. %
Agda's modules are merely a front-end feature, where functions in the same module are
identified by the common prefix of their global identifiers. %
In contrast, \McTTmod's modules are part of the core theory. %
Their complex interactions are covered by the normalization and consistency theorems,
so their correctness does not rely on a trusted elaborator. %
  
\subsection{Universe Polymorphism with \texorpdfstring{$\omega^2 + \omega$}{ω²+ω} Universes}\label{sec:intro:univ}

Modules alone, however, would still leave \McTTmod insufficient for a practical
library, where data structures are universe-polymorphic. %
\McTTmod's universe polymorphism strengthens Agda-style semi-lattice
universes~\cite{DBLP:journals/pacmpl/DanielssonFK26} with cumulativity and covariant
subtyping, and thereby also provides a working reference for Agda's cumulative mode. %
Universe levels are first-class terms of type \mcttinline{Level@n} for a natural
number literal \mcttinline{n}, and \mcttinline{Level@n} itself resides in
\mcttinline{Type@0}. %
A level of \mcttinline{Level@n} indexes universes below $\omega \cdot n + \omega$, and
a small universe \mcttinline{Type@{t}} may be indexed by an arbitrary term
\mcttinline{t} of a level type. %
Indexing level types by natural numbers also introduces an $\omega^2$-large universe
hierarchy, in which a large universe must have the form \mcttinline{Type@{ω^2+n}}. %

\subsection{Records and Companion Modules}\label{sec:intro:records}

In type theory, records are the standard way to bundle definitions and properties
together, as is common practice in Agda~\cite{DBLP:conf/cpp/HuC21,Daggitt2025}. %
Records are similar to modules in that later fields depend on earlier ones, and, as in
Agda, they are also accompanied by modules. %
For convenience, the elaborator is extended to translate a member access
\mcttinline{p.x} on a record into an access to its companion module. %
Since a module may accept a record, instantiating it corresponds
to applying a module functor in Rocq, with records corresponding to module
signatures. %
Computationally, records admit $\beta$ rules for projections and the $\eta$ rule for
expansions. %

\subsection{Mechanization}\label{sec:intro:mech}

All features are covered by the meta-theory and the verified implementation in Rocq,
with no extra assumptions. %
We prove that NbE remains sound and complete with the global context and the module
stack in the judgments, and that consistency holds when no axiom is
declared. %
We also show that all executable components, e.g.\ the type checker and the
command executor, respect their declarative specifications. %
Altogether, the extracted executable is sound and complete end to end, trusting only
the extractor, the OCaml driver, which performs file IO and lexing with OCamllex, and
OCaml. %

\subsection{Contributions}\label{sec:intro:contrib}

Concretely, we make the following contributions:
\begin{itemize}
\item We present the syntactic judgments of \McTTmod, an extension of \McTT with
  global and local parameterized modules, universe polymorphism, and records
  (\Cref{sec:syntax}). %
\item We develop a semantics showing that the complex features of \McTTmod coexist
  coherently. %
  We model all three features in the semantics (\Cref{sec:semantics,sec:fund:per}). %
  To keep the syntactic system minimal, we introduce a technique, the four-value
  pattern, to avoid explicit substitutions (\Cref{sec:fund:four-val}). %
  We then give precise definitions of the semantic judgments and prove their
  fundamental theorems. %
  Completeness and soundness of NbE and consistency follow as consequences with no
  axiom postulated. %
\item We develop an end-to-end verified pipeline for \McTTmod in Rocq
  (\Cref{sec:impl}). %
  \McTTmod's implementation is optimized by a \emph{refinement} of its declarative
  specification, enabling practical development using \McTTmod. %
\item We showcase a standard library for \McTTmod (\mcttinline{Prelude}), which
  combines all features and provides basic data structures, their operations, and
  their properties. %
\end{itemize}
This paper is accompanied by an artifact with the Rocq development and the
\mcttinline{Prelude} library~\cite{mcttmod}. %
This paper includes \href{\rocqbase}{\textcolor{rocqlink}{hyperlinks}} to corresponding locations in an online Rocq web
site. %
The same web site is also available in the \texttt{html/} folder.

\section{\McTTmod in Action}\labeledit{sec:action}

Before diving into the technical development, we showcase \McTTmod with real examples. %
This demo can be reproduced in a local build. %
In \McTTmod, a module file begins with a top-level module declaration. %
We assume the demo is stored in a file called \texttt{Demo.mctt}:
\begin{mctt}
module Demo where (* The header matches file name. *)
import Prelude::Builtin::Nat use (Nat)  import Prelude::Arith::Plus use (plus)
import Prelude::Data::List use (List)
\end{mctt}
Let us first prepare our demo by importing the necessary definitions. %
The \mcttinline{import} command loads a module file. %
Module file dependencies are required to be acyclic; otherwise, cycle detection rejects the
current module file. %
The optional \mcttinline{use} keyword imports the given list of names into the current
module. %
Here we import the \mcttinline{Nat} type, the \mcttinline{plus}
function, and the \mcttinline{List} type from \mcttinline{Prelude}. %
Note that \mcttinline{use} is directly handled by the core. %
For example, \mcttinline{use (Nat)} inserts the following command, using
\mcttinline{def} to create a global binding:
\begin{mctt}
private def Nat : Type@0 := Prelude::Builtin::Nat.Nat end
\end{mctt}
\mcttinline{Nat} and \mcttinline{List} are defined inductively as usual, but we will not
discuss how they are handled in this paper. %
Unlike Agda, we distinguish module paths from parenthood. %
A module \texttt{X.Y} is ambiguous in Agda: it could be a module with path
\texttt{X/Y}, or a submodule \texttt{Y} in a module \texttt{X}. %
In \McTTmod, we use \mcttinline{::} for the former, and \mcttinline{.} for member
accesses. %
This distinction gives more accurate semantics to the module system. %

\subsection{Global and Local Modules}\labeledit{sec:action:modules}

An inductive type is also a module of its constructors, and the \mcttinline{open}
commands bring the constructors into scope. %
Using \mcttinline{export} instead would make the bindings public.
\begin{mctt}
open Nat use (zero; succ)  open List use (nil; cons)
\end{mctt}
A submodule can be arbitrarily nested and take an arbitrary telescope, just like a
function:
\begin{mctt}
module Iter (A : Type@0) (f : forall (x : A) -> A) where
  def twice (x : A) : A := f (f x) end
  def thrice (x : A) : A := f (twice x) end
end
\end{mctt}
Outside of \mcttinline{Iter}, the telescope of \mcttinline{Iter} becomes the leading
parameters of its members, and it can be discharged either at the member access or at
the module. %
Here we use \mcttinline{eval} to normalize terms:
\begin{mctt}
eval Iter.twice Nat (plus 3) 1     (* 7 *)
eval (Iter Nat (plus 3)).twice 1   (* 7; a form not supported by Agda *)
\end{mctt}
Module aliasing conveniently assigns a (partial) module application to a name:
\begin{mctt}
module AddThree := Iter Nat (plus 3)   eval AddThree.thrice 1   (* 10 *)
\end{mctt}
Finally, a module can also be defined locally in a let binding. %
The body of a local module may use \mcttinline{open} and introduce more bindings:
\begin{mctt}
eval let module Doubler (n : Nat) where
         open AddThree use (twice)
         def result : Nat := twice n end
     end in Doubler.result 4 end   (* 10 *)
\end{mctt}

\subsection{Universe Polymorphism}\labeledit{sec:action:univ}

Universe levels are first-class terms, so a module becomes universe-polymorphic by
taking a level as an ordinary parameter. %
\mcttinline{PIter} is \mcttinline{Iter}'s polymorphic counterpart:
\begin{mctt}
module PIter (u : Level) (A : Type@{u}) (f : forall (x : A) -> A) where
  def twice (x : A) : A := f (f x) end
end
eval PIter.twice 0l Nat (plus 3) 1   (* 7; 0l and 1l are level literals.  *)
eval PIter.twice 1l Type@0 (fun (X : Type@0) -> forall (x : X) -> X) Nat
  (* forall (x : forall (y : Nat) -> Nat) (z : Nat) -> Nat *)
\end{mctt}
\mcttinline{Level} is just an alias for \mcttinline{Level@0}. %
The types of levels \mcttinline{Level@n} reside in \mcttinline{Type@0}, so a universe
may be indexed by an arbitrary computation on levels:
\begin{mctt}
def ofNat (n : Nat) : Level :=
  elim n at y -> Level | zero => 0l | succ p, r => succl r end
end
eval Type@{ofNat 3}   (* Type@3 : Type@4 *)
\end{mctt}
The \mcttinline{ofNat} function computes a \mcttinline{Level} from a natural number recursively,
e.g.\ \mcttinline{ofNat 2} and \mcttinline{ofNat 10} output \mcttinline{2l} and
\mcttinline{10l}, respectively. %
This behavior is akin to that of Danielsson et al.~\cite{DBLP:journals/pacmpl/DanielssonFK26}. %
In addition, \McTTmod's universes are cumulative:
\begin{mctt}
def lift (u : Level) (A : Type@{u}) : Type@{succl u} := A end
\end{mctt}
In general, a level of \mcttinline{Level@n} indexes universes below
$\omega \cdot n + \omega$. %
Hence, a type that quantifies over \mcttinline{Level} lives in the universe at
\mcttinline{omega}, which suffices for most proving activities:
\begin{mctt}
eval forall (u : Level) -> Type@{u}                       (* : Type@omega *)
\end{mctt}
Above all small universes sit the large universes, of the form
\mcttinline{Type@{omega^2+n}}:
\begin{mctt}
eval Type@{omega^2}                                       (* : Type@{omega^2+1} *)
\end{mctt}

\subsection{Records}\labeledit{sec:action:records}

Records in \McTTmod are just like Agda's. %
The following defines the algebra of \mcttinline{Monoid} (laws elided):
\begin{mctt}
record Monoid (u : Level) : Type@{succl u} where
  carrier : Type@{u};
  op : forall (x : carrier) (y : carrier) -> carrier;
  unit : carrier
with
  def double (x : carrier) : carrier := op x x end
end
\end{mctt}
Records are regarded as modules. %
The \mcttinline{with} keyword separates the field declarations from an additional module
body, which provides additional structure and in which the record fields are visible. %
By accepting a record, a parameterized module provides a light-weight counterpart
of Rocq's module signature-functor pattern: 
\begin{mctt}
module Fold (u : Level) (M : Monoid u) where
  def foldr (l : List u M.carrier) : M.carrier :=
    elim l at z -> M.carrier | nil => M.unit | cons x xs, r => M.op x r end
  end
end
\end{mctt}
The \mcttinline{foldr} function intuitively converts a list \mcttinline{[x0, ..., xn]}
to \mcttinline{M.op x0 (... (M.op xn M.unit))}. %
The function is defined by a recursive \mcttinline{elim}ination of the input
\mcttinline{l}ist, where the \mcttinline{nil} case returns \mcttinline{M.unit} and the
\mcttinline{cons} case combines the head \mcttinline{x} with the recursive result
\mcttinline{r}. %
Therefore, we can plug in any instance of \mcttinline{Monoid} and use \mcttinline{foldr}. %
We first show that natural numbers with addition form a \mcttinline{Monoid}: 
\begin{mctt}
def additive : Monoid 0l :=
  record Monoid 0l where carrier := Nat; op := plus; unit := 0 end
end
eval additive.op 2 3            (* 5 *)  eval additive.double 4          (* 8 *)
\end{mctt}
Instantiating \mcttinline{Fold} lets us fold a list of \mcttinline{Nat}s:
\begin{mctt}
eval (Fold 0l additive).foldr (cons 0l Nat 1 (cons 0l Nat 2 (nil 0l Nat))) (* 3 *)
\end{mctt}

\section{A High-level Overview of Techniques}\labeledit{sec:overview}

This section provides a high-level technical highlights. %
\Cref{sec:syntax,sec:semantics,sec:fund} expands the discussions. %

\subsection{From Explicit to Meta-Level Substitutions}\labeledit{sec:overview:subst}

One design obstacle on the way to \McTTmod is explicit
substitutions~\cite{DBLP:conf/popl/AbadiCCL90}. %
In contrast to traditional meta-level substitutions, which are functions on syntax,
explicit substitutions are part of the syntax itself:
\[
  s, t \in \Exp ::= \cdots \sep t[\sigma] \qquad \sigma \in \Subst
\]
Their behavior is defined by inference rules of the equivalence judgment. %
For example, the identity rule derives ${t[\id]} \approx {t}$ for a well-typed term
$t$. %
\McTT inherits explicit substitutions from Abel~\cite{abel_normalization_2013} to simplify
the NbE proof by \emph{delaying} substitutions, so that their application timing
matches up with evaluation. %
To see why, consider the $\beta$ rule $(\Lam{}{M})\;N \approx M[\sbext{N}]$. %
The correctness proof must relate the evaluations of both sides. %
The left-hand side gives the evaluations of $M$ and $N$. %
With meta-level substitutions, evaluating the right-hand side requires first computing
$M[\sbext{N}]$, a term distinct from both $M$ and $N$, and then evaluating the
result. %
The relation between the results of evaluating $M$ and $N$ and that of evaluating
$M[\sbext{N}]$ is not obvious. %
With explicit substitutions, by contrast, the evaluation of substitutions is \emph{defined}
by $\intp{M[\sigma]}{\rho} ::= \intp{M}{\intp{\sigma}{\rho}}$. %
Given this equation, the right-hand side of the $\beta$ case becomes
$\intp{M[\sbext{N}]}{\rho} = \intp{M}{\rho, \intp{N}{\rho}}$, trivializing the case. %

Nevertheless, this design comes at a cost: \McTT's syntactic system requires seven
mutually inductive judgments, as opposed to four in the minimal formulation with
meta-level substitutions, and more than twice as many rules. %
Supporting modularity features would compound this cost significantly with additional
judgments and rules. %
Explicit substitutions thus make the system substantially more difficult to
understand, and to extend. %
As a first step, we adopt meta-level substitutions, so that the
syntactic system becomes minimal. %
Substitution laws become propositional equalities,
instead of definitional equalities. %

The price is paid in the semantics: without explicit substitutions, the commutativity
$\intp{M[\sigma]}{\rho} = \intp{M}{\intp{\sigma}{\rho}}$ does not hold by definition,
or from the semantics. %
Both sides evaluate to different semantic values~\cite[Sec. 3.5]{abel_normalization_2013}, which can only be related by \McTT's
partial equivalence relation (PER) semantics. %
The solution is therefore to fold the \emph{four-value pattern} into the semantic
judgments to encode the commutativity equation as an invariant:
for related substitutions $\sigma, \sigma'$ and related environments $\rho, \rho'$,
the four values
\[
  \intp{M[\sigma]}{\rho},\; \intp{M}{\intp{\sigma}{\rho}},\;
  \intp{M'}{\intp{\sigma'}{\rho'}},\; \intp{M'[\sigma']}{\rho'}
\]
are pairwise related, where the evaluation of a substitution is defined pointwise:
$\intp{\sigma}\rho(x) ::= \intp{\sigma(x)}\rho$. %
Notably, the outer pairs encode the commutativity equality as semantic relations, and
the fundamental theorem (\Cref{thm:fund}) then shows that every well-typed term
satisfies the invariant. %
Compared to \McTT, the completeness proof of NbE in \McTTmod becomes larger, while the
soundness proof becomes slightly smaller. %
Overall, the NbE proof is slightly larger, but we now have a manageable and minimal
formulation in the core system. %
We discuss the pattern and changes to the semantic judgments further in
\Cref{sec:fund:four-val}. %

\subsection{Modules in the Core}\labeledit{sec:overview:modules}

In Agda, the elaborator erases modules before the core: members become fully qualified
names, and module applications become copies of members. %
Module erasure is thus part of the trusted base. %
In contrast, modules in \McTTmod are fully covered by the meta-theory. %
To this end, besides the local de Bruijn context $\Gamma$, each judgment is indexed by
the global context $\Theta$ of loaded module files and the module stack $\Xi$, which
tracks the submodules being defined. %
Module expressions take the following forms: a fully qualified path
(\mcttinline{X::Y}), a submodule access (\mcttinline{X.Y}), a module application
(\mcttinline{X y}), a local module variable, and a local module object. %
Internally, global and local modules are distinguished. %
A global module is stored in $\Theta$ (a module file) or $\Xi$ (submodules in a module
file), and is a collection of closed definitions, because each entry has been
abstracted over the telescopes of its enclosing modules. %
That is why in \Cref{sec:action:modules}, \mcttinline{Iter.twice} takes the parameters
of \mcttinline{Iter} first. %
In contrast, local modules capture ambient telescopes as well, so accessing a member
means replacing references to all prior members with their bodies. %
Therefore, local modules are subject to various constraints; for example, they do not
accept new types or opaque bindings (introduced by \mcttinline{abstract}). %

The key syntactic operation on modules is the resolution of module expressions
(\Cref{sec:syntax:resolution}). %
It resolves a well-formed module expression either to a path to a global module, or to
a local module object. %
Term member accesses then read their types and definitions off the result of
resolution. %
The correctness of resolution therefore determines the correctness of the $\delta$
reductions of named bindings, and thus that of the NbE algorithm. %
In the semantics, module expressions evaluate to module values
(\Cref{sec:semantics:eval}), which mirror the two
outcomes of resolution: a path with the values of its arguments, or a closure of a
local module. %
To model local modules and module expressions, module values are also related by a
separate PER model (\Cref{fig:sem:mod}), which the semantic reasoning about
$\delta$-reductions then requires. %

\subsection{Universe Polymorphism}\labeledit{sec:overview:univ}

While implementing universe polymorphism, we noticed that Agda's join-semilattice
level structure interacts very nicely with \McTT's cumulativity. %
In Agda without cumulativity, a definition over types \mcttinline{A} and
\mcttinline{B} is in general parameterized over their universe levels. %
In \McTTmod, both types fit in the universe at a single, higher level. %
When porting definitions from Agda to \McTTmod, cumulativity thus reduces their
universe-level parameters to at most one. %
Moreover, placing every \mcttinline{Level@n} in \mcttinline{Type@0} gives the
flexibility to index universes by arbitrary computations on levels, e.g.\
\mcttinline{ofNat} in \Cref{sec:action:univ}. %

To model universe polymorphism, we separate the semantics into two tiers, one for
small universes and one for large ones. %
A small universe \mcttinline{Type@{t}} is indexed by a level term \mcttinline{t}, whose
value may be neutral, and the large universes sit above all small ones. %
Accordingly, the PER model (\Cref{sec:fund:per}) is indexed by a universe index, which is either a small
index at an $n$-tuple of natural numbers, or a large index at a natural number. %
Small universes are compared by the order of the normal forms of their levels, so the
level equations (\Cref{sec:syntax:judgments}),
e.g.\ the commutativity and idempotence of joins, are respected by the semantics. %
After an initial implementation with $\omega + \omega$ universes, we noticed that the
semantics scale naturally to $\omega^n + \omega$ universes for any fixed $n$, and we
scale \McTTmod to $n = 2$ as a proof of concept. %

\subsection{Records}\labeledit{sec:overview:records}

Records are modelled in a rather routine way. %
A record type at its parameters is a type former, a record value is a tuple of its
fields and admits the $\eta$ rule, and projections compute by $\beta$. %
Each record type has its companion module, which is also modelled in the core and is
handled exactly like any other global module. %
However, we have not found a way to fit record accesses \mcttinline{r.foo}, where
\mcttinline{r} is a term of some record type, into the core alongside the other module
access patterns, because finding the companion module of \mcttinline{r} requires type
information to which NbE has no access. %
Currently, record accesses are provided by the typed elaboration phase:
\mcttinline{r.foo} is elaborated into a module access based on \mcttinline{r}'s
type. %
For instance, \mcttinline{additive.double} in \Cref{sec:action:records} becomes
\mcttinline{(Monoid 0l additive).double}. %
We see this problem as evidence of how an overly powerful elaborator can blur a
clearly defined core language, a situation commonly found in practice. %

\section{Syntactic System of \McTTmod}\labeledit{sec:syntax}



\subsection{Syntax}\label{sec:syntax:syn}

We begin the discussion with the core representations of expressions:
\begin{center}
$\begin{array}{lrcrcl}
    \multicolumn{6}{l}{\text{De Bruijn indices } d \in \N \qquad
      \text{Name labels } x, y, f \in \text{String} \qquad
  \text{\rocq{Core.Syntactic.Syntax}{path}{Paths} } p, q \in \text{List String}} \\
    \text{\rocq{Core.Syntactic.Levels.Ordinals}{o2}{Ordinals}} & & & o & ::= & \llit{i}{j} \quad (i, j, k \in \N) \\
    \text{\rocq{Core.Syntactic.Syntax}{exp}{Expressions}} & \cat{Exp} & \ni & A, B, & ::= &
      \LUniv{i} \mid \Univ{M} \hfill\enspace \text{(universes)} \\
    & & & M, N, & \mid & \LevelT{k} \mid o \mid \succl{M} \mid \maxl{M}{N} \hfill\enspace \text{(levels)} \\
    & & & S & \mid & \Let{A}{M}{N} \mid \LetMod{U}{N} \qquad\hfill\enspace \text{(let bindings)} \\
    & & & & \mid & \RecT{p} \mid \Tuple{A}{\overrightarrow{f \leftarrow M}} \mid \Proj{M}{f} \hfill\enspace \text{(records)} \\
    & & & & \mid & \ix{d} \mid  \Mem{H}{x} \mid \cdots \hfill\enspace \text{(variables and member accesses)} \\
    \text{\rocq{Core.Syntactic.Syntax}{modexp}{Mod. exp.s}} & \cat{ModExp} & \ni & H & ::= &
    p \mid \ix{d} \mid \Mem{H}{y} \mid H\;N \mid \MLit{U}
\end{array}$
\end{center}
$\Univ{M}$ and $\LUniv{i}$ denote small and large universes respectively, where small
universes are indexed by arbitrary terms. %
Universe levels are regular terms: level literals $o$, the successor $\succl M$, and
the join/max $\maxl M N$. %
We support two forms of let bindings: $\Let{A}{M}{N}$ binds $M$ of type $A$ to $\ix 0$
in body $N$, and $\LetMod{U}{N}$ binds a module to $\ix 0$ instead. %
Records are typical: a record type knows its fully qualified path, a record value is a
vector of fields, and a projection selects a field. %
Finally, we use de Bruijn indices for variables ($\ix{d}$), and the dot accessor
$\Mem H x$ to access the field $x$ of the module expression $H$. %
The latter has five cases: a path pointing to a global module, an index to a local
module, an access to a submodule, a module application, and a unit $U$ itself. %
We omit the usual constructs like $\Pi$ and applications for space. %
The support for the true and false types ($\top$ and $\bot$) and for inductive types is
also elided. %
Conventionally, we use $M$ and $N$ for terms, $A$ and $B$ for types, and $S$ for
universes. %

Next we consider the syntax related to modules. 
\begin{center}\setlength{\arraycolsep}{1.5pt}
$\begin{array}{lrcrcl}
    \text{\rocq{Core.Syntactic.Syntax}{gmod}{Mod. bodies}} & \cat{Body} & \ni & \Phi & ::= &
      \cdot \mid \Phi, \Ent{y}{\mathcal{E}} \mid \Phi, \Open{H}{\vec f} \\
    \text{\rocq{Core.Syntactic.Syntax}{moddef}{Mod. def.s}} & \cat{ModDef} & \ni & D & ::= &
      \BodyO{\Phi} \mid \BodyC{\Phi} \mid \Alias{H} \\
    \text{\rocq{Core.Syntactic.Syntax}{gentry}{Entries}} & \cat{Entry} & \ni & \mathcal{E} & ::= &
      \EDef{\fopq}{\fpriv}{A}{M} \mid \EAx{\fpriv}{A} \mid \EMod{\fpriv}{U} \mid \ERec{\fpriv}{\Sigma}{\Phi} \\
    \text{\rocq{Core.Syntactic.Syntax}{ctx}{Contexts/Telescopes}} & \cat{Ctx} & \ni & \Gamma, \Delta & ::= &
      \cdot \mid \Gamma, A \mid \Gamma, \cdefe{A}{M} \mid \Gamma, \cmode{U}  \\
    \text{\rocq{Core.Syntactic.Syntax}{record_decl}{Records}} & \cat{Record} & \ni & \Sigma & ::= & (\Delta) : S\;\{\overrightarrow{f : T}\} \qquad
      \text{\rocq{Core.Syntactic.Syntax}{gunit}{Units}}\;\; \cat{Unit} \ni U \mathrel{::=} \Unit{\Delta}{D} \\
  \end{array}$
\end{center}
In \McTTmod, all definitions are organized in a sequence of entries as a
body $\Phi$. %
An entry is either a definition, an axiom, a nested submodule, or a record declaration
$\Sigma$ with its module body $\Phi$. %
The flag $\fpriv$ denotes privacy, where $\fprivate$ is \mcttinline{private} and
$\fpub$ public, and $\fopq$ denotes opacity, where $\fabs$ is \mcttinline{abstract}
and $\ftrans$ transparent. %
A \mcttinline{private} entry $\mathcal{E}$ is only invisible statically; it is
permitted to participate in computation. %
On the other hand, an opaque, \mcttinline{abstract} entry blocks computation. %
This flag simulates \mcttinline{theorem}, where proof bodies are not meant to
reduce. %
The body of a global module may also include \mcttinline{open} commands, which unfold
to more definitions. %
A module definition therefore is either an open body $\BodyO{\Phi}$ for a local
module, where an entry needs to be abstracted over telescopes and previous entries at
its use site, a closed body $\BodyC{\Phi}$ for a global module, where all entries have
been closed over all ambient telescopes, or a module expression for aliasing. %
A context or a telescope $\Gamma$ is a list of local bindings. %
A local variable can be bound to a type, a type associated with a body, or a local
module. %
The latter two are needed to handle let bindings. %
A unit $\Unit\Delta D$ is a module definition $D$ paired with its telescope
$\Delta$. %
A record type's signature $\Sigma$ includes its telescope $\Delta$, its (small)
universe $S$, and its list of fields. %
The optional module $\Phi$ is defined within $\Delta$ and one additional parameter of
that record type. %

Finally we consider the syntax for global contexts and module stacks. 
\begin{center}
$\begin{array}{lrcrcl}
    \text{\rocq{Core.Syntactic.Syntax}{frame_kind}{Frame kinds}} & & & K & ::= & \fkmod \mid \fkrec{\Sigma} \\
    \text{\rocq{Core.Syntactic.Syntax}{gdeps}{Global contexts}} & \cat{GDeps} & \ni & \Theta & ::= & \cdot \mid \Theta, \Ent{p}{U} \\
    \text{\rocq{Core.Syntactic.Syntax}{gstack}{Context stacks}} & \cat{GStack} & \ni & \Xi & ::= & \cdot \mid \Xi, (p, K, U) \\
  \end{array}$
\end{center}
A global context $\Theta$ is an association list mapping paths to (complete) module
units. %
When checking a module file, we also need a context stack $\Xi$ to simulate the
submodule structure. %
In a context stack, each frame associates a fully qualified path $p$ to the current
submodule, with a frame kind $K$ denoting whether it is a plain submodule or a record module,
and $U$, the accumulated unit so far. %
A global context only stores closed units, i.e.\ $\Unit{\Delta}{\BodyC{\Phi}}$.

We use $|\_|$ to measure lengths of lists, e.g.\ $|\Gamma|$ measures the length of the
telescope. %
$\telof{\Xi}$ denotes the concatenation of all telescopes in $\Xi$. %
We write \rocq{Core.Syntactic.Syntax}{ctx_pi}{$\ctxpi{\Delta}{A}$} and \rocq{Core.Syntactic.Syntax}{ctx_fn}{$\ctxfn{\Delta}{M}$} for abstracting a $\Pi$ and a
$\lambda$ over a telescope. %

The absence of explicit substitutions in the syntax suggests that we define \rocq{Core.Syntactic.Syntax}{wk}{meta-level weakenings}
($\varphi \in \cat{Wk}$) and \rocq{Core.Syntactic.Syntax}{sub}{substitutions} ($\sigma \in \cat{Subst}$). %
We write \rocq{Core.Syntactic.Syntax}{exp_wk}{$M[\varphi]$} and \rocq{Core.Syntactic.Syntax}{exp_sub}{$M[\sigma]$} respectively for their actions on terms (and
other objects). %
Weakenings and substitutions are defined in the usual way. %
They support identity ($\id$), and composition ($\circ$). %
We write $\sigma, M$ for extending a substitution. %
One major advantage of meta-level weakenings and substitutions is that their laws
are now propositional equalities, which apply to all objects, not only to well-formed
ones as in \McTT.


\subsection{Module Expression Resolution}\label{sec:syntax:resolution}

\begin{figure}[tp]
\small\omitGC
\[
  \begin{array}{c}
    \inferrule{\gclk{p}{\Unit{\Delta}{\BodyC{\Phi}}}}
                                {\denote{\Gamma}{p}{\Dclosed{p}{\Delta}{\Phi}{\cdot}}}
    \quad
    \inferrule{\lkmod{\Gamma}{d}{U} \\\\ \udenote{\Gamma}{U}{\mathcal{R}}}
                                {\denote{\Gamma}{\ix{d}}{\mathcal{R}}}
    \quad
    \inferrule{\udenote{\Gamma}{U}{\mathcal{R}}}{\denote{\Gamma}{\MLit{U}}{\mathcal{R}}}
    \quad
    \inferrule{\denote{\Gamma}{H}{\mathcal{R}}}{\denote{\Gamma}{H\;N}{\mat{\mathcal{R}}{N}}}
    \\ \noalign{\vskip 0.6ex}
    \inferrule{\denote{\Gamma}{H}{\mathcal{R}} \\\\ \mentry{\mathcal{R}}{y} = \EDef{\ftrans}{\fpriv}{A}{M}}
                                {\denote{\Gamma}{\Mem{H}{y}}{\mread{\mathcal{R}}{y}{\Dterm{A}{M}}}}
    \quad
    \inferrule{\denote{\Gamma}{H}{\mathcal{R}} \\\\
                                 \mentry{\mathcal{R}}{y} = \EDef{\fabs}{\fpriv}{A}{M} \text{/} \EAx{\fpriv}{A}}
                                {\denote{\Gamma}{\Mem{H}{y}}{\mread{\mathcal{R}}{y}{\Dneut{A}}}}
    \quad
    \inferrule{\denote{\Gamma}{H}{\mathcal{R}} \\\\ \mentry{\mathcal{R}}{y} = \EMod{\fpriv}{U} \\
                                 \udenotep{\Gamma}{p?}{U}{\mathcal{R}'}}
                                {\denote{\Gamma}{\Mem{H}{y}}{\mread{\mathcal{R}}{y}{\mathcal{R}'}}}
    \\ \noalign{\vskip 0.6ex}
    \inferrule{\Phi \text{ expands to } \Phi'}{\udenote{\Gamma}{\Unit{\Delta}{\BodyO{\Phi}}}{\Dopen{\Delta}{\Phi'}}}
    \quad
    \inferrule{\denote{\Gamma, \Delta}{H}{\mathcal{R}}}
                                {\udenote{\Gamma}{\Unit{\Delta}{\Alias{H}}}{\mabs{\Delta}{\mathcal{R}}}}
    \quad
    \inferrule{\Phi \text{ expands to } \Phi'}
                                {\udenotep{\Gamma}{q}{\Unit{\Delta}{\BodyC{\Phi}}}{\Dclosed{q}{\Delta}{\Phi'}{\cdot}}}
  \end{array}
\]
\vspace{-11px}
\caption{Module expression resolution and unit resolution ($\Theta; \Xi$ are omitted
  for space)}
\label{fig:syntax:lookup}
\vspace{2px}
\[
  \begin{array}{c}
    \inferrule{\wfgs{\Theta}{\Xi}}{\wfctx{\cdot}}
    \quad
    \inferrule{\hastype{\Gamma}{M}{A}}
                        {\wfctx{\Gamma, \cdefe{A}{M}}}
    \quad
    \inferrule{\wfunit{\Gamma}{U}}{\wfctx{\Gamma, \cmode{U}}}
    \quad
    \inferrule{\wfctx{\Gamma}}{\hastype{\Gamma}{\LUniv{i}}{\LUniv{(1+i)}}}
    \\ \noalign{\vskip 0.6ex}
    \inferrule{\wftype{\Gamma}{A}}{\wfctx{\Gamma, A}}
    \quad
    \inferrule{\hastype{\Gamma}{M}{\LevelT{k}}}{\hastype{\Gamma}{\Univ{M}}{\Univ{\succl{M}}}}
    \quad
    \inferrule{\wfmod{\Gamma}{H} \\ \denote{\Gamma}{\Mem{H}{x}}{\mathcal{R}} \\ \mty{\mathcal{R}} = A}
                        {\hastype{\Gamma}{\Mem{H}{x}}{A}}
    \\ \noalign{\vskip 0.6ex}
    \inferrule{\wfctx{\Gamma}}{\hastype{\Gamma}{\LevelT{k}}{\Univ{0}}}
    \quad
    \inferrule{\hastype{\Gamma}{M}{\LevelT{k}}}{\hastype{\Gamma}{\succl{M}}{\LevelT{k}}}
    \quad
    \inferrule{\hastype{\Gamma}{M}{\LevelT{k}} \\ \hastype{\Gamma}{N}{\LevelT{k}}}
                        {\hastype{\Gamma}{\maxl{M}{N}}{\LevelT{k}}}
    \\ \noalign{\vskip 0.6ex}
    \inferrule{i \le k \\ \wfctx{\Gamma}}{\hastype{\Gamma}{\llit{i}{j}}{\LevelT{k}}}
    \quad
    \inferrule{\hastype{\Gamma}{M}{A} \\ \hastype{\Gamma, \cdefe{A}{M}}{N}{C}}
                        {\hastype{\Gamma}{\Let{A}{M}{N}}{C[\sbext{M}]}}
    \quad
    \inferrule{\wfunit{\Gamma}{U} \\ \hastype{\Gamma, \cmode{U}}{N}{C}}
                        {\hastype{\Gamma}{\LetMod{U}{N}}{C[\sbext{\MLit{U}}]}}
    \\ \noalign{\vskip 0.6ex}
    \inferrule{\wfmod{\Gamma}{H} \\ \denote{\Gamma}{\Mem{H}{x}}{\mathcal{R}} \\
                                                         \mty{\mathcal{R}} = A \\ \mred{\mathcal{R}} = M}
                                                        {\tyeq{\Gamma}{\Mem{H}{x}}{M}{A}}
  \end{array}
\]
\vspace{-11px}
\caption{Rules for local contexts, levels, universes, module access, and lets ($\Theta; \Xi$ are omitted)}
\label{fig:syntax:terms}
\vspace{-10px}
\end{figure}

To move modules from an elaborator feature to the core, at the center of the module
system sits the \emph{module expression resolution} operation
\rocq{Core.Syntactic.Members}{mdenote}{$\denote{\Gamma}{H}{\mathcal{R}}$}. %
This operation takes a module expression $H$ and resolves it to a description: 
\[
  \begin{array}{lrcrcl}
    \text{\rocq{Core.Syntactic.Members}{mdesc}{Descriptions}} & \cat{Desc} & \ni & \mathcal{R} & ::= &
                                                                 \Dterm{A}{M} \mid \Dneut{A} \mid \Dopen{\Delta}{\Phi} \mid \Dclosed{p}{\Delta}{\Phi}{\vec N}
  \end{array}
\]
A description is what a module expression can be resolved to. %
The first two cases $\Dterm A M$ and $\Dneut A$ mean that $H$ is bound to a definition
(with a body $M$ or not). %
The other two cases mean that $H$ is bound to a local, open module, or a global,
closed module respectively. %
A description for a path ($\Dclosed{p}{\Delta}{\Phi}{\vec N}$) also keeps hold of
the telescope $\Delta$ and the body $\Phi$ of the global module, as well as the
sequence of parameters $\vec N$ to discharge the telescope. %

The operation is defined in \Cref{fig:syntax:lookup}. %
To resolve a unit, we also introduce an auxiliary \emph{unit resolution} operation
\rocq{Core.Syntactic.Members}{udenote}{$\udenotep{\Gamma}{p?}{U}{\mathcal{R}}$}, where $p?$ is an optional path. %
If we are resolving an open module literal, then we return its expanded body. %
A \rocq{Core.Syntactic.Members}{body_xp}{body expansion} unfolds all \mcttinline{open} commands to sequences of
\mcttinline{def}s. %
If we are resolving a module expression abstracted over a telescope $\Unit \Delta H$,
then we recursively resolve $H$ in $\Delta$, and then abstract the result
$\mathcal{R}$ over $\Delta$. %
The \rocq{Core.Syntactic.Members}{mdesc_up}{abstraction} simply prepends $\Delta$ to the existing telescope of $\mathcal{R}$ to
maintain well-scopedness. %
If we are resolving a closed module, the input must also include a path, so that we
can return a description properly. %
Next, the resolution of $H~N$ \rocq{Core.Syntactic.Members}{mdesc_at}{applies} the description $\mathcal{R}$ to $N$, defined as
follows:
\[
  \begin{array}{@{}r@{\;::=\;}l@{\quad}r@{\;::=\;}l@{}}
    \mat{(\Dterm{\PiT{B}{A}}{M})}{N} & \Dterm{A[\sbext{N}]}{M\;N} &
    \mat{(\Dclosed{p}{\Delta}{\Phi}{\vec M})}{N} & \Dclosed{p}{\Delta}{\Phi}{(\vec M, N)} \\
    \mat{(\PiT{B}{A})}{N} & A[\sbext{N}] &
    \mat{\Dopen{A, \Delta}{\Phi}}{N} & \Dopen{\Delta[\sbext{N}]}{\Phi[\liftn{\sbext{N}}{|\Delta|}]}
  \end{array}
\]
The apply action only makes sense if the telescope of $\mathcal{R}$ is non-empty. %
For a \mcttinline{def} binding, the type must be $\Pi B. A$, and the result includes
$A[\id, N]$, with $N$ substituted in. %
For a global module, all of its entries have been fully abstracted, so we just need to
store $N$ in the accumulated list of arguments. %
Applying a local module to $N$ removes its first type $A$ from its telescope, so the
new telescope becomes $\Delta[\id, N]$ and its body becomes
$\Phi[\liftn{\sbext{N}}{|\Delta|}]$, where $q^n(\sigma)$ is the standard weakening of
$\sigma$ by $n$ binders. %
Note that, though the operations rely on complex substitutions, they are
\emph{specifications}. %
In the actual normalization by evaluation (NbE), we avoid all weakenings and
substitutions by \emph{delaying} computation, so these complications induce no extra run
time cost (cf.\ \Cref{sec:semantics:eval}). %

Finally, resolving $H.y$ first resolves $H$ to a description $\mathcal{R}$ of a
module, which can then be accessed by the dot. %
The overall result is \rocq{Core.Syntactic.Members}{mdesc_read}{$\mread{\mathcal{R}}{y}{\mathcal{R}'}$}, denoting reading
$\mathcal{R}'$ in $\mathcal{R}$ as the member $y$. %
This auxiliary operation massages the scope so that the resulting description is
well-formed in $\Gamma$. %
The nontrivial case is when $\mathcal{R}$ is an open, local module. %
Here, $\mathcal{R}'$ must substitute all references to prior definitions with their bodies:
\[
  \mread{\Unit{\Delta}{\BodyO{\Phi_1, \Ent{y}{\mathcal{E}}, \Phi_2}}}{y}{\mathcal{R}'}
  ::= \mabs{\Delta}{\mathcal{R}'[\sigma_{\Phi_1}]}
\]
The substitution $\sigma_{\Phi_1}$ folds in all definition bodies prior to $y$, and the
result is abstracted over $\Delta$. 

In the final case, $y$ is a submodule $U$ of $\mathcal{R}$. %
If $\mathcal{R}$ describes a global module at $p$, then $U$ is closed and stored at $p.y$,
so unit resolution takes $p? = p.y$ and returns a description of the global unit;
otherwise, no path is needed. 

Lastly, we introduce several partial functions for the syntactic judgments. %
\rocq{Core.Syntactic.Members}{mdesc_type}{$\mty{\mathcal{R}}$}, \rocq{Core.Syntactic.Members}{mdesc_reduct}{$\mred{\mathcal{R}}$} and \rocq{Core.Syntactic.Members}{mdesc_tele}{$\mtele{\mathcal{R}}$} give the type, the
body and the telescope of $\mathcal{R}$. %
\rocq{Core.Syntactic.Members}{mdesc_unit}{$\munit{\mathcal{R}}$} converts a description $\mathcal{R}$ back to the module
expression it stands for: an open module to its unit literal, and a closed module to
its path applied to a list of arguments. %
Definitions around module expressions are all partial. %
Their soundness critically depends on the syntactic judgments that we define below.

\subsection{Judgments}\label{sec:syntax:judgments}

\McTTmod's syntactic system is defined by the following 11 mutually defined judgments:
{\setlength{\columnsep}{2.5em}\setlength{\multicolsep}{3pt plus 1pt}
\begin{multicols}{2}\raggedright
\begin{itemize}[leftmargin=*, nosep]
\item \rocq{Core.Syntactic.System.Definitions}{wf_ctx}{$\wfctx{\Gamma}$}: $\Gamma$ is well-formed.
\item \rocq{Core.Syntactic.System.Definitions}{wf_exp}{$\hastype{\Gamma}{M}{A}$}: $M$ is a well-formed expression of type $A$.
\item \rocq{Core.Syntactic.System.Definitions}{wf_exp_eq}{$\tyeq{\Gamma}{M}{M'}{A}$}: $M$ and $M'$ are equivalent and of type $A$.
\item \rocq{Core.Syntactic.System.Definitions}{wf_subtyp}{$\subtyp{\Gamma}{A}{B}$}: type $A$ is a subtype of $B$.
\item \rocq{Core.Syntactic.System.Definitions}{wf_is_univ}{$\isuniv{\Gamma}{S}$}: $S$ is a universe.
\item \rocq{Core.Syntactic.System.Definitions}{wf_ext_eq}{$\exteq{\Gamma}{\Delta}{\Delta'}$}: $\Delta$ and $\Delta'$ are equivalent context
  extensions of $\Gamma$.
\item \rocq{Core.Syntactic.System.Definitions}{wf_unit_eq}{$\uniteq{\Gamma}{U}{U'}$}: $U$ and $U'$ are equivalent units.
\item \rocq{Core.Syntactic.System.Definitions}{wf_modexp_eq}{$\modeq{\Gamma}{H}{H'}$}: $H$ and $H'$ are equivalent module expressions.
\item \rocq{Core.Syntactic.System.Definitions}{wf_gentry}{$\wfentry{p}{\mathcal{E}}$}: $\mathcal{E}$ is a well-formed entry at the path $p$ in the stack $\Xi$.
\item \rocq{Core.Syntactic.System.Definitions}{wf_gmod}{$\wfbody{p}{K}{\Delta}{\Phi}$}: $\Phi$ is a well-formed body of the module at $p$ of the kind $K$ with the telescope $\Delta$.
\item \rocq{Core.Syntactic.System.Definitions}{wf_gstack}{$\wfgs{\Theta}{\Xi}$}: $\Theta$ and $\Xi$ are well-formed.
\end{itemize}
\end{multicols}}
In addition, we write $\wftype{\Gamma}{A}$ for
$\hastype{\Gamma}{A}{\LUniv{i}}$ for some $i$, denoting $A$ is a well-formed type. %
Well-formedness of units, module expressions and extensions is the reflexive instance of their equivalence, which we write $\wfunit{\Gamma}{U}$, $\wfmod{\Gamma}{H}$ and
$\wfext{\Gamma}{\Delta}$. %
That is, $\wfunit{\Gamma}{U} ::= \uniteq{\Gamma}{U}{U}$, etc. %
Due to space, when $\Theta$ and $\Xi$ are fixed, we omit them in the rules. %
We only discuss important rules; for all the rules, please refer to the
Rocq development. %

Compared to \McTT, \McTTmod has gained complexity in both the number of judgments and
of rules. %
The sheer complexity would have been compounded if explicit substitutions were to
remain. %
For instance, applying a substitution to an entry $\mathcal{E}$ would only be computed
by an equivalence judgment, so a judgment $\mathcal{E} \approx \mathcal{E}'$ would
become necessary, whereas \McTTmod has no such judgment. %
Explicit substitutions thus hinder understanding. 

The definitional equivalence that \McTTmod supports is standard. %
It is reflexive, symmetric, transitive and congruent under all syntactic objects. %
It supports $\beta$ and $\eta$ rules for $\Pi$ and record types, $\delta$ rules for
unfolding named bindings in modules, $\zeta$ rules for reducing let bindings, and
$\iota$ rules for eliminating inductives. %

\begin{figure}[tp]
\small\omitGC
\[
  \begin{array}{c}
    \inferrule{\wfctx{\Gamma} \\\\ \gclk{p}{U}}{\wfmod{\Gamma}{p}}
    \quad
    \inferrule{\wfmod{\Gamma}{H} \\ \denote{\Gamma}{H}{\mathcal{R}} \\\\ \mtele{\mathcal{R}} = (B, \Delta) \\
                                                                     \hastype{\Gamma}{N}{B}}
                                                                    {\wfmod{\Gamma}{H\;N}}
    \quad
    \inferrule{\wfmod{\Gamma}{H} \\\\ \denote{\Gamma}{\Mem{H}{y}}{\mathcal{R}} \\
                                                                     \mtele{\mathcal{R}} \text{ defined}}
                                                                    {\wfmod{\Gamma}{\Mem{H}{y}}}
    \\ \noalign{\vskip 0.6ex}
    \inferrule{\wfctx{\Gamma} \\ \lkmod{\Gamma}{d}{U}}{\wfmod{\Gamma}{\ix{d}}}
    \quad
    \inferrule{\wfunit{\Gamma}{U}}{\wfmod{\Gamma}{\MLit{U}}}
    \quad
    \inferrule{\wfext{\Gamma}{\Delta} \\ \wfmod{\Gamma, \Delta}{H}}
                                {\wfunit{\Gamma}{\Unit{\Delta}{\Alias{H}}}}
    \quad
    \inferrule{\wfmod{\Gamma}{\Mem{H}{y}} \\ \denote{\Gamma}{\Mem{H}{y}}{\mathcal{R}}}
                                                                    {\modeq{\Gamma}{\Mem{H}{y}}{\munit{\mathcal{R}}}}
    \\ \noalign{\vskip 0.6ex}
    \inferrule{\wfctx{\Gamma} \\ \lkmod{\Gamma}{d}{U}}{\modeq{\Gamma}{\ix{d}}{\MLit{U}}}
    \quad
    \inferrule{\wfmod{\Gamma}{H}}{\modeq{\Gamma}{\MLit{\Unit{\cdot}{\Alias{H}}}}{H}}
    \quad
    \inferrule{\wfunit{\Gamma}{\Unit{X, \Delta}{\Alias{H}}} \\ \hastype{\Gamma}{N}{X}}
                                                                    {\modeq{\Gamma}{\MLit{\Unit{X, \Delta}{\Alias{H}}}\;N}
                                                                            {\MLit{\Unit{\Delta[\sbext{N}]}{\Alias{H[\liftn{\sbext{N}}{|\Delta|}]}}}}}
    \\ \noalign{\vskip 0.6ex}
    \inferrule{\wfext{\Gamma}{\Delta} \\ \wfunit{\Gamma, \Delta}{\Unit{\Delta'}{D}}}
                                                                    {\uniteq{\Gamma}{\Unit{\Delta}{\Alias{\MLit{\Unit{\Delta'}{D}}}}}{\Unit{\Delta, \Delta'}{D}}}
    \quad
    \inferrule{\wfunit{\Gamma}{\Unit{X, \Delta}{\BodyO{\Phi}}} \\ \hastype{\Gamma}{N}{X}}
                                                                    {\modeq{\Gamma}{\MLit{\Unit{X, \Delta}{\BodyO{\Phi}}}\;N}
                                                                            {\MLit{\Unit{\Delta[\sbext{N}]}{\BodyO{\Phi[\liftn{\sbext{N}}{|\Delta|}]}}}}}
    \\ \noalign{\vskip 0.6ex}
    \inferrule{\wfext{\Gamma}{\Delta} \\
                                                         \Phi \text{ expands to } \Phi' \text{ with distinct names} \\
                                                         \text{each } \Open{H}{\vec f} \text{
                in } \Phi \text{ is well-formed} \\\\
                                                         \text{each entry of } \Phi' \text{ is well-formed in } (\Gamma, \Delta)
                                                           \text{ with the entries before it as definitions}}
                                                        {\wfunit{\Gamma}{\Unit{\Delta}{\BodyO{\Phi}}}}
  \end{array}
\]
\vspace{-11px}
\caption{Rules for module expressions and units ($\Theta; \Xi$ are omitted)}
\label{fig:syntax:modules}
\vspace{-10px}
\end{figure}

\Cref{fig:syntax:terms} shows the formation rules for telescopes, universes and
levels. %
Large universes are always well-formed. %
Small universes are well-formed if they are indexed by a level. %
All level types live in $\Univ 0$. %
Note that $\llit{i}{j}$ lives in $\LevelT{k}$ only if $i \le k$. %
The module expression $H.x$ has type $A$ if it is resolved to a description that has
this type. %
If the description has a body $M$, then $H.x \approx M$. %
In \Cref{fig:syntax:modules}, we show the rules for module expressions and units. %
Most rules for module expressions require the previous resolution operation. %
The typing encodes resolution, and provides additional well-typedness checks:
\begin{lemma}[\rocq{Core.Syntactic.System.Global.LookupSound}{lookup_sound}{Soundness of Resolution}]\label{lem:resolution-sound}
\omitGC If $\wfmod{\Gamma}{H}$ and $\denote{\Gamma}{H}{\mathcal{R}}$, then $\modeq{\Gamma}{H}{\munit{\mathcal{R}}}$.
\end{lemma}
In addition to resolution, the equivalence also admits extra rules to simplify the
semantics: ${\MLit{\Unit{\cdot}{\Alias{H}}}} \approx {H}$ says that abstracting a
module expression over an empty telescope has no effect;
${\Unit{\Delta}{\Alias{\MLit{\Unit{\Delta'}{D}}}}} \approx {\Unit{\Delta,
    \Delta'}{D}}$ concatenates telescopes. %

\McTTmod handles universes in two layers. %
First, we consider equivalence. %
The equivalence of levels is defined by the following equations, for well-typed $M$, $N$
and $M'$ of $\LevelT{k}$:
\[
  \begin{array}{@{}l@{\qquad}l@{}}
    \llit{i}{(1+j)} \approx \succl{(\llit{i}{j})} & \maxl{M}{N} \approx \maxl{N}{M} \\
    \maxl{0}{M} \approx M & \maxl{(\maxl{M}{N})}{M'} \approx \maxl{M}{(\maxl{N}{M'})} \\
    \maxl{M}{M} \approx M & \succl{(\maxl{M}{N})} \approx \maxl{(\succl{M})}{(\succl{N})} \\
    \maxl{M}{(\succl{M})} \approx \succl{M} & \maxl{M}{(\omega{\cdot}(1+k))} \approx \omega{\cdot}(1+k)
  \end{array}
\]
These rules naturally extend Danielsson et
al.~\cite{DBLP:journals/pacmpl/DanielssonFK26}. %
Next, \Cref{fig:syntax:subtyping} extends the system with subtyping. %
In particular, $M \le M'$ is defined as ${\maxl{M}{M'}} \approx {M'}$. %
Small universes are subtypes of large ones. %

\begin{figure}[tp]
\small\omitGC
\[
  \begin{array}{c}
    \inferrule{\wfctx{\Gamma} \\ i < j}{\subtyp{\Gamma}{\LUniv{i}}{\LUniv{j}}}
    \quad
    \inferrule{\wfctx{\Gamma} \\ k \le k'}{\subtyp{\Gamma}{\LevelT{k}}{\LevelT{k'}}}
    \quad
    \inferrule{\wfctx{\Gamma}}{\isuniv{\Gamma}{\LUniv{i}}}
    \\ \noalign{\vskip 0.6ex}
    \inferrule{\tyeq{\Gamma}{\maxl{M}{M'}}{M'}{\LevelT{k}}}
                                            {\subtyp{\Gamma}{\Univ{M}}{\Univ{M'}}}
    \quad
    \inferrule{\hastype{\Gamma}{M}{\LevelT{k}}}{\subtyp{\Gamma}{\Univ{M}}{\LUniv{i}}}
    \quad
    \inferrule{\hastype{\Gamma}{M}{\LevelT{k}}}{\isuniv{\Gamma}{\Univ{M}}}
  \end{array}
\]
\vspace{-11px}
\caption{Rules for subtyping and universes ($\Theta; \Xi$ are omitted)}
\label{fig:syntax:subtyping}
\vspace{-10px}
\end{figure}

\Cref{fig:syntax:global} describes the well-formedness conditions for global contexts
and context stacks. %
Intuitively, a global context is well-formed if all its units are well-formed and its paths are unique. %
Each unit is checked with its own stack. %
For a (sub)module or a record, each entry inside is checked sequentially in a new
frame, and the entry's telescope accumulates ambient telescopes $\telof{\Xi}$ from the
stack. %
This logic is handled by the ${\wfbodyG{p}{K}{\Delta}{\Phi, \Ent{y}{\mathcal{E}}}}$
rule, where the last premise assigns $p.y$ to the entry $\mathcal{E}$ and checks
$\mathcal{E}$ with all prior entries $\Phi$. %

\begin{figure}[tp]
\small\omitGC
\[
  \begin{array}{c}
    \inferrule{\wfext{\telof{\Xi}}{\Delta} \\ \wfmod{\telof{\Xi}, \Delta}{H}}
                                        {\wfentry{p}{\EMod{\fpriv}{\Unit{\telof{\Xi}, \Delta}{\Alias{H}}}}}
    \quad
    \inferrule{\wfctx{\telof{\Xi}, \Delta}}{\wfbody{p}{\fkmod}{\Delta}{\cdot}}
    \quad
    \inferrule{\wfctx{\telof{\Xi}, \Delta} \\ \wfentry{p}{\ERec{\fpriv}{\Sigma}{\cdot}} \\
                                         \Delta_\Sigma = (\telof{\Xi}, \Delta)}
                                        {\wfbody{p}{\fkrec{\Sigma}}{\Delta, \RecT{p}\;\ix{(|\Delta_\Sigma|{-}1)} \cdots \ix{0}}{\cdot}}
    \\ \noalign{\vskip 0.6ex}
    \inferrule{\wftype{\telof{\Xi}}{A} \\ \hastype{\telof{\Xi}}{M}{A}}
                                        {\wfentry{p}{\EDef{\fopq}{\fpriv}{\ctxpi{\telof{\Xi}}{A}}{\ctxfn{\telof{\Xi}}{M}}}}
    \quad
    \inferrule{\wfbodyG{p}{K}{\Delta}{\Phi} \\ y \notin \Phi \\
                                         \Theta \mathbin{;} \Xi, (p, K, \Unit{\Delta}{\BodyC{\Phi}}) \vdash_{p.y} \mathcal{E}}
                                        {\wfbodyG{p}{K}{\Delta}{\Phi, \Ent{y}{\mathcal{E}}}}
    \\ \noalign{\vskip 0.6ex}
    \inferrule{\wfbody{p}{\fkmod}{\Delta}{\Phi}}{\wfentry{p}{\EMod{\fpriv}{\Unit{\Delta}{\BodyC{\Phi}}}}}
    \quad
    \inferrule{ }{\wfgs{\cdot}{\cdot}}
    \quad
    \inferrule{\wfgs{\Theta}{(p, \fkmod, U)}}{\wfgs{\Theta, \Ent{p}{U}}{\cdot}}
    \quad
    \inferrule{\wfgs{\Theta}{\Xi} \\ \wfbody{p}{K}{\Delta}{\Phi} \\ p \text{ fresh in } \Theta; \Xi}
                                        {\wfgs{\Theta}{\Xi, (p, K, \Unit{\Delta}{\BodyC{\Phi}})}}
  \end{array}
\]
\vspace{-11px}
\caption{Rules for the global context (most $\Theta; \Xi$ are omitted)}
\label{fig:syntax:global}
\vspace{-10px}
\end{figure}

\subsection{Critical Properties}\label{sec:syntax:props}

We list a number of critical properties of \McTTmod's judgments. %
Some require the semantics in \Cref{sec:semantics,sec:fund}. %
We still list them here to gather interesting facts in one place.
\begin{lemma}[\rocq{Core.Syntactic.System.Lemmas}{presup_exp}{Presupposition/Syntactic Validity}]\label{lem:presup}
\omitGC
\leavevmode
\begin{itemize}
\item If $\hastype{\Gamma}{M}{A}$, then $\wfctx{\Gamma}$ and $\wftype{\Gamma}{A}$.
\item If $\tyeq{\Gamma}{M}{M'}{A}$, then $\wfctx{\Gamma}$, $\hastype{\Gamma}{M}{A}$,
  $\hastype{\Gamma}{M'}{A}$, and $\wftype{\Gamma}{A}$.
\end{itemize}
\end{lemma}

\begin{theorem}[\rocq{Core.Soundness}{soundness}{Normalization}]\label{thm:normalization}
\omitGC
If $\hastype{\Gamma}{M}{A}$, then $M$'s normal form is computed by
${\nbe^A_\Gamma(M)}$ (\Cref{def:nbe}). %
The algorithm is complete and sound (\Cref{thm:completeness,thm:soundness}).
\end{theorem}

\begin{theorem}[\rocq{Extraction.IndDecl}{eq_at_dec}{Decidability of Equivalence}]\label{thm:dec-eq}
\omitGC
Given $\hastype{\Gamma}{M}{A}$ and $\hastype{\Gamma}{M'}{A}$,\break
$\tyeq{\Gamma}{M}{M'}{A}$ is decidable. 
\end{theorem}

\begin{theorem}[\rocq{Extraction.TypeCheck}{type_check}{Decidability of Type Checking}]\label{thm:dec-tc}
\omitGC
Given $\wftype{\Gamma}{A}$ and $M$,  $\hastype{\Gamma}{M}{A}$ is decidable.
\end{theorem}

Consistency is proved in two steps. %
First, we show consistency holds with no \mcttinline{abstract def} or
\mcttinline{axiom} declared. %
In this case, computation is never blocked. %
\begin{theorem}[\rocq{Core.Consequences.Consistency}{consistency}{Transparent Consistency}]\label{thm:transparent-consistency}
  \omitGC If every binding in $\Theta \mathbin{;} \Xi$ has a transparent body, then
  there is no $M$ such that $\hastype{\cdot}{M}{\PiT{S}{\ix{0}}}$ for a universe $S$,
  nor $\hastype{\cdot}{M}{\EmptyT}$.
\end{theorem}
We then show that declaring \mcttinline{abstract def}s makes no difference to
consistency: all of them have bodies, and only their $\delta$-reductions are blocked. %
\begin{theorem}[\rocq{Core.Consequences.Consistency}{consistency_False_no_axioms}{Axiom-free Consistency}]\label{thm:consistency}
  \omitGC If $\Theta \mathbin{;} \Xi$ declares no axioms, then there is no $M$ such
  that $\hastype{\cdot}{M}{\PiT{S}{\ix{0}}}$ for a universe $S$, nor
  $\hastype{\cdot}{M}{\EmptyT}$.
\end{theorem}


\section{Normalization by Evaluation of \McTTmod}\labeledit{sec:semantics}


In this section, we define the NbE algorithm of \McTTmod, following
Abel~\cite{abel_normalization_2013} and Jang et
al.~\cite{DBLP:journals/pacmpl/0001GHP25}. %
Due to space restrictions, we can only focus on high-level ideas and descriptions. %
NbE operates on \rocq{Core.Syntactic.Syntax}{GCtx}{fixed $\GC$}, so we omit them in this section. %

\subsection{Normal Forms and the Domain Model}\label{sec:semantics:nf}

\McTTmod's NbE algorithm computes $\beta\eta\delta\iota\zeta$ normal forms. %
In other words, normal forms have all $\beta$ redexes reduced, functions and records
fully $\eta$ expanded, named bindings ($\delta$) and let bindings ($\zeta$) expanded,
and inductive types $\iota$-eliminated. %
Computing $\beta\eta\delta\iota\zeta$ normal forms makes equivalence checking simple:
definitional equivalence is identical to equality of normal forms. %
Nevertheless, NbE is more expensive than lazier algorithms; we will discuss our
optimized implementation in \Cref{sec:impl:opt}. %
The definitions of \rocq{Core.Syntactic.Syntax}{nf}{normal forms} ($\Nf \ni W$) and \rocq{Core.Syntactic.Syntax}{ne}{neutral forms} ($\Ne \ni V$) are
entirely standard, so we omit most of them here.  %

Inheriting from \McTT, we also use an untyped domain model. %
\[
  \begin{array}{c}
    \text{De Bruijn levels } z \in \N \quad
    \text{\rocq{Core.Semantic.Domain}{domain}{Domain values} }  \mathbb{D} \ni a, b, l, m, n ::= \cdots \mid \Dlv{o}{\overrightarrow{v + j}}
      \mid \Dup{a}{v} \mid \DMem{h}{\vec y} \\
    \text{\rocq{Core.Semantic.Domain}{domain_ne}{Neutral values} }  v \in \mathbb{D}^{\mathsf{Ne}} \quad
    \text{\rocq{Core.Semantic.Domain}{dmod}{Module values} }  \mathbb{D}^{\mathsf{Mod}} \ni h ::= \DMg{p}{\vec n} \mid \DMl{\Delta}{D}{\rho} \mid \DMem{h}{\vec y} \\
    \text{\rocq{Core.Semantic.Domain}{domain_nf}{Normal values} }  \mathbb{D}^{\mathsf{Nf}} \ni w ::= \Ddown{a}{m} \quad
    \text{\rocq{Core.Semantic.Domain}{env}{Environments} }  \Env \ni \rho ::= \cdot \mid \rho, m \mid \rho, h
  \end{array}
\]
The model represents variables in \emph{de Bruijn levels}, where the newest variable in
$\Gamma, A$ is $|\Gamma|$. %
A neutral value ($\mathbb{D}^{\mathsf{Ne}}$) is an elimination form blocked by a variable in a de
Bruijn level. %
$\mathbb{D}$ represents $\beta\delta\iota\zeta$-redex-free domain types and terms. %
A neutral value is also in $\mathbb{D}$ once annotated with its domain type. %
A universe level value $\Dlv{o}{\overrightarrow{v + j}}$ is the join of a constant
ordinal $o$ and atoms $v + j$, i.e.\ a neutral level $v$ lifted by $j$
levels. %
Module values have three cases and store arguments, delaying computation until a
member is accessed. %
$\DMg{p}{\vec n}$ denotes a path $p$ to a global module with arguments $\vec n$.
$\DMl{\Delta}{D}{\rho}$ captures a local module with its ambient environment $\rho$. %
$h \in \mathbb{D}^{\mathsf{Mod}}$ pairs a module value with a sequence of labels $\vec y$ for
nested members. %
A normal value ($\mathbb{D}^{\mathsf{Nf}}$) is a domain value annotated with its
domain type. %

An environment $\rho$ is a list of domain and module values. %
We write \rocq{Core.Semantic.Domain}{env_var}{$\rho(d)$} and \rocq{Core.Semantic.Domain}{env_mod}{$\envm{\rho}{d}$} for its $d$-th value and module value
(when the $d$-th entry is of the corresponding kind). %

\subsection{Evaluation, Readback and Auxiliary Partial Functions}\label{sec:semantics:eval}

\begin{figure}[tp]
\small\omitGC
\[
  \begin{array}{@{}r@{\;::=\;}l@{\qquad}r@{\;::=\;}l@{}}
    \intp{\Let{A}{M}{N}}{\rho} & \intp{N}{\rho, \intp{M}{\rho}} & \intp{\LetMod{\Unit{\Delta}{D}}{N}}{\rho} & \intp{N}{\rho, \intpc{\Delta}{D}{\rho}} \\
    \intp{\Mem{H}{x}}{\rho} & \multicolumn{3}{@{}l@{}}{\dapp{\tsel{\intpm{H_0}{\rho}}{\vec y.x}}{\intp{\vec N}{\rho}} \quad \text{where } (H_0, \vec N, \vec y) \text{ is the spine of } H} \\
    \noalign{\vskip 0.6ex}
    \intpm{p}{\rho} & \DMg{p}{\cdot} & \intpm{\ix{d}}{\rho} & \envm{\rho}{d} \\
    \intpm{\MLit{\Unit{\Delta}{D}}}{\rho} & \intpc{\Delta}{D}{\rho} & \intpm{\Mem{H}{y}}{\rho} & \msel{\intpm{H}{\rho}}{y} \\
    \intpm{H\;N}{\rho} & \mapp{\intpm{H}{\rho}}{\intp{N}{\rho}} & \intpc{\Delta}{\BodyO{\Phi}}{\rho} & \DMl{\Delta}{\BodyO{\Phi}}{\rho} \\
    \intpc{\Delta}{\Alias{H}}{\rho} & \DMl{\Delta}{\Alias{H}}{\rho} \;\; (\Delta \neq \cdot) & \intpc{\cdot}{\Alias{H}}{\rho} & \intpm{H}{\rho} \\
    \noalign{\vskip 0.6ex}
    \mapp{\DMg{p}{\vec n}}{n} & \DMg{p}{(\vec n, n)} & \mapp{\DMl{A, \Delta}{D}{\rho}}{n} & \intpc{\Delta}{D}{\rho, n} \\
    \mapp{(\DMem{h}{\vec y})}{n} & \multicolumn{3}{@{}l@{}}{\msel{\mapp{h}{n}}{\vec y}} \\
    \noalign{\vskip 0.6ex}
    \tsel{\DMg{p}{\vec n}}{x} & \multicolumn{3}{@{}l@{}}{\dapp{\intp{M}{\cdot}}{\vec n} \quad \text{if } \gclk{p.x}{\EDef{\ftrans}{\fpriv}{A}{M}}} \\
    \tsel{\DMg{p}{\vec n}}{x} & \multicolumn{3}{@{}l@{}}{\dapp{\Dup{\intp{A}{\cdot}}{\Dglob{p.x}}}{\vec n} \quad \text{if } \gclk{p.x}{\EDef{\fabs}{\fpriv}{A}{M}} \text{ or } \EAx{\fpriv}{A}} \\
    \tsel{\DMl{\Delta}{D}{\rho}}{x} & \multicolumn{3}{@{}l@{}}{\DMem{\DMl{\Delta}{D}{\rho}}{x} \quad \text{if } \Delta \neq \cdot} \\
    \tsel{\DMl{\cdot}{\BodyO{\Phi}}{\rho}}{x} &
                                                \multicolumn{3}{@{}l@{}}{\intp{M}{\intpb{\Phi_{<x}}{\rho}}
                                                \quad \text{if } \Phi = \Phi_{<x},
                                                (\Ent{x}{\EDef{\fopq}{\fpriv}{A}{M}}), \Phi_{>x}} \\
    \msel{\DMg{p}{\vec n}}{y} & \multicolumn{3}{@{}l@{}}{\DMg{p.y}{\vec n} \quad \text{if } p.y \text{ is a module with a body}} \\
    \msel{\DMg{p}{\vec n}}{y} & \multicolumn{3}{@{}l@{}}{\mapp{\intpc{\Delta}{D}{\cdot}}{\vec n} \quad \text{if } \gclk{p.y}{\EMod{\fpriv}{\Unit{\Delta}{D}}} \text{ is an alias}}
  \end{array}
\]
\vspace{-11px}
\caption{Evaluation of terms and module expressions (selected)}
\label{fig:sem:eval}
\vspace{-10px}
\end{figure}

The NbE algorithm relies on several evaluation functions (those with $\llbracket\_\rrbracket$
brackets), readback functions (those with $\textsf{R}$), and a list of auxiliary
functions. %
Their signatures are listed below, where $\rightharpoonup$ marks a partial function:
\[
  \begin{array}{@{}l@{\;::\;}l@{\quad}l@{\;::\;}l@{}}
    \rocq{Core.Semantic.Evaluation.Definitions}{eval_exp}{\intp{\_}{\_}} & \Exp \rightharpoonup \Env \rightharpoonup \mathbb{D} &
    \rocq{Core.Semantic.Evaluation.Definitions}{eval_modexp}{\intpm{\_}{\_}} & \textsf{ModExp} \rightharpoonup \Env \rightharpoonup \mathbb{D}^{\mathsf{Mod}} \\
    \rocq{Core.Semantic.Evaluation.Definitions}{eval_benv}{\intpb{\_}{\_}} & \textsf{Body} \rightharpoonup \Env \rightharpoonup \Env &
    \rocq{Core.Semantic.Evaluation.Definitions}{eval_close}{\intpc{\_}{\_}{\_}} & \textsf{Ctx} \to \textsf{ModDef} \to \Env \rightharpoonup \mathbb{D}^{\mathsf{Mod}} \\
    \rocq{Core.Semantic.Evaluation.Definitions}{eval_app}{\dapp{\_}{\_}} & \mathbb{D} \rightharpoonup \mathbb{D} \rightharpoonup \mathbb{D} &
    \rocq{Core.Semantic.Evaluation.Definitions}{eval_proj}{\Dproj{\_}{\_}} & \text{Label} \rightharpoonup \mathbb{D} \rightharpoonup \mathbb{D} \\
    \rocq{Core.Semantic.Domain}{dlvl_suc}{\Dsuc{\_}},\ \rocq{Core.Semantic.Domain}{dlvl_max}{\Dmax{\_}{\_}} & \mathbb{D} \rightharpoonup \mathbb{D},\ \mathbb{D} \rightharpoonup \mathbb{D} \rightharpoonup \mathbb{D} &
    \rocq{Core.Semantic.Evaluation.Definitions}{eval_appm}{\mapp{\_}{\_}} & \mathbb{D}^{\mathsf{Mod}} \rightharpoonup \mathbb{D} \rightharpoonup \mathbb{D}^{\mathsf{Mod}} \\
    \rocq{Core.Semantic.Evaluation.Definitions}{eval_sel}{\tsel{\_}{\_}} & \mathbb{D}^{\mathsf{Mod}} \rightharpoonup \text{Label} \rightharpoonup \mathbb{D} &
    \rocq{Core.Semantic.Evaluation.Definitions}{eval_selm}{\msel{\_}{\_}} & \mathbb{D}^{\mathsf{Mod}} \rightharpoonup \text{Label} \rightharpoonup \mathbb{D}^{\mathsf{Mod}} \\
    \multicolumn{4}{@{}l@{}}{\rocq{Core.Semantic.Readback.Definitions}{read_nf}{\Rnf_{\_}(\_)} :: \N \to \mathbb{D}^{\mathsf{Nf}} \rightharpoonup \Nf \qquad
      \rocq{Core.Semantic.Readback.Definitions}{read_typ}{\Rty_{\_}(\_)} :: \N \to \mathbb{D} \rightharpoonup \Nf \qquad
      \rocq{Core.Semantic.Readback.Definitions}{read_ne}{\Rne_{\_}(\_)} :: \N \to \mathbb{D}^{\mathsf{Ne}} \rightharpoonup \Ne}
  \end{array}
\]
The evaluation functions $\intp{M}{\rho}$, $\intpm{H}{\rho}$, $\intpb{\Phi}{\rho}$ and
$\intpc{\Delta}{D}{\rho}$ evaluate expressions, module expressions and local modules
in an environment to corresponding domain representations, respectively. %
We also need a list of partial auxiliary functions to handle redexes. %
Application $\dapp{m}{n}$, projection $\Dproj{f}{m}$, and the level operations
$\Dsuc{l}$ and $\Dmax{l}{l'}$ perform corresponding actions on domain values. %
Module application $\mapp{h}{n}$ applies a module value to a domain value. %
$\tsel{h}{x}$ selects a term member and $\msel{h}{y}$ a submodule. %
Readback $\Rnf_z$, $\Rty_z$ and $\Rne_z$ turn normal values, types and neutral values
back into normal and neutral forms, at the de Bruijn level $z$, and perform $\eta$
expansions when necessary. %

A number of selected cases are presented in \Cref{fig:sem:eval}. %
We omit the readback functions, because they are type-driven and mostly intuitive. %
The general design guideline is to use environments to delay computations as much as
possible, and never to perform syntactic operations like weakenings or
substitutions. %
The tricky cases are module-related. %
To evaluate a member access $\Mem{H}{x}$, we compute $H$'s \emph{\rocq{Core.Syntactic.Members}{modexp_spine}{spine}}
$(H_0, \vec N, \vec y)$: the innermost module expression $H_0$, the accumulated
arguments $\vec N$ of $H_0$, and the chain of access labels $\vec y$. %
Then $H_0$'s evaluation is applied to those of $\vec N$, and then the accesses are
performed according to $\vec y$. %
Applying a module value to its arguments is driven by $\mapp{\_}{\_}$. %
The interesting case is $\mapp{\DMl{A, \Delta}{D}{\rho}} n$, where $n$ is pushed to
the environment, and $A$ is dropped because it is filled in by $n$. %
We then continue with $\intpc{\Delta}{D}{\rho, n}$, which interprets the local module
body $D$ recursively. %
A local module's telescope is fully discharged by the captured environment when it
becomes empty, i.e.\ the $\intpc{\cdot}{\Alias{H}}{\rho}$ case. %
In this case, $H$ is simply evaluated as a module expression. %
Finally, we use $\tsel{\_}{\_}$ and $\msel{\_}{\_}$ to select a term and a module by a
label from a module value. %
Accessing members in a global module is simple: a lookup is sufficient as all members
are closed. %
Doing so in a local module is more complex, as we must consider prior bindings to the
target member, cf.\ the $\tsel{\DMl{\cdot}{\BodyO{\Phi}}{\rho}}{x}$ case. %
A recursive evaluation is performed in an environment where prior members in the body
are evaluated. %
Overall, the laziness of evaluation and the auxiliary functions keeps \McTTmod's performance
manageable.

\subsection{The NbE Algorithms}\label{sec:semantics:readback}

Equipped with the previously defined functions, we can now define the NbE algorithms:
\begin{definition}[\rocq{Core.Semantic.NbE}{nbe}{NbE}]\label{def:nbe}
  The NbE algorithms for terms and types are given as
  \[
    \nbe^A_\Gamma(M) ::= \Rnf_{|\Gamma|}(\Ddown{\intp{A}{\initenv{\Gamma}}}{\intp{M}{\initenv{\Gamma}}})
    \qquad
    \nbe_\Gamma(A) ::= \Rty_{|\Gamma|}(\intp{A}{\initenv{\Gamma}})
  \]
  where the initial environment \rocq{Core.Semantic.NbE}{initial_env}{$\initenv{\Gamma}$} is given by
  \[
  \initenv{\cdot} ::= \cdot \quad
  \initenv{\Gamma, A} ::= \initenv{\Gamma}, \Dup{\intp{A}{\initenv{\Gamma}}}{\Dlz{|\Gamma|}} \quad
  \initenv{\Gamma, \cdefe{A}{M}} ::= \initenv{\Gamma}, \intp{M}{\initenv{\Gamma}} \quad
  \initenv{\Gamma, \cmode{U}} ::= \initenv{\Gamma}, \intpm{\MLit{U}}{\initenv{\Gamma}}
\]
\end{definition}

\section{Semantic Models, Judgments, and Fundamental Theorems}\labeledit{sec:fund}


In \Cref{sec:semantics}, we have defined the NbE algorithms (\Cref{def:nbe}) and the
necessary functions. %
The next step is to show that the NbE algorithms are complete and sound: equivalent
terms have equal normal forms, and a well-typed term must have a normal form. %
We first define models and semantic judgments on top of them, and then prove the fundamental
theorems, from which we derive completeness and soundness.

\subsection{The PER Model}\label{sec:fund:per}

The partial equivalence relation (PER) model of \McTTmod is an extension
of~\cite{DBLP:journals/pacmpl/0001GHP25}. %
In particular, since Rocq does not support induction-recursion~\cite{DBLP:journals/jsyml/Dybjer00}, the PER
model is entirely modelled inductively in \texttt{Prop}. %
We write \rocq{Core.Semantic.PER.Definitions}{per_univ_elem}{$\inperr{a}{b}{\PUniv u}{R}$} for a PER model relating domain
types $a$ and $b$ in the universe level $u$, such that the elements of $a$ and $b$ are related by
$R$. %
The PER model is \emph{weakly partially functional}: $R$ is treated as an output of
the PER model, uniquely determined by $a$ and $b$ up to logical equivalence. %
The universes are indexed by \rocq{Core.Syntactic.Syntax}{universe_index}{$u ::= \us{o} \mid \ulg{i}$}. %
A small ordinal $o$ has the form $\llit{i}{j}$ (cf.\ \Cref{sec:syntax:syn}) and
indexes small universes. %
A large ordinal $\ulg i$ indexes large universes. %
A total order \rocq{Core.Syntactic.Syntax}{universe_index_le}{$\le$} is defined on $u$. %
The PER model is thus stratified semantically by small and large ordinals. %
We note that, by setting small ordinals $\sum^j_{i=0}{\omega^i \cdot j_i}$ and large
ordinals $\omega^j + i$, the model easily scales up to any finite $j$. %
Here we take $j = 2$, which leads to $\omega^2 + \omega$
universes in \McTTmod. %

\begin{figure}[tp]
\small\omitGC
\[
  \begin{array}{c}
    \inferrule{\ulg{j} < u \\ R \Leftrightarrow \PUniv{\ulg{j}}}
                        {\inperr{\DLU{j}}{\DLU{j}}{\PUniv{u}}{R}}
    \quad
    \inferrule{R \Leftrightarrow \PLv{i}}{\inperr{\DL{i}}{\DL{i}}{\PUniv{u}}{R}}
    \quad
    \inferrule{\inper{l}{l}{\PLvl} \\ \ulg{j} < u}{\psubt{\DU{l}}{\DLU{j}}{u}}
    \\ \noalign{\vskip 0.6ex}
    \inferrule{\inper{l}{l'}{\PLvl} \\ \us{\Dreal{l}} < u \\ R \Leftrightarrow \PUniv{\us{\Dreal{l}}}}
                        {\inperr{\DU{l}}{\DU{l'}}{\PUniv{u}}{R}}
    \quad
    \inferrule{i \le j \\ \ulg{j} < u}{\psubt{\DLU{i}}{\DLU{j}}{u}}
    \quad
    \inferrule{\plvle{l}{l'} \\ \us{\Dreal{l'}} < u}{\psubt{\DU{l}}{\DU{l'}}{u}}
    \\ \noalign{\vskip 0.6ex}
    \inferrule{k \le k'}{\psubt{\DL{k}}{\DL{k'}}{u}}
    \quad
    \inferrule{\inperr{a}{a'}{\PUniv{u}}{R_I} \\
                         \forall \mathcal{D} :: \inper{m}{m'}{R_I}.\;
                           \psubt{\intp{B}{\rho, m}}{\intp{B'}{\rho', m'}}{u} }
                        {\psubt{\DPi{a}{B}{\rho}}{\DPi{a'}{B'}{\rho'}}{u}}
  \end{array}
\]
\vspace{-11px}
\caption{The PER model for domain types and values, and semantic subtyping (selected)}
\label{fig:sem:per}
\vspace{-10px}
\end{figure}

The PER model $\inperr{a}{b}{\PUniv u}{R}$ is defined as an inductive predicate by
well-founded recursion on $u$. %
Its cases are determined by the shapes of $a$ and $b$. %
We only list universe-related rules in \Cref{fig:sem:per}; the other rules follow
\cite{DBLP:journals/pacmpl/0001GHP25}. %
The PER only relates small universes to small universes, and likewise for large
ones. %
\rocq{Core.Semantic.PER.Definitions}{per_lvl}{$\inper{l}{l'}{\PLvl}$} means that $l$ and $l'$ are equal levels after readback. %
\rocq{Core.Semantic.Domain}{dlvl_real}{$\Dreal{l}$} is the minimal ordinal of $l$. %
It is computed by taking the join of all minimal bounds. %
Finally, the PER of $\DL i$ returns \rocq{Core.Semantic.PER.Definitions}{per_lvl_at}{$\PLv i$}, which relates two level values that are
read back equal and live in $\LevelT{i}$. %

To model covariant subtyping, \rocq{Core.Semantic.PER.Definitions}{per_subtyp}{$\psubt{a}{a'}{u}$} denotes semantic
subtyping, saying that $a$ is a subtype of $a'$ at level $u$. %
\Cref{fig:sem:per} also shows a few cases. %
In principle, subtyping between universes follows the $\le$ order of ordinals. %
For small universes, we use \rocq{Core.Semantic.PER.Definitions}{per_sublvl}{$\plvle{l}{l'}$} to compare $l$ and $l'$, which is computed
by seeing that all matching components in the join of $l'$ are at least those of $l$. %
We also show the $\Pi$ case: since the input types are only PER-related, subtyping is
indeed covariant.  %
The PER model satisfies standard properties:
\begin{lemma}[Properties of the PER Model]\label{lem:per-props}
Given $\inperr{a}{a'}{\PUniv{u}}{R}$,
\begin{itemize}
\item \rocq{Core.Semantic.PER.Lemmas}{per_univ_elem_right_irrel}{Irrelevance}: $\inperr{a}{b}{\PUniv{u'}}{R'}$ implies $R \Leftrightarrow R'$;
\item \rocq{Core.Semantic.PER.Lemmas}{per_univ_elem_sym}{Symmetry} and \rocq{Core.Semantic.PER.Lemmas}{per_univ_elem_trans}{transitivity}: $\PUniv{u}$ and $R$ form PERs;
\item \rocq{Core.Semantic.Realizability}{realize_per_univ_elem_gen}{Realizability}: if $\inper{m}{m'}{R}$, then $\Ddown{a}{m}$ and $\Ddown{a'}{m'}$
  have an equal readback.
\item \rocq{Core.Semantic.PER.Lemmas}{per_univ_elem_cumu_universe_index}{Cumulativity}: $u \le u'$ implies $\inperr{a}{a'}{\PUniv{u'}}{R}$;
\item \rocq{Core.Semantic.PER.Lemmas}{per_elem_subtyping}{Subtyping}: $\psubt{a}{b}{u}$, $\inperr{b}{b}{\PUniv{u}}{R'}$, and
  $\inper{m}{m'}{R}$ imply $\inper{m}{m'}{R'}$.
\end{itemize}
\end{lemma}

\begin{figure}[tp]
\small\omitGC
\[
  \begin{array}{c}
    \inferrule{\gclk{p}{\Unit{\Delta}{\BodyC{\Phi}}} \\\\ |\vec n| = |\Delta| \\
                 \inper{\vec n}{\vec n'}{\Delta}_{\cdot, \cdot}}
                {\inper{\DMg{p}{\vec n}}{\DMg{p}{\vec n'}}{\PMod}}
    \quad
    \inferrule{\inperr{\intp{A}{\rho}}{\intp{A}{\rho'}}{\PUniv{\ulg{i}}}{R} \\
                 \inper{n}{n'}{R} \\\\
                 \inper{\vec n}{\vec n'}{\Delta}_{(\rho, n), (\rho', n')}}
                {\inper{(n, \vec n)}{(n', \vec n')}{(A, \Delta)}_{\rho, \rho'}}
    \\ \noalign{\vskip 1.2ex}
    \inferrule{\inper{(\Phi, \rho)}{(\Phi', \rho')}{\mathsf{Body}}}
                {\inper{\DMl{\cdot}{\BodyO{\Phi}}{\rho}}{\DMl{\cdot}{\BodyO{\Phi'}}{\rho'}}{\PMod}}
    \quad
    \inferrule{\mathsf{next}(h) = a \\ \mathsf{next}(h') = a' \\
                 \inperr{a}{a'}{\PUniv{\ulg{i}}}{R} \\\\
                 \forall \inper{m}{m'}{R}.\;
                   \inper{\mapp{h}{m}}{\mapp{h'}{m'}}{\PMod}}
                {\inper{h}{h'}{\PMod}}
    \\ \noalign{\vskip 1.2ex}
    \inferrule{\inper{(\Phi, \rho)}{(\Phi', \rho')}{\mathsf{Body}} \\
                 \rho_1 = \intpb{\Phi}{\rho} \\ \rho_1' = \intpb{\Phi'}{\rho'} \\\\
                 \inperr{\intp{A}{\rho_1}}{\intp{A'}{\rho_1'}}{\PUniv{\ulg{i}}}{R} \\
                 \inper{\intp{M}{\rho_1}}{\intp{M'}{\rho_1'}}{R}}
                {\inper{(\Phi, \Ent{y}{\EDef{\fopq}{\fpriv}{A}{M}}, \rho)}
                       {(\Phi', \Ent{y}{\EDef{\fopq'}{\fpriv'}{A'}{M'}}, \rho')}{\mathsf{Body}}}
  \end{array}
\]
\vspace{-11px}
\caption{The PER for module values ($\Theta; \Xi$ are omitted)}
\label{fig:sem:mod}
\vspace{-10px}
\end{figure}

In addition to the PER model for types and terms, modelling modules also requires a
PER model for modules. %
At a high level, parameterized modules can be viewed as closures: their
telescopes wait for parameters, and their computation is only triggered by a member
access. %
In this spirit, we define the following three relations (\Cref{fig:sem:mod}):
\begin{itemize}
\item \rocq{Core.Semantic.PER.Definitions}{per_dmod}{$\inper{h}{h'}{\PMod}$} is the main relation relating two module values. %
  Intuitively, it means that $h$ and $h'$ hold related parameters pointwise, and their
  members are also related pointwise. %
  This relation is defined in terms of the next two relations. 
\item \rocq{Core.Semantic.PER.Definitions}{per_gargs}{$\inper{\vec n}{\vec n'}{\Delta}_{\rho, \rho'}$} says that $\vec n$ and $\vec n'$
  are pointwise related by the types in $\Delta$, evaluated in $\rho$ and $\rho'$,
  respectively. %
  This relation simulates a module application, where a telescope is discharged from
  the innermost. %
  The step case in \Cref{fig:sem:mod} is critical: when the context is $A, \Delta$,
  $n$ and $n'$ are related by the PER generated by evaluating $A$. %
  $\vec n$ and $\vec n'$ are then inductively related in $\rho, n$ and $\rho', n'$. %
  This relation is used to relate the parameters of global modules. %
\item Finally, \rocq{Core.Semantic.PER.Definitions}{per_body}{$\inper{(\Phi, \rho)}{(\Phi', \rho')}{\mathsf{Body}}$} relates two
  bodies with their captured environments. %
  The relation iteratively relates pointwise entries by accumulated environments
  obtained from previous entries. %
  We only show the step case for definitions in \Cref{fig:sem:mod}, where two definition bodies are
  related after being evaluated in environments generated by their prior bodies. %
  This relation is used to model bodies of local modules with an empty telescope. %
\end{itemize}
A fallback case of the $\PMod$ model is the $\inper{h}{h'}{\PMod}$ case, where
\rocq{Core.Semantic.PER.Definitions}{nextparam}{$\mathsf{next}(h)$} computes the next domain type from $h$: for a global module, this
can be obtained from the global context, and for a local one, this can be obtained
from its non-empty telescope. %
Then $h$ and $h'$ are related extensionally, i.e.\ the results of applying them to
related parameters remain related.

Finally, with both PERs for values and modules, we define the PER for contexts
\rocq{Core.Semantic.PER.Definitions}{per_ctx_env}{${\ctxper{\Gamma}{\Gamma'}{R}}$} inductively. %
Each case captures a form of binding in a context and relates types or modules pointwise. %
The result relation $R$ also relates two environments pointwise, according to the
types and modules in $\Gamma$ and $\Gamma'$. %
We omit its definition here.

\subsection{Four-value Pattern and Completeness}\label{sec:fund:four-val}

To prove completeness, the next step is to define semantic judgments. %
However, this step is substantially more complex in \McTTmod than in \McTT because of
the removal of explicit substitutions. %
In \McTT, explicit substitutions delay their applications and introduce the \emph{commutativity} equation
$\intp{M[\sigma]}{\rho} = \intp{M}{\intp{\sigma}{\rho}}$ \emph{by definition}
(cf.\ \Cref{sec:overview:subst}). %
This equation no longer holds after the removal. %
Instead, we must maintain it as an invariant using PERs, via the \rocq{Core.Semantic.PER.Chain}{rel_chain}{four-value pattern}. %
Given a binary relation $R$, we write $\pchain{a_1, \ldots, a_i}{R}$ for
$a_{j_1} \approx a_{j_2} \in R$ for all $j_1$ and $j_2$. %
This notion is well-defined if $R$ is a PER. %
We often set $i = 4$, hence four-value. %

Let us first work with \emph{\rocq{Core.Syntactic.Syntax}{GCtx}{fixed $\GC$}} and define semantic judgments in order:
weakenings, substitutions, and then terms, each judgment depending on the previous
ones. %
We will consider varying global contexts later. %
A semantic weakening respects environment-PERs. %
\begin{definition}[\rocq{Core.Completeness.LogicalRelation.Definitions}{rel_wk}{Semantic weakening}]\label{def:sem-weak}
  $\semweak \varphi \Delta$ holds when $\Gamma \approx \Gamma \searrow R$,
  $\Delta \approx \Delta \searrow R'$, and for all $\rho \approx \rho' \in R$
  we have $\intp\varphi \rho \approx \intp\varphi{\rho'} \in R'$, where
  $\intp\varphi\rho(d) ::= \rho(\varphi(d))$.
\end{definition}
We define semantic substitutions similarly. %
Note that we use the four-value pattern to ensure that the relation between substitutions is invariant
under all semantic weakenings:
\begin{definition}[\rocq{Core.Completeness.LogicalRelation.Definitions}{rel_sub}{Semantic substitutions}]\label{def:sem-subst}
  $\semtyeq{\sigma}{\sigma'}{\Delta}$ holds when
  \begin{itemize}
  \item $\Gamma \approx \Gamma \searrow R$ and
    $\Delta \approx \Delta \searrow R_O$, and
  \item for every $\Gamma' \approx \Gamma' \searrow R'$,
    $\semweak[\Gamma']{\varphi}{\Gamma}$, and $\rho \approx \rho' \in R'$, the four
    values are related:
    \[
      \{~\intp{\sigma[\varphi]}{\rho},\
            \intp{\sigma}{\intp{\varphi}{\rho}},\
            \intp{\sigma'}{\intp{\varphi}{\rho'}},\
            \intp{\sigma'[\varphi]}{\rho'}~\}
      \subseteq R_O
    \]
    where evaluation of a substitution is defined pointwise: $\intp{\sigma}{\rho}(d) ::= \intp{\sigma(d)}{\rho}$. 
  \end{itemize}
\end{definition}
The four-value pattern encodes commutativity in $R_O$ so that we can reason about it using
$R_O$'s transitivity. %
The same applies to typing. %
Semantic typing with fixed $\GC$ is given by the same principle: the four-value
pattern ensures types and terms are invariant under all semantic substitutions:
\begin{definition}[\rocq{Core.Completeness.LogicalRelation.Definitions}{rel_exp}{Semantic typing}]\label{def:sem-typing}
  $\semtyeq{M}{M'}{A}$ holds when
  \begin{itemize}
  \item $\Gamma \approx \Gamma \searrow R$, and
  \item for every $\Gamma' \approx \Gamma' \searrow R'$, every
    $\semtyeq[\Gamma']{\sigma}{\sigma'}{\Gamma}$, and every
    $\rho \approx \rho' \in R'$, there exist $i$ and $R_A$ such that the
    \emph{type-level} four-value relation holds:
    \[
      \{~\intp{A[\sigma]}{\rho},\
      \intp{A}{\intp{\sigma}{\rho}},\
      \intp{A}{\intp{\sigma'}{\rho'}},\
      \intp{A[\sigma']}{\rho'}~\}
      \subseteq \Uc_{\ulg{i}} \searrow R_A
    \]
    and the \emph{term-level} four-value relation holds at the same $R_A$:
    \[
      \{~\intp{M[\sigma]}{\rho},\
      \intp{M}{\intp{\sigma}{\rho}},\
      \intp{M'}{\intp{\sigma'}{\rho'}},\
      \intp{M'[\sigma']}{\rho'}~\}
      \subseteq R_A
    \]
  \end{itemize}
\end{definition}
Intuitively, semantic typing should relate the evaluations of $M$ and $M'$ by a PER, invariantly
under all semantic substitutions. %
The actual definition is more complex because $M$ and $M'$ can only be related by an
output relation of the PER computed by $A$. %
Therefore, semantic typing is defined in two layers: the first uses the
four-value pattern to relate $A$'s evaluations in $\PUniv{\ulg{i}}$, returning $R_A$
as a result. %
It suffices to use large universes due to cumulativity, and irrelevance of PER ensures
$R_A$'s uniqueness up to logical equivalence. %
Then we use $R_A$ to relate the evaluations of $M$ and $M'$. %
In this way, we are still able to establish completeness, even though commutativity
does not hold in general. %

Next, we define other semantic judgments similarly. %
For example, the semantic equivalence of module expressions \rocq{Core.Completeness.LogicalRelation.Definitions}{rel_modexp}{$\semmod{\Gamma}{H}{H'}$}
is also defined in this way, but with $\PMod$ in place of PER. %
Semantic subtyping \rocq{Core.Completeness.LogicalRelation.Definitions}{rel_subtyp}{$\Gamma \vDash A \subseteq A'$} is slightly different. %
Since semantic subtyping is not symmetric, the four values cannot all be related by
one PER. %
Instead, for the same quantified $\sigma$, $\sigma'$, $\rho$ and $\rho'$, the judgment
requires the two commutations
$\inper{\intp{A[\sigma]}{\rho}}{\intp{A}{\intp{\sigma}{\rho}}}{\PUniv{\ulg{i}}}$ and
$\inper{\intp{A'[\sigma']}{\rho'}}{\intp{A'}{\intp{\sigma'}{\rho'}}}{\PUniv{\ulg{i}}}$,
and relates the two inner values by semantic subtyping:
$\psubt{\intp{A}{\intp{\sigma}{\rho}}}{\intp{A'}{\intp{\sigma'}{\rho'}}}{\ulg{i}}$. %
We additionally define the semantic context \rocq{Core.Completeness.LogicalRelation.Definitions}{valid_ctx}{$\vDash \Gamma$} inductively, where each
component's semantic well-formedness is guarded by previous semantic judgments. %

So far, we have been omitting $\GC$ most of the time: \Cref{sec:semantics:eval} and
previous semantic judgments assume fixed $\GC$. %
However, fixing $\GC$ in semantic judgments is not enough to prove the fundamental
theorems. %
An induction on the syntactic judgments requires reasoning about global context
extensions too. %
Luckily, global contexts and stacks do not change while typing a term, so we only need
to consider their semantic weakenings. %
We say that $\Theta_1 \mathbin{;} \Xi_1$ \emph{\rocq{Core.Syntactic.System.Global.Presup}{gctx_embedding}{embeds}} into
$\Theta_2 \mathbin{;} \Xi_2$ when $\wfgs{\Theta_2}{\Xi_2}$ and resolution is
preserved: (1) resolution to a definition is identical, (2) resolution to a module may
grow by new bindings with fresh labels, and (3) open frames may be closed.  %
An embedding is \emph{valid}, written
\rocq{Core.Completeness.LogicalRelation.Definitions}{valid_gctx_embedding}{$\Theta_1 \mathbin{;} \Xi_1 \preccurlyeq \Theta_2 \mathbin{;} \Xi_2$}, when moreover
$\wfgs{\Theta_1}{\Xi_1}$ and every resolvable path $p$ in $\Theta_1 \mathbin{;} \Xi_1$
resolves to a semantically well-formed entry (a named binding, a module, a module
expression, or a record type) in $\Theta_2 \mathbin{;} \Xi_2$.  The full semantic
judgments with explicit $\Theta \mathbin{;} \Xi$ then quantify over all valid
embeddings:
\begin{definition}[\rocq{Core.Completeness.LogicalRelation.Definitions}{sem_exp_eq}{Full semantic typing}]\label{def:full-sem-typing}
  $\Theta \mathbin{;} \Xi \mathbin{;} \semeq{\Gamma}{M}{M'}{A}$ holds when for any
  $\Theta \mathbin{;} \Xi \preccurlyeq \Theta_2 \mathbin{;} \Xi_2$, both
  $\vDash \Gamma$ and $ \semeq{\Gamma}{M}{M'}{A}$ hold in
  $\Theta_2 \mathbin{;} \Xi_2$.
\end{definition}
We define other full semantic judgments similarly. %
We show that all global-context extensions performed by \McTTmod are valid, which leads to
the fundamental theorems.
\begin{theorem}[\rocq{Core.Completeness.FundamentalTheorem}{completeness_fundamental}{Fundamental theorems}]\label{thm:fund}
If $\tyeq{\Gamma}{M}{M'}{A}$ then $\Theta \mathbin{;} \Xi \mathbin{;} \semeq{\Gamma}{M}{M'}{A}$, and
similarly for all other judgments of \Cref{sec:syntax}.
\end{theorem}
Completeness is a consequence of the fundamental theorems (\Cref{thm:fund}).
\begin{theorem}[\rocq{Core.Completeness}{completeness}{Completeness of NbE}]\label{thm:completeness}
If $\tyeq{\Gamma}{M}{M'}{A}$ then $\nbe^A_\Gamma(M) = \nbe^A_\Gamma(M')$.
\end{theorem}

\subsection{Kripke Model and Soundness}\label{sec:fund:soundness}

Compared to completeness, extending the soundness proof of \McTT is
much more modest, so we only go over the high-level ideas. %
For detailed definitions, please refer to the Rocq development. %
Again, we start with fixed $\GC$ and define the model. %
The soundness proof relies on a Kripke model indexed by a context which respects
Kripke weakenings. %
A Kripke weakening, denoted by \rocq{Core.Soundness.Weakening.Definitions}{wk_kripke}{$\wkk{\Gamma}{\varphi}{\Delta}$}, says that $\Delta$ is
a prefix of $\Gamma$, up to context subtyping (hence also definitional equivalence). %
Following \McTT, the Kripke model is defined by an inductive predicate in a
well-founded recursion in $u$, written as \rocq{Core.Soundness.LogicalRelation.Definitions}{glu_univ_elem}{$\gluret{a}{u}{P \searrow El}$}. %
This predicate is also weakly partially functional: both $P$ and $El$ are regarded as
output relations, uniquely determined by $a$. %
The idea is that a domain type $a$ computes two Kripke predicates: $P$ is the
predicate to relate syntactic types, and $El$ to relate domain values and syntactic
terms. %
We write $\gluty{\Gamma}{A}{P}$ to say that $A$ relates to $a$ in $\Gamma$ under $P$
computed by $a$. %
$ \gluel{\Gamma}{M}{A}{m}{El}$ means that $M$ and $m$ are related syntactic and
semantic counterparts, of type $A$ under $El$. %
Kripkeness of the model requires both $P$ and $El$ to respect Kripke weakenings. %

Since modules cannot be returned by a computation, and modules must always be consumed
by member accesses that result in terms, we do not need a Kripke model for modules and
module expressions. %
We only need to ensure all term bindings respect the Kripke model, so that $\delta$
reduction of a member access can be soundly modelled. %

To state the semantic judgments, we first generalize $\gluret{a}{u}{P \searrow El}$ to
contexts. %
The Kripke model of a context, written as \rocq{Core.Soundness.LogicalRelation.Definitions}{glu_ctx_env}{$\gluctx{\Gamma}{Sb}$}, is defined
inductively. %
It says that $\Gamma$ is semantically well-formed and returns a relation $Sb$. %
$\glusb{\Delta}{\sigma}{\rho}{Sb}$ relates the substitution and the environment under
$Sb$ and also respects Kripke weakenings. %
This model says that for every type $A$ in an entry (note local modules are skipped),
$A[\sigma]$ and $\intp A \rho$ are related by the Kripke model, for every related
pair of $\sigma$ and $\rho$. %
If the entry has a body $M$, then $M$ must respect the $El$ relation generated by
$\intp A \rho$ too. %
The semantic typing judgment is the same as in \McTT, with meta-level substitutions:
\begin{definition}[\rocq{Core.Soundness.LogicalRelation.Definitions}{glu_rel_exp}{Semantic typing for soundness}]\label{def:glu-exp}
  $\sound{\Gamma}{M}{A}$ holds when
  \begin{itemize}
  \item $\gluctx{\Gamma}{Sb}$, and
  \item for every $\glusb{\Delta}{\sigma}{\rho}{Sb}$, there
    exist $P$ and $El$ such that $\gluret{\intp{A}{\rho}}{\ulg{i}}{P \searrow El}$ and
    $\gluel{\Delta}{M[\sigma]}{A[\sigma]}{\intp{M}{\rho}}{El}$.
  \end{itemize}
\end{definition}
We only need two additional semantic judgments: $\Vdash \Gamma$ is
$\gluctx{\Gamma}{Sb}$ for some $Sb$, and $\Gamma \Vdash_{\mathsf{u}} S$ is
$\Vdash \Gamma$, and either $S = \LUniv{i}$ or $S = \kw{Type}@\{L\}$ with
$\sound{\Gamma}{L}{\LevelT{i}}$ for some $i$.

As for completeness (\Cref{def:full-sem-typing}), we now consider extensions of
$\GC$. %
We say $\Theta \mathbin{;} \Xi$ \emph{embeds soundly} into
$\Theta_1 \mathbin{;} \Xi_1$, denoted by
\rocq{Core.Soundness.LogicalRelation.Definitions}{glu_gctx_embedding}{$\Theta
  \mathbin{;} \Xi \preccurlyeq_{\mathsf{s}} \Theta_1 \mathbin{;} \Xi_1$}, when (1)
$\Theta \mathbin{;} \Xi$ embeds into $\Theta_1 \mathbin{;} \Xi_1$, and (2) for every
$p.x$ bound to $A$ in $\GC$ that is opaque, i.e.\ either an \mcttinline{axiom} or
\mcttinline{abstract def}, for any $\Vdash \Gamma$, $\sound{\Gamma}{p.x}{A}$ hold in
$\Theta_1 \mathbin{;} \Xi_1$. %
Full semantic judgments are defined by quantifying over sound embeddings:
\begin{definition}[\rocq{Core.Soundness.LogicalRelation.Definitions}{glu_exp}{Full semantic judgments for soundness}]\label{def:full-sem-sound}
  Each judgment holds when its counterpart with fixed $\GC$ holds in every
  $\Theta_1 \mathbin{;} \Xi_1$ such that
  $\Theta \mathbin{;} \Xi \preccurlyeq_{\mathsf{s}} \Theta_1 \mathbin{;} \Xi_1$:
  \begin{itemize}
  \item $\Vdash \Theta \mathbin{;} \Xi \mathbin{;} \Gamma$ holds when $\Vdash \Gamma$ in
    $\Theta_1 \mathbin{;} \Xi_1$;
  \item $\Theta \mathbin{;} \Xi \mathbin{;} \sound{\Gamma}{M}{A}$ holds when
    $\sound{\Gamma}{M}{A}$ in $\Theta_1 \mathbin{;} \Xi_1$;
  \item $\Theta \mathbin{;} \Xi \mathbin{;} \Gamma \Vdash_{\mathsf{u}} S$ holds when
    $\Gamma \Vdash_{\mathsf{u}} S$ in $\Theta_1 \mathbin{;} \Xi_1$.
  \end{itemize}
\end{definition}

\begin{theorem}[\rocq{Core.Soundness.FundamentalTheorem}{soundness_fundamental}{Fundamental Theorem for Soundness}]\label{thm:fund-sound}
If $\hastype{\Gamma}{M}{A}$ then $\Theta \mathbin{;} \Xi \mathbin{;} \sound{\Gamma}{M}{A}$.
\end{theorem}

\begin{theorem}[\rocq{Core.Soundness}{soundness}{Soundness of NbE}]\label{thm:soundness}
If $\hastype{\Gamma}{M}{A}$ then $\tyeq{\Gamma}{M}{\nbe^A_\Gamma(M)}{A}$.
\end{theorem}

\section{Post-NbE and Optimized Implementation}\labeledit{sec:impl}


Proving NbE is the major piece in the Rocq development, but that alone does not make
\McTTmod a proof assistant. %
In this section, we describe what comes after NbE: a complete and sound type-checking
algorithm, a command semantics, and a proven correct optimized implementation via a
refinement proof. %

\subsection{Algorithmic Type-checking}\label{sec:impl:tc}

Following \McTT, we define the following algorithmic judgments for type-checking:
\begin{itemize}
\item \rocq{Algorithmic.Typing.Definitions}{alg_type_infer}{$\ainfer{\Gamma}{M}{W}$} infers the normal type $W$ from $M$; it is
  syntax-directed. 
\item \rocq{Algorithmic.Typing.Definitions}{alg_type_check}{$\acheck{\Gamma}{M}{A}$} checks $M$ against a given type $A$.  %
  Checking simply infers $M$'s normal type and checks whether $A$ is a supertype. %
\item \rocq{Algorithmic.Subtyping.Definitions}{alg_subtyping}{$\asubtyp{\Gamma}{W}{A}$} checks whether $W$ is a subtype of $A$. %
  The algorithm normalizes $A$ and then compares the result with $W$ structurally
  following the subtyping rules.
\item \rocq{Algorithmic.Typing.Definitions}{alg_modexp}{$\awfmod{\Gamma}{H}$} checks the well-formedness of the module expression $H$,
  and is also syntax-directed. %
  It checks that telescopes are respected and member accesses are successful.
\end{itemize}
Algorithmic typing also refers to resolution (\Cref{sec:syntax:resolution}), e.g.
\[
  \inferrule{\awfmod{\Gamma}{H} \\ \denote{\Gamma}{\Mem{H}{x}}{\mathcal{R}} \\
    \mty{\mathcal{R}} = A \\ \nbe_\Gamma(A) = W}
  {\ainfer{\Gamma}{\Mem{H}{x}}{W}}
\]
The well-formedness of $H$ checked by $\awfmod{\Gamma}{H}$ ensures the success of
resolution, so that $\mathcal{R}$ and $\mty{\mathcal{R}}$ exist. %
The inferred type is the normal form of $A$. %
We show that type checking is sound and complete, hence also decidable:
\begin{theorem}[\rocq{Algorithmic.Typing.Lemmas}{alg_type_check_sound}{Soundness} and \rocq{Algorithmic.Typing.Lemmas}{alg_type_check_complete}{Completeness} of Type Checking]\label{thm:tc}
  If $\wfctx{\Gamma}$, then
  \begingroup\omitGC
  \par\noindent
  \begin{tabular}{@{}p{0.47\linewidth}@{\hspace{0.04\linewidth}}p{0.47\linewidth}@{}}
    \emph{Soundness}: $\ainfer{\Gamma}{M}{W}$ implies $\hastype{\Gamma}{M}{W}$, and
    $\acheck{\Gamma}{M}{A}$ with $\wftype{\Gamma}{A}$ implies $\hastype{\Gamma}{M}{A}$;
    &
    \emph{Completeness}: $\hastype{\Gamma}{M}{A}$ implies $\acheck{\Gamma}{M}{A}$,
    i.e.\ $\ainfer{\Gamma}{M}{W}$ with $\asubtyp{\Gamma}{W}{A}$.
  \end{tabular}
  \endgroup
\end{theorem}
Completeness suggests that the inference always returns the principal type. %
The principality requires more work due to universe polymorphism. %
Consider an inference $\PiT A B \Rightarrow \Univ{W}$. %
$W$ is a result of $A$'s universe level $W_A$ and $B$'s $W_B$. %
However, $W_B$ is inferred with $A$ in the context, while $W$ must not depend on $A$,
so we must consider whether $W_B$ refers to $\ix 0: A$ or not. %
If $\ix 0$ is referred to, then $W$ is computed by
$\maxl{W_A}{(\omega \cdot i + \omega)}$, where $W_B : \LevelT i$. %
If not, then $W_B$ can be strengthened, i.e. there exists $W_B'$ s.t.
$W_B = W_B'[\wk]$ where $\wk$ weakens a context by one, and $W = \maxl{W_A}{W_B'}$. %
\begin{lemma}[\rocq{Algorithmic.Strengthening}{nf_strengthen_shift}{Strengthening}]\label{lem:strengthening}
  If $\wfctx{(\Gamma, A)}$, $\wftype{\Gamma}{B}$, and
  $\hastype{\Gamma, A}{W[\wk]}{B[\wk]}$ for a normal form $W$, then
  $\hastype{\Gamma}{W}{B}$.
\end{lemma}
With strengthening, we can then show the principality. %

\subsection{Command Semantics}\labeledit{sec:impl:commands}

A \McTTmod source file is driven by commands. %
For an end-to-end verification, we also define a command semantics
\rocq{Core.Syntactic.System.Command}{run_cmd}{$\runcmd{\Theta}{\Xi}{ch}{C}{\Theta'}{\Xi'}$}, which says that $\GC$ becomes
$\Theta'\mathbin{;}\Xi'$ after executing the command $C$, where $\mathit{ch}$ is a
list of currently loading paths due to \mcttinline{import}s to detect cycles. %
The command semantics has a case for each command type. %
Each rule checks the well-formedness of various declarations, label freshness, privacy
and cycle freedom. %
In particular, \mcttinline{import} and \mcttinline{module}'s semantics are in charge
of modifying global contexts and context stacks. %
We write \rocq{Core.Syntactic.System.Command}{run_cmds}{$\runcmds{\Theta}{\Xi}{ch}{\vec C}{\Theta'}{\Xi'}$} for the transitive closure
of the command semantics. %
Running commands is deterministic and preserves the well-formedness of the global
state. %
The command interpreter is sound and complete w.r.t. the semantics. 
\begin{theorem}[\rocq{Core.Syntactic.System.Command}{run_functional}{Determinacy}]\label{thm:determinacy}
  If $\runcmd{\Theta}{\Xi}{\mathit{ch}}{C}{\Theta_1}{\Xi_1}$ and
  $\runcmd{\Theta}{\Xi}{\mathit{ch}'}{C}{\Theta_2}{\Xi_2}$, then $\Theta_1 = \Theta_2$ and
  $\Xi_1 = \Xi_2$.
\end{theorem}
\begin{theorem}[\rocq{Core.Syntactic.System.Command}{run_wf}{Preservation of Well-formedness}]\label{thm:preservation}
  If $\wfgs{\Theta}{\Xi}$ and $\runcmd{\Theta}{\Xi}{\mathit{ch}}{C}{\Theta'}{\Xi'}$, then
  $\wfgs{\Theta'}{\Xi'}$ and every binding $p \mapsto U$ of $\Theta$ is in $\Theta'$.
\end{theorem}
\begin{theorem}[\rocq{Extraction.Command}{prog_impl_sound}{Soundness} and \rocq{Extraction.Command}{prog_impl_complete}{Completeness} of Command Interpreter]\label{thm:interp}
  For a source path $p$,
  \begin{itemize}
  \item Soundness: if the interpreter succeeds on $p$ with $\Theta$ and $U$, then $p$
    parses to some $\vec C$ with
    $\runcmds{\cdot}{\cdot}{[p]}{\vec C}{\Theta'}{(p, \fkmod, U)}$ for some $\Theta'$
    having the same path-unit associations as $\Theta$.
  \item Completeness: if $p$ parses to $\vec C$ and
    $\runcmds{\cdot}{\cdot}{[p]}{\vec C}{\Theta'}{(p, \fkmod, U)}$, then the
    interpreter succeeds on $p$ with $U$ and a global context having the same
    path-unit associations as $\Theta'$.
  \end{itemize}
\end{theorem}

\subsection{Extraction and Optimizations by Refinement}\label{sec:impl:opt}

\McTTmod in its current form can only handle toy examples. %
For example, global contexts organized as associated lists are good for induction but
bad for execution. %
An expensive binding, e.g. \mcttinline{def big : Nat := plus 1000 1000 end}, is
performed every time it is referred to, according to the na\"ive, declarative
algorithmic rule. %
In general, core data structures and judgments are formulated with \emph{clarity} as
the top priority, not performance. %
An optimization creates special cases, and necessitates deviations from the clean
specifications. %
In \McTTmod, we have performed substantial optimizations, and proved that the
optimized extraction is equivalent to the specification by \rocqpage{Reference.Refinement}{refinement proofs}. %

First, instead of associated lists, we use Rocq's \rocqpage{Extraction.FastGlobal}{AVL maps}
(\texttt{Stdlib.FSets.FMapAVL}) to represent global contexts, so that lookups have
logarithmic complexity instead of linear. %
This optimization allows \McTTmod to handle a global context with thousands of paths
and more. %
We use a relation to show that an AVL map refines an associated list if the keys are
indeed unique and the order of associations does not matter. %

The next optimization is to \rocq{Extraction.FastGlobal}{fe_def}{precompute
  transparent global bindings}. %
For the \mcttinline{big} example, \McTTmod's implementation evaluates it at
declaration time and associates both \mcttinline{plus 1000 1000} and \mcttinline{2000}
with \mcttinline{big}. %
The \rocq{Extraction.FastValues}{stored_value_ok}{correctness invariant} then asserts
the original body evaluates to the stored domain value in an empty environment. %
Whilst the declarative evaluation rule reads \mcttinline{plus 1000 1000} when
$\delta$-reducing \mcttinline{big}, the actual implementation reads \mcttinline{2000}
directly, and a \rocq{Extraction.Evaluation}{stored_def_value}{refinement proof} shows
that the implementation matches up with the specification due to the invariant. %

Besides the normalizer, the type-checker is also optimized. %
Consider the example of \mcttinline{Iter.twice Nat (plus 3) 1} in \Cref{sec:action:modules}. %
The na\"ive algorithmic rule for applications only looks at one argument at a time, so
it repeatedly infers types of \mcttinline{Iter.twice}, \mcttinline{Iter.twice Nat}
and then \mcttinline{Iter.twice Nat (plus 3)} to check against their arguments. %
An \rocq{Extraction.TypeCheck}{type_infer_app_in}{optimized way} instead is to only infer \mcttinline{Iter.twice} once, and then we
type-check against all arguments in one go. %
On the proof side, we maintain the invariant that the types obtained from inferences
are the same as normalizing the type of \mcttinline{Iter.twice} with corresponding
arguments. %

With other optimizations, \McTTmod can satisfactorily check \mcttinline{Prelude} in 4
seconds.

\section{Related Work}\labeledit{sec:related}



\textit{Modules in proof assistants:} Rocq~\cite{rocq} implements an ML-style module system
with signatures and functors in its kernel~\cite{DBLP:conf/tphol/Chrzaszcz03}. %
Its design descends from the ML module systems, where MacQueen explained structures
and signatures by dependent types~\cite{DBLP:conf/popl/MacQueen86}, translucent
sums~\cite{DBLP:conf/popl/HarperL94} and manifest types~\cite{DBLP:conf/popl/Leroy94}
account for the sharing of type definitions, and applicative
functors~\cite{DBLP:conf/popl/Leroy95} parameterize modules over modules. %
Courant~\cite{DBLP:conf/tlca/Courant97,DBLP:journals/jfp/Courant07} carried these
ideas over to module calculi for pure type systems, with manifest and abstract
components and functors. %
A different line of work, by Pollack~\cite{DBLP:journals/fac/Pollack02}, Coquand et
al.~\cite{DBLP:conf/tlca/CoquandPT03} and Luo~\cite{DBLP:conf/types/Luo08}, uses
dependently typed records with manifest fields as modules in intensional type
theory. %
In practice, Rocq libraries also organize algebraic hierarchies with type
classes~\cite{DBLP:conf/tphol/SozeauO08,DBLP:journals/mscs/SpittersW11,DBLP:conf/popl/WadlerB89},
and with canonical
structures~\cite{DBLP:conf/tphol/GarillotGMR09,DBLP:conf/itp/MahboubiT13}; both are
resolved by elaboration rather than by the kernel. %

\McTTmod's module system is inspired by Agda. %
Nevertheless, Agda's modules are handled by the elaborator. %
Its core only handles fully qualified names, and modules' encapsulation is lost in the
core. %
In contrast, \McTTmod's modules are fully modelled, and features like module
applications, module aliases and submodules are covered by our meta-theoretic
properties. %
Moreover, records and parameterized modules play a similar role of module signatures
and functors in Rocq. %
Compared to ML-style modules, telescopes are less expressive, but they are already
part of the core, so we do not need a separate module language. %

\textit{Universe polymorphism:} Harper and Pollack~\cite{DBLP:journals/tcs/HarperP91} and
Courant~\cite{DBLP:conf/tphol/Courant02} introduced universe variables and constraints
into type checking with universes, and Sozeau and
Tabareau~\cite{DBLP:conf/itp/SozeauT14} implemented constraint-based universe
polymorphism in Rocq, later extended to cumulative inductive
types~\cite{DBLP:conf/rta/TimanyS18}. %
Bezem et al.~\cite{bezem_type_2023} studied a type theory with explicit universe
level variables.  %
Kov\'acs~\cite{DBLP:conf/csl/Kovacs22} studied generalized universe hierarchies with
first-class levels, and Danielsson et al.~\cite{DBLP:journals/pacmpl/DanielssonFK26}
proved normalization for a type theory with first-class universe levels, akin to
Agda. %
\McTTmod combines Agda-style first-class levels with cumulativity and covariant
subtyping, and supports \mcttinline{Level@n : Type@0} indexed by natural numbers,
which yields $\omega^2 + \omega$ universes. %
An alternative design is non-cumulative universes (hence no subtyping) studied by
Jiang et al.~\cite{DBLP:journals/pacmpl/JiangHO25}, which models Agda and Lean more
faithfully. %
Cumulativity or not is orthogonal to modularity, and we expect them to be compatible
with \McTTmod. %

\textit{Normalization by evaluation}: NbE was introduced by Berger and
Schwichtenberg~\cite{DBLP:conf/lics/BergerS91} and
Martin-L\"of~\cite{martin-lof_intuitionistic_1975}. %
We primarily follow the untyped domain and PER model developed by Abel et
al.~\cite{DBLP:conf/mfps/AbelCD07,abel_normalization_2013}. %
The same technique has been applied to sized
types~\cite{DBLP:journals/pacmpl/0001VW17}, modal type
theories~\cite{DBLP:journals/pacmpl/GratzerSB19,DBLP:journals/jfp/HuJP23}, and
non-cumulative universes~\cite{DBLP:journals/pacmpl/JiangHO25}. %
Another line of work establishes NbE using various category-theoretical
techniques~\cite{DBLP:conf/rta/AltenkirchK16,DBLP:journals/lmcs/AltenkirchK17,DBLP:journals/tcs/Coquand19,gratzer_normalization_2022,DBLP:conf/lics/SterlingA21}. %
Most of these developments build on generalized algebraic
theories~\cite{DBLP:journals/apal/Cartmell86} or categories with
families~\cite{DBLP:conf/types/Dybjer95}, and work on categories with contexts as
objects and substitutions as morphisms. %
\McTTmod commits to a term-syntax-based core calculus by dropping explicit
substitutions entirely and encode substitution as a meta-operation, in favor of a minimal formulation of syntactic judgments. %
The commutativity equation of evaluation is encoded as an invariant in semantic
judgments of completeness (\Cref{sec:fund:four-val}) instead.


\textit{Mechanized meta-theory and verified kernels:} Mechanized normalization and
decidability proofs for type theories have been developed in
Agda~\cite{DBLP:conf/types/Danielsson06,DBLP:journals/entcs/Chapman09,DBLP:journals/pacmpl/0001OV18,DBLP:journals/jfp/HuJP23}
and
Rocq~\cite{DBLP:conf/cpp/WieczorekB18,DBLP:conf/cpp/AdjedjLMPP24,DBLP:journals/pacmpl/0001GHP25},
and have been extended to observational
equality~\cite{DBLP:journals/pacmpl/PujetT22,DBLP:journals/pacmpl/PujetT23,DBLP:conf/esop/PujetT24},
irrelevance~\cite{DBLP:journals/pacmpl/LiuCW25}, and surjective
pairing~\cite{DBLP:journals/pacmpl/LiuW26}. %
These developments only consider de Bruijn-indexed contexts for local variables,
without a global context of definitions. %
MetaRocq~\cite{DBLP:conf/itp/AnandBCST18,DBLP:journals/jar/SozeauABCFKMTW20,DBLP:journals/pacmpl/SozeauBFTW20}
formalizes Rocq's type theory PCuIC~\cite{DBLP:journals/corr/abs-1710-03912} with a
global context, and verifies a type checker and erasure; the completeness of its
checker builds on bidirectional typing for
CIC~\cite{DBLP:conf/itp/Lennon-Bertrand21}. %
MetaRocq, however, assumes normalization, and does not formalize Rocq's module
system. %
Lean4Lean~\cite{DBLP:journals/corr/abs-2403-14064} implements an external type checker
for Lean in Lean and verifies parts of it. %
Con-Leche~\cite{con-leche} proves an external type checker for Lean consistent via an interpretation to
a set model, but it does not derive any computational properties. %
\McTTmod proves normalization, decidability of type-checking and consistency with
global contexts taken into account. %
Its extracted code is not only optimized, but also end-to-end verified w.r.t. the
declarative specification.


\section{Conclusions and Future Work}\labeledit{sec:concl}

We have presented \McTTmod, an end-to-end verified proof assistant that supports
Agda-style global and local parameterized modules, universe polymorphism with
$\omega^2 + \omega$ universes, and record types in the core language. %
We show that \McTTmod enjoys normalization, decidability of type-checking, and
consistency in Rocq, with the complex interactions among these modularity features. %
We further optimize the extracted code in various ways to ensure \McTTmod scales in
practice. %
To demonstrate that, we have developed the \mcttinline{Prelude} library, implementing
common data structures and proving their properties. 

\McTTmod shows that the framework is successful as a platform for type theoretic
research. %
We propose the following directions as future work. %
First, we are aiming to implement observational type theory with
impredicativity~\cite{DBLP:journals/pacmpl/PujetT23,DBLP:conf/esop/PujetT24,DBLP:journals/pacmpl/PujetT22}. %
Moreover, covariant subtyping is quite conservative. %
We think that \McTTmod can be extended with recent work on coercive
subtyping~\cite{DBLP:journals/pacmpl/AdjedjLBM26,DBLP:conf/esop/LaurentLM24,DBLP:journals/pacmpl/NajmaeiWAN26}. %
Other future work involves verified programmable parsing, verified unification,
implicit arguments, and type classes. %
We hope that \McTT as a framework becomes a testbed that combines robust theories with verified
implementations.

\section*{AI Disclosure}

Theoretical work about removing explicit substitutions was initially done by human on
paper. %
The Rocq development is primarily developed by AI agents: Claude Opus 4.8, 5, and
5.5. %
The workflow is that we humans make the top-level technical plans and start agents to
work on the proofs. %
The agents are instructed to provide timely updates, and we provide feedback based on
the updates and steer the agents if necessary. %
Specifically, we contribute to the theoretical advancements: identifying the need for
removing explicit substitutions and implementing these modularity features, proposing
the four-value pattern techniques, and defining the semantic judgments for
completeness and soundness. %
The agents then fill in the detailed proofs and show that our initial observations are
correct. %
This workflow can be considered as a advisor-student pattern and allows us to stay
high-level and focus on the general idea. %
This paper is written by us, with agents' assistance on reviews, edits, and \LaTeX{}
management.


\bibliography{ref}

\begin{thebibliography}{10}

\bibitem{DBLP:conf/popl/AbadiCCL90}
Mart{\'{\i}}n Abadi, Luca Cardelli, Pierre{-}Louis Curien, and Jean{-}Jacques
  L{\'{e}}vy.
\newblock Explicit substitutions.
\newblock In Frances~E. Allen, editor, {\em Conference Record of the
  Seventeenth Annual {ACM} Symposium on Principles of Programming Languages,
  San Francisco, California, USA, January 1990}, pages 31--46. {ACM} Press,
  1990.
\newblock \href {https://doi.org/10.1145/96709.96712}
  {\path{doi:10.1145/96709.96712}}.

\bibitem{abel_normalization_2013}
Andreas Abel.
\newblock {\em Normalization by evaluation: dependent types and
  impredicativity}.
\newblock Habilitation thesis, Ludwig-Maximilians-Universit{\"a}t M{\"u}nchen,
  2013.

\bibitem{DBLP:conf/mfps/AbelCD07}
Andreas Abel, Thierry Coquand, and Peter Dybjer.
\newblock Normalization by evaluation for {M}artin-{L}{\"{o}}f type theory with
  one universe.
\newblock In {\em Proceedings of the 23rd Conference on the Mathematical
  Foundations of Programming Semantics, MFPS 2007, New Orleans, LA, USA, April
  11-14, 2007}, volume 173 of {\em Electronic Notes in Theoretical Computer
  Science}, pages 17--39. Elsevier, 2007.
\newblock \href {https://doi.org/10.1016/j.entcs.2007.02.025}
  {\path{doi:10.1016/j.entcs.2007.02.025}}.

\bibitem{DBLP:journals/pacmpl/0001OV18}
Andreas Abel, Joakim {\"{O}}hman, and Andrea Vezzosi.
\newblock Decidability of conversion for type theory in type theory.
\newblock {\em Proc. {ACM} Program. Lang.}, 2({POPL}):23:1--23:29, 2018.
\newblock \href {https://doi.org/10.1145/3158111} {\path{doi:10.1145/3158111}}.

\bibitem{DBLP:journals/pacmpl/0001VW17}
Andreas Abel, Andrea Vezzosi, and Th{\'{e}}o Winterhalter.
\newblock Normalization by evaluation for sized dependent types.
\newblock {\em Proc. {ACM} Program. Lang.}, 1({ICFP}):33:1--33:30, 2017.
\newblock \href {https://doi.org/10.1145/3110277} {\path{doi:10.1145/3110277}}.

\bibitem{DBLP:journals/pacmpl/AdjedjLBM26}
Arthur Adjedj, Meven Lennon{-}Bertrand, Thibaut Benjamin, and Kenji Maillard.
\newblock Adaptt: Functoriality for dependent type casts.
\newblock {\em Proc. {ACM} Program. Lang.}, 10({POPL}):628--658, 2026.
\newblock \href {https://doi.org/10.1145/3776664} {\path{doi:10.1145/3776664}}.

\bibitem{DBLP:conf/cpp/AdjedjLMPP24}
Arthur Adjedj, Meven Lennon{-}Bertrand, Kenji Maillard, Pierre{-}Marie
  P{\'{e}}drot, and Lo{\"{\i}}c Pujet.
\newblock Martin-l{\"{o}}f {\`{a}} la coq.
\newblock In Amin Timany, Dmitriy Traytel, Brigitte Pientka, and Sandrine
  Blazy, editors, {\em Proceedings of the 13th {ACM} {SIGPLAN} International
  Conference on Certified Programs and Proofs, {CPP} 2024, London, UK, January
  15-16, 2024}, pages 230--245. {ACM}, 2024.
\newblock \href {https://doi.org/10.1145/3636501.3636951}
  {\path{doi:10.1145/3636501.3636951}}.

\bibitem{DBLP:conf/rta/AltenkirchK16}
Thorsten Altenkirch and Ambrus Kaposi.
\newblock Normalisation by evaluation for dependent types.
\newblock In Delia Kesner and Brigitte Pientka, editors, {\em 1st International
  Conference on Formal Structures for Computation and Deduction, {FSCD} 2016,
  Porto, Portugal, June 22-26, 2016}, LIPIcs, pages 6:1--6:16. Schloss Dagstuhl
  - Leibniz-Zentrum f{\"{u}}r Informatik, 2016.
\newblock URL: \url{https://doi.org/10.4230/LIPIcs.FSCD.2016.6}, \href
  {https://doi.org/10.4230/LIPICS.FSCD.2016.6}
  {\path{doi:10.4230/LIPICS.FSCD.2016.6}}.

\bibitem{DBLP:journals/lmcs/AltenkirchK17}
Thorsten Altenkirch and Ambrus Kaposi.
\newblock Normalisation by evaluation for type theory, in type theory.
\newblock {\em Log. Methods Comput. Sci.}, 13(4), 2017.
\newblock \href {https://doi.org/10.23638/LMCS-13(4:1)2017}
  {\path{doi:10.23638/LMCS-13(4:1)2017}}.

\bibitem{DBLP:conf/itp/AnandBCST18}
Abhishek Anand, Simon Boulier, Cyril Cohen, Matthieu Sozeau, and Nicolas
  Tabareau.
\newblock Towards certified meta-programming with typed template-coq.
\newblock In Jeremy Avigad and Assia Mahboubi, editors, {\em Interactive
  Theorem Proving - 9th International Conference, {ITP} 2018, Held as Part of
  the Federated Logic Conference, FloC 2018, Oxford, UK, July 9-12, 2018,
  Proceedings}, Lecture Notes in Computer Science, pages 20--39. Springer,
  2018.
\newblock \href {https://doi.org/10.1007/978-3-319-94821-8\_2}
  {\path{doi:10.1007/978-3-319-94821-8\_2}}.

\bibitem{DBLP:conf/lics/BergerS91}
Ulrich Berger and Helmut Schwichtenberg.
\newblock An inverse of the evaluation functional for typed lambda-calculus.
\newblock In {\em Proceedings of the Sixth Annual Symposium on Logic in
  Computer Science {(LICS} '91), Amsterdam, The Netherlands, July 15-18, 1991},
  pages 203--211. {IEEE} Computer Society, 1991.
\newblock \href {https://doi.org/10.1109/LICS.1991.151645}
  {\path{doi:10.1109/LICS.1991.151645}}.

\bibitem{bezem_type_2023}
Marc Bezem, Thierry Coquand, Peter Dybjer, and Martín Escardó.
\newblock Type {Theory} with {Explicit} {Universe} {Polymorphism}.
\newblock In {\em {DROPS}-{IDN}/v2/document/10.4230/{LIPIcs}.{TYPES}.2022.13}.
  Schloss-Dagstuhl - Leibniz Zentrum für Informatik, 2023.
\newblock URL:
  \url{https://drops.dagstuhl.de/entities/document/10.4230/LIPIcs.TYPES.2022.13},
  \href {https://doi.org/10.4230/LIPIcs.TYPES.2022.13}
  {\path{doi:10.4230/LIPIcs.TYPES.2022.13}}.

\bibitem{DBLP:conf/tphol/BoveDN09}
Ana Bove, Peter Dybjer, and Ulf Norell.
\newblock A brief overview of agda - a functional language with dependent
  types.
\newblock In Stefan Berghofer, Tobias Nipkow, Christian Urban, and Makarius
  Wenzel, editors, {\em Theorem Proving in Higher Order Logics, 22nd
  International Conference, {TPHOLs} 2009, Munich, Germany, August 17-20, 2009.
  Proceedings}, volume 5674 of {\em Lecture Notes in Computer Science}, pages
  73--78. Springer, 2009.
\newblock \href {https://doi.org/10.1007/978-3-642-03359-9_6}
  {\path{doi:10.1007/978-3-642-03359-9_6}}.

\bibitem{con-leche}
Joachim Breitner.
\newblock Con-leche: An external {Lean} checker with a proof of consistency.
\newblock \url{https://github.com/leanprover/con-leche}, 2026.
\newblock Accessed: 2026-11-18.

\bibitem{DBLP:journals/corr/abs-2403-14064}
Mario Carneiro.
\newblock Lean4lean: Towards a formalized metatheory for the lean theorem
  prover.
\newblock {\em CoRR}, abs/2403.14064, 2024.
\newblock \href {https://doi.org/10.48550/ARXIV.2403.14064}
  {\path{doi:10.48550/ARXIV.2403.14064}}.

\bibitem{DBLP:journals/apal/Cartmell86}
John Cartmell.
\newblock Generalised algebraic theories and contextual categories.
\newblock {\em Ann. Pure Appl. Log.}, 32:209--243, 1986.
\newblock \href {https://doi.org/10.1016/0168-0072(86)90053-9}
  {\path{doi:10.1016/0168-0072(86)90053-9}}.

\bibitem{DBLP:conf/kbse/CelikPG17}
Ahmet {\c{C}}elik, Karl Palmskog, and Milos Gligoric.
\newblock {iCoq}: regression proof selection for large-scale verification
  projects.
\newblock In Grigore Rosu, Massimiliano~Di Penta, and Tien~N. Nguyen, editors,
  {\em Proceedings of the 32nd {IEEE}/{ACM} International Conference on
  Automated Software Engineering, {ASE} 2017, Urbana, {IL}, {USA}, October 30 -
  November 03, 2017}, pages 171--182. {IEEE} Computer Society, 2017.
\newblock \href {https://doi.org/10.1109/ASE.2017.8115630}
  {\path{doi:10.1109/ASE.2017.8115630}}.

\bibitem{DBLP:journals/entcs/Chapman09}
James Chapman.
\newblock Type theory should eat itself.
\newblock In Andreas Abel and Christian Urban, editors, {\em Proceedings of the
  International Workshop on Logical Frameworks and Metalanguages: Theory and
  Practice, LFMTP@LICS 2008, Pittsburgh, PA, USA, June 23, 2008}, Electronic
  Notes in Theoretical Computer Science, pages 21--36. Elsevier, 2008.
\newblock URL: \url{https://doi.org/10.1016/j.entcs.2008.12.114}, \href
  {https://doi.org/10.1016/J.ENTCS.2008.12.114}
  {\path{doi:10.1016/J.ENTCS.2008.12.114}}.

\bibitem{DBLP:conf/tphol/Chrzaszcz03}
Jacek Chrzaszcz.
\newblock Implementing modules in the coq system.
\newblock In David~A. Basin and Burkhart Wolff, editors, {\em Theorem Proving
  in Higher Order Logics, 16th International Conference, {TPHOLs} 2003, Rom,
  Italy, September 8-12, 2003, Proceedings}, volume 2758 of {\em Lecture Notes
  in Computer Science}, pages 270--286. Springer, 2003.
\newblock \href {https://doi.org/10.1007/10930755_18}
  {\path{doi:10.1007/10930755_18}}.

\bibitem{DBLP:journals/tcs/Coquand19}
Thierry Coquand.
\newblock Canonicity and normalization for dependent type theory.
\newblock {\em Theor. Comput. Sci.}, 777:184--191, 2019.
\newblock URL: \url{https://doi.org/10.1016/j.tcs.2019.01.015}, \href
  {https://doi.org/10.1016/J.TCS.2019.01.015}
  {\path{doi:10.1016/J.TCS.2019.01.015}}.

\bibitem{DBLP:conf/tlca/CoquandPT03}
Thierry Coquand, Randy Pollack, and Makoto Takeyama.
\newblock A logical framework with dependently typed records.
\newblock In Martin Hofmann, editor, {\em Typed Lambda Calculi and
  Applications, 6th International Conference, {TLCA} 2003, Valencia, Spain,
  June 10-12, 2003, Proceedings}, volume 2701 of {\em Lecture Notes in Computer
  Science}, pages 105--119. Springer, 2003.
\newblock \href {https://doi.org/10.1007/3-540-44904-3_8}
  {\path{doi:10.1007/3-540-44904-3_8}}.

\bibitem{DBLP:conf/tlca/Courant97}
Judica{\"{e}}l Courant.
\newblock A module calculus for pure type systems.
\newblock In Philippe de~Groote, editor, {\em Typed Lambda Calculi and
  Applications, Third International Conference on Typed Lambda Calculi and
  Applications, {TLCA} '97, Nancy, France, April 2-4, 1997, Proceedings},
  volume 1210 of {\em Lecture Notes in Computer Science}, pages 112--128.
  Springer, 1997.
\newblock \href {https://doi.org/10.1007/3-540-62688-3_32}
  {\path{doi:10.1007/3-540-62688-3_32}}.

\bibitem{DBLP:conf/tphol/Courant02}
Judica{\"{e}}l Courant.
\newblock Explicit universes for the calculus of constructions.
\newblock In Victor Carre{\~{n}}o, C{\'{e}}sar~A. Mu{\~{n}}oz, and
  Sofi{\`{e}}ne Tahar, editors, {\em Theorem Proving in Higher Order Logics,
  15th International Conference, {TPHOLs} 2002, Hampton, {VA}, {USA}, August
  20-23, 2002, Proceedings}, volume 2410 of {\em Lecture Notes in Computer
  Science}, pages 115--130. Springer, 2002.
\newblock \href {https://doi.org/10.1007/3-540-45685-6_9}
  {\path{doi:10.1007/3-540-45685-6_9}}.

\bibitem{DBLP:journals/jfp/Courant07}
Judica{\"{e}}l Courant.
\newblock {MC2} a module calculus for pure type systems.
\newblock {\em J. Funct. Program.}, 17(3):287--352, 2007.
\newblock \href {https://doi.org/10.1017/S0956796806005867}
  {\path{doi:10.1017/S0956796806005867}}.

\bibitem{Daggitt2025}
Matthew~L. Daggitt, Guillaume Allais, James McKinna, Andreas Abel, Nathan van
  Doorn, James Wood, Ulf Norell, Donnacha~Oisín Kidney, Sergei Meshveliani,
  Sandro Stucki, Jacques Carette, Alex Rice, Jason Z.~S. Hu, Li-yao Xia,
  Shu-Hung You, Reed Mullanix, and Wen Kokke.
\newblock The agda standard library: version 2.0.
\newblock {\em Journal of Open Source Software}, 10(116):9241, 2025.
\newblock \href {https://doi.org/10.21105/joss.09241}
  {\path{doi:10.21105/joss.09241}}.

\bibitem{DBLP:conf/types/Danielsson06}
Nils~Anders Danielsson.
\newblock A formalisation of a dependently typed language as an
  inductive-recursive family.
\newblock In Thorsten Altenkirch and Conor McBride, editors, {\em Types for
  Proofs and Programs, International Workshop, {TYPES} 2006, Nottingham, UK,
  April 18-21, 2006, Revised Selected Papers}, Lecture Notes in Computer
  Science, pages 93--109. Springer, 2006.
\newblock \href {https://doi.org/10.1007/978-3-540-74464-1\_7}
  {\path{doi:10.1007/978-3-540-74464-1\_7}}.

\bibitem{DBLP:journals/pacmpl/DanielssonFK26}
Nils~Anders Danielsson, Na{\"{\i}}m~Camille Favier, and Ondrej Kub{\'{a}}nek.
\newblock Normalisation for first-class universe levels.
\newblock {\em Proc. {ACM} Program. Lang.}, 10({POPL}):64--88, 2026.
\newblock \href {https://doi.org/10.1145/3776645} {\path{doi:10.1145/3776645}}.

\bibitem{DBLP:conf/cade/Moura021}
Leonardo de~Moura and Sebastian Ullrich.
\newblock The lean 4 theorem prover and programming language.
\newblock In Andr{\'{e}} Platzer and Geoff Sutcliffe, editors, {\em Automated
  Deduction - {CADE} 28 - 28th International Conference on Automated Deduction,
  Virtual Event, July 12-15, 2021, Proceedings}, Lecture Notes in Computer
  Science, pages 625--635. Springer, 2021.
\newblock \href {https://doi.org/10.1007/978-3-030-79876-5\_37}
  {\path{doi:10.1007/978-3-030-79876-5\_37}}.

\bibitem{DBLP:conf/popl/DreyerCH03}
Derek Dreyer, Karl Crary, and Robert Harper.
\newblock A type system for higher-order modules.
\newblock In Alex Aiken and Greg Morrisett, editors, {\em Conference Record of
  {POPL} 2003: The 30th {SIGPLAN}-{SIGACT} Symposium on Principles of
  Programming Languages, New Orleans, Louisiana, {USA}, January 15-17, 2003},
  pages 236--249. {ACM}, 2003.
\newblock \href {https://doi.org/10.1145/604131.604151}
  {\path{doi:10.1145/604131.604151}}.

\bibitem{DBLP:conf/types/Dybjer95}
Peter Dybjer.
\newblock Internal type theory.
\newblock In Stefano Berardi and Mario Coppo, editors, {\em Types for Proofs
  and Programs, International Workshop TYPES'95, Torino, Italy, June 5-8, 1995,
  Selected Papers}, Lecture Notes in Computer Science, pages 120--134.
  Springer, 1995.
\newblock \href {https://doi.org/10.1007/3-540-61780-9\_66}
  {\path{doi:10.1007/3-540-61780-9\_66}}.

\bibitem{DBLP:journals/jsyml/Dybjer00}
Peter Dybjer.
\newblock A general formulation of simultaneous inductive-recursive definitions
  in type theory.
\newblock {\em J. Symb. Log.}, 65(2):525--549, 2000.
\newblock \href {https://doi.org/10.2307/2586554} {\path{doi:10.2307/2586554}}.

\bibitem{DBLP:conf/tphol/GarillotGMR09}
Fran{\c{c}}ois Garillot, Georges Gonthier, Assia Mahboubi, and Laurence Rideau.
\newblock Packaging mathematical structures.
\newblock In Stefan Berghofer, Tobias Nipkow, Christian Urban, and Makarius
  Wenzel, editors, {\em Theorem Proving in Higher Order Logics, 22nd
  International Conference, {TPHOLs} 2009, Munich, Germany, August 17-20, 2009.
  Proceedings}, volume 5674 of {\em Lecture Notes in Computer Science}, pages
  327--342. Springer, 2009.
\newblock \href {https://doi.org/10.1007/978-3-642-03359-9_23}
  {\path{doi:10.1007/978-3-642-03359-9_23}}.

\bibitem{gratzer_normalization_2022}
Daniel Gratzer.
\newblock Normalization for {Multimodal} {Type} {Theory}.
\newblock In {\em Proceedings of the 37th {Annual} {ACM}/{IEEE} {Symposium} on
  {Logic} in {Computer} {Science}}, {LICS} '22, pages 1--13, New York, NY, USA,
  August 2022. Association for Computing Machinery.
\newblock \href {https://doi.org/10.1145/3531130.3532398}
  {\path{doi:10.1145/3531130.3532398}}.

\bibitem{DBLP:journals/pacmpl/GratzerSB19}
Daniel Gratzer, Jonathan Sterling, and Lars Birkedal.
\newblock Implementing a modal dependent type theory.
\newblock {\em Proc. {ACM} Program. Lang.}, 3({ICFP}):107:1--107:29, 2019.
\newblock \href {https://doi.org/10.1145/3341711} {\path{doi:10.1145/3341711}}.

\bibitem{DBLP:conf/popl/HarperL94}
Robert Harper and Mark Lillibridge.
\newblock A type-theoretic approach to higher-order modules with sharing.
\newblock In Hans{-}Juergen Boehm, Bernard Lang, and Daniel~M. Yellin, editors,
  {\em Conference Record of {POPL}'94: 21st {ACM} {SIGPLAN}-{SIGACT} Symposium
  on Principles of Programming Languages, Portland, Oregon, {USA}, January
  17-21, 1994}, pages 123--137. {ACM} Press, 1994.
\newblock \href {https://doi.org/10.1145/174675.176927}
  {\path{doi:10.1145/174675.176927}}.

\bibitem{DBLP:journals/tcs/HarperP91}
Robert Harper and Robert Pollack.
\newblock Type checking with universes.
\newblock {\em Theor. Comput. Sci.}, 89(1):107--136, 1991.
\newblock \href {https://doi.org/10.1016/0304-3975(90)90108-T}
  {\path{doi:10.1016/0304-3975(90)90108-T}}.

\bibitem{mcttmod}
Jason Z.~S. Hu.
\newblock Mcttmod: A mechanized theory of modularity, December 2026.
\newblock URL: \url{https://zenodo.org/records/25727522}, \href
  {https://doi.org/10.5281/zenodo.25727522}
  {\path{doi:10.5281/zenodo.25727522}}.

\bibitem{DBLP:conf/cpp/HuC21}
Jason Z.~S. Hu and Jacques Carette.
\newblock Formalizing category theory in agda.
\newblock In Catalin Hritcu and Andrei Popescu, editors, {\em {CPP} '21: 10th
  {ACM} {SIGPLAN} International Conference on Certified Programs and Proofs,
  Virtual Event, Denmark, January 17-19, 2021}, pages 327--342. {ACM}, 2021.
\newblock \href {https://doi.org/10.1145/3437992.3439922}
  {\path{doi:10.1145/3437992.3439922}}.

\bibitem{DBLP:journals/jfp/HuJP23}
Jason Z.~S. Hu, Junyoung Jang, and Brigitte Pientka.
\newblock Normalization by evaluation for modal dependent type theory.
\newblock {\em J. Funct. Program.}, 33, 2023.
\newblock URL: \url{https://doi.org/10.1017/s0956796823000060}, \href
  {https://doi.org/10.1017/S0956796823000060}
  {\path{doi:10.1017/S0956796823000060}}.

\bibitem{DBLP:journals/cj/Hughes89}
John Hughes.
\newblock Why functional programming matters.
\newblock {\em Comput. J.}, 32(2):98--107, 1989.
\newblock URL: \url{https://doi.org/10.1093/comjnl/32.2.98}, \href
  {https://doi.org/10.1093/COMJNL/32.2.98} {\path{doi:10.1093/COMJNL/32.2.98}}.

\bibitem{DBLP:journals/pacmpl/0001GHP25}
Junyoung Jang, Antoine Gaulin, Jason Z.~S. Hu, and Brigitte Pientka.
\newblock Mctt: {A} verified kernel for a proof assistant.
\newblock {\em Proc. {ACM} Program. Lang.}, 9({ICFP}):190--221, 2025.
\newblock \href {https://doi.org/10.1145/3747511} {\path{doi:10.1145/3747511}}.

\bibitem{DBLP:journals/pacmpl/JiangHO25}
Shengyi Jiang, Jason Z.~S. Hu, and Bruno~C. d.~S.~Oliveira.
\newblock Normalization by evaluation for non-cumulativity.
\newblock {\em Proc. {ACM} Program. Lang.}, 9({ICFP}):93--127, 2025.
\newblock \href {https://doi.org/10.1145/3747508} {\path{doi:10.1145/3747508}}.

\bibitem{DBLP:journals/tocs/KleinAEMSKH14}
Gerwin Klein, June Andronick, Kevin Elphinstone, Toby~C. Murray, Thomas Sewell,
  Rafal Kolanski, and Gernot Heiser.
\newblock Comprehensive formal verification of an {OS} microkernel.
\newblock {\em {ACM} Trans. Comput. Syst.}, 32(1):2:1--2:70, 2014.
\newblock \href {https://doi.org/10.1145/2560537} {\path{doi:10.1145/2560537}}.

\bibitem{DBLP:conf/csl/Kovacs22}
Andr{\'{a}}s Kov{\'{a}}cs.
\newblock Generalized universe hierarchies and first-class universe levels.
\newblock In {\em 30th EACSL Annual Conference on Computer Science Logic, CSL
  2022, G{\"{o}}ttingen, Germany (Virtual Conference), February 14-19, 2022},
  volume 216 of {\em LIPIcs}, pages 28:1--28:17. Schloss Dagstuhl -
  Leibniz-Zentrum f{\"{u}}r Informatik, 2022.
\newblock \href {https://doi.org/10.4230/LIPICS.CSL.2022.28}
  {\path{doi:10.4230/LIPICS.CSL.2022.28}}.

\bibitem{DBLP:conf/esop/LaurentLM24}
Th{\'{e}}o Laurent, Meven Lennon{-}Bertrand, and Kenji Maillard.
\newblock Definitional functoriality for dependent (sub)types.
\newblock In Stephanie Weirich, editor, {\em Programming Languages and Systems
  - 33rd European Symposium on Programming, {ESOP} 2024, Held as Part of the
  European Joint Conferences on Theory and Practice of Software, {ETAPS} 2024,
  Luxembourg City, Luxembourg, April 6-11, 2024, Proceedings, Part {I}}, volume
  14576 of {\em Lecture Notes in Computer Science}, pages 302--331. Springer,
  2024.
\newblock \href {https://doi.org/10.1007/978-3-031-57262-3\_13}
  {\path{doi:10.1007/978-3-031-57262-3\_13}}.

\bibitem{DBLP:conf/itp/Lennon-Bertrand21}
Meven Lennon-Bertrand.
\newblock Complete bidirectional typing for the calculus of inductive
  constructions.
\newblock In {\em 12th International Conference on Interactive Theorem Proving,
  ITP 2021, Rome, Italy (Virtual Conference), June 29 - July 1, 2021}, volume
  193 of {\em LIPIcs}, pages 24:1--24:19. Schloss Dagstuhl - Leibniz-Zentrum
  f{\"{u}}r Informatik, 2021.
\newblock \href {https://doi.org/10.4230/LIPICS.ITP.2021.24}
  {\path{doi:10.4230/LIPICS.ITP.2021.24}}.

\bibitem{DBLP:conf/popl/Leroy94}
Xavier Leroy.
\newblock Manifest types, modules, and separate compilation.
\newblock In Hans{-}Juergen Boehm, Bernard Lang, and Daniel~M. Yellin, editors,
  {\em Conference Record of {POPL}'94: 21st {ACM} {SIGPLAN}-{SIGACT} Symposium
  on Principles of Programming Languages, Portland, Oregon, {USA}, January
  17-21, 1994}, pages 109--122. {ACM} Press, 1994.
\newblock \href {https://doi.org/10.1145/174675.176926}
  {\path{doi:10.1145/174675.176926}}.

\bibitem{DBLP:conf/popl/Leroy95}
Xavier Leroy.
\newblock Applicative functors and fully transparent higher-order modules.
\newblock In Ron~K. Cytron and Peter Lee, editors, {\em Conference Record of
  {POPL}'95: 22nd {ACM} {SIGPLAN}-{SIGACT} Symposium on Principles of
  Programming Languages, San Francisco, California, {USA}, January 23-25,
  1995}, pages 142--153. {ACM} Press, 1995.
\newblock \href {https://doi.org/10.1145/199448.199476}
  {\path{doi:10.1145/199448.199476}}.

\bibitem{DBLP:journals/pacmpl/LiuCW25}
Yiyun Liu, Jonathan Chan, and Stephanie Weirich.
\newblock Consistency of a dependent calculus of indistinguishability.
\newblock {\em Proc. {ACM} Program. Lang.}, 9({POPL}):183--209, 2025.
\newblock \href {https://doi.org/10.1145/3704843} {\path{doi:10.1145/3704843}}.

\bibitem{DBLP:journals/pacmpl/LiuW26}
Yiyun Liu and Stephanie Weirich.
\newblock Algorithmic conversion with surjective pairing: {A} syntactic and
  untyped approach.
\newblock {\em Proc. {ACM} Program. Lang.}, 10({POPL}):865--894, 2026.
\newblock \href {https://doi.org/10.1145/3776672} {\path{doi:10.1145/3776672}}.

\bibitem{DBLP:conf/types/Luo08}
Zhaohui Luo.
\newblock Manifest fields and module mechanisms in intensional type theory.
\newblock In Stefano Berardi, Ferruccio Damiani, and Ugo de'Liguoro, editors,
  {\em Types for Proofs and Programs, International Conference, {TYPES} 2008,
  Torino, Italy, March 26-29, 2008, Revised Selected Papers}, volume 5497 of
  {\em Lecture Notes in Computer Science}, pages 237--255. Springer, 2008.
\newblock \href {https://doi.org/10.1007/978-3-642-02444-3_15}
  {\path{doi:10.1007/978-3-642-02444-3_15}}.

\bibitem{DBLP:conf/lfp/MacQueen84}
David~B. MacQueen.
\newblock Modules for standard {ML}.
\newblock In Robert~S. Boyer, Edward~S. Schneider, and Guy L.~Steele Jr.,
  editors, {\em Proceedings of the 1984 {ACM} Conference on {LISP} and
  Functional Programming, {LFP} 1984, Austin, Texas, {USA}, August 5-8, 1984},
  pages 198--207. {ACM}, 1984.
\newblock \href {https://doi.org/10.1145/800055.802036}
  {\path{doi:10.1145/800055.802036}}.

\bibitem{DBLP:conf/popl/MacQueen86}
David~B. MacQueen.
\newblock Using dependent types to express modular structure.
\newblock In {\em Conference Record of the Thirteenth Annual {ACM} Symposium on
  Principles of Programming Languages, St. Petersburg Beach, Florida, {USA},
  January 1986}, pages 277--286. {ACM} Press, 1986.
\newblock \href {https://doi.org/10.1145/512644.512670}
  {\path{doi:10.1145/512644.512670}}.

\bibitem{DBLP:conf/itp/MahboubiT13}
Assia Mahboubi and Enrico Tassi.
\newblock Canonical structures for the working coq user.
\newblock In {\em Interactive Theorem Proving - 4th International Conference,
  ITP 2013, Rennes, France, July 22-26, 2013. Proceedings}, volume 7998 of {\em
  Lecture Notes in Computer Science}, pages 19--34. Springer, 2013.
\newblock \href {https://doi.org/10.1007/978-3-642-39634-2_5}
  {\path{doi:10.1007/978-3-642-39634-2_5}}.

\bibitem{assia_mahboubi_2021_4457887}
Assia Mahboubi and Enrico Tassi.
\newblock {\em Mathematical Components}.
\newblock Zenodo, January 2021.
\newblock \href {https://doi.org/10.5281/zenodo.4457887}
  {\path{doi:10.5281/zenodo.4457887}}.

\bibitem{martin-lof_intuitionistic_1975}
Per Martin-L{\"o}f.
\newblock An {Intuitionistic} {Theory} of {Types}: {Predicative} {Part}.
\newblock In H.~E. Rose and J.~C. Shepherdson, editors, {\em Studies in {Logic}
  and the {Foundations} of {Mathematics}}, volume~80 of {\em Logic {Colloquium}
  '73}, pages 73--118. Elsevier, January 1975.
\newblock URL:
  \url{https://www.sciencedirect.com/science/article/pii/S0049237X08719451},
  \href {https://doi.org/10.1016/S0049-237X(08)71945-1}
  {\path{doi:10.1016/S0049-237X(08)71945-1}}.

\bibitem{DBLP:journals/pacmpl/NajmaeiWAN26}
Niyousha Najmaei, Niels van~der Weide, Benedikt Ahrens, and Paige~Randall
  North.
\newblock From semantics to syntax: {A} type theory for comprehension
  categories.
\newblock {\em Proc. {ACM} Program. Lang.}, 10({POPL}):2409--2438, 2026.
\newblock \href {https://doi.org/10.1145/3776725} {\path{doi:10.1145/3776725}}.

\bibitem{norell_towards_2007}
Ulf Norell.
\newblock {\em Towards a practical programming language based on dependent type
  theory}.
\newblock {PhD} {Thesis}, Chalmers University of Technology, 2007.

\bibitem{DBLP:journals/cacm/Parnas72a}
David~Lorge Parnas.
\newblock On the criteria to be used in decomposing systems into modules.
\newblock {\em Commun. {ACM}}, 15(12):1053--1058, 1972.
\newblock \href {https://doi.org/10.1145/361598.361623}
  {\path{doi:10.1145/361598.361623}}.

\bibitem{DBLP:journals/fac/Pollack02}
Robert Pollack.
\newblock Dependently typed records in type theory.
\newblock {\em Formal Aspects Comput.}, 13(3-5):386--402, 2002.
\newblock \href {https://doi.org/10.1007/s001650200018}
  {\path{doi:10.1007/s001650200018}}.

\bibitem{DBLP:journals/pacmpl/PujetT22}
Lo{\"{\i}}c Pujet and Nicolas Tabareau.
\newblock Observational equality: now for good.
\newblock {\em Proc. {ACM} Program. Lang.}, 6({POPL}):1--27, 2022.
\newblock \href {https://doi.org/10.1145/3498693} {\path{doi:10.1145/3498693}}.

\bibitem{DBLP:journals/pacmpl/PujetT23}
Lo{\"{\i}}c Pujet and Nicolas Tabareau.
\newblock Impredicative observational equality.
\newblock {\em Proc. {ACM} Program. Lang.}, 7({POPL}):2171--2196, 2023.
\newblock \href {https://doi.org/10.1145/3571739} {\path{doi:10.1145/3571739}}.

\bibitem{DBLP:conf/esop/PujetT24}
Lo{\"{\i}}c Pujet and Nicolas Tabareau.
\newblock Observational equality meets {CIC}.
\newblock In Stephanie Weirich, editor, {\em Programming Languages and Systems
  - 33rd European Symposium on Programming, {ESOP} 2024, Held as Part of the
  European Joint Conferences on Theory and Practice of Software, {ETAPS} 2024,
  Luxembourg City, Luxembourg, April 6-11, 2024, Proceedings, Part {I}},
  Lecture Notes in Computer Science, pages 275--301. Springer, 2024.
\newblock \href {https://doi.org/10.1007/978-3-031-57262-3\_12}
  {\path{doi:10.1007/978-3-031-57262-3\_12}}.

\bibitem{DBLP:journals/ftpl/RingerPSGT19}
Talia Ringer, Karl Palmskog, Ilya Sergey, Milos Gligoric, and Zachary Tatlock.
\newblock {QED} at large: A survey of engineering of formally verified
  software.
\newblock {\em Found. Trends Program. Lang.}, 5(2-3):102--281, 2019.
\newblock \href {https://doi.org/10.1561/2500000045}
  {\path{doi:10.1561/2500000045}}.

\bibitem{DBLP:journals/jar/SozeauABCFKMTW20}
Matthieu Sozeau, Abhishek Anand, Simon Boulier, Cyril Cohen, Yannick Forster,
  Fabian Kunze, Gregory Malecha, Nicolas Tabareau, and Th{\'{e}}o Winterhalter.
\newblock The metacoq project.
\newblock {\em J. Autom. Reason.}, 64(5):947--999, 2020.
\newblock URL: \url{https://doi.org/10.1007/s10817-019-09540-0}, \href
  {https://doi.org/10.1007/S10817-019-09540-0}
  {\path{doi:10.1007/S10817-019-09540-0}}.

\bibitem{DBLP:journals/pacmpl/SozeauBFTW20}
Matthieu Sozeau, Simon Boulier, Yannick Forster, Nicolas Tabareau, and
  Th{\'{e}}o Winterhalter.
\newblock Coq coq correct! verification of type checking and erasure for coq,
  in coq.
\newblock {\em Proc. {ACM} Program. Lang.}, 4({POPL}):8:1--8:28, 2020.
\newblock \href {https://doi.org/10.1145/3371076} {\path{doi:10.1145/3371076}}.

\bibitem{DBLP:conf/tphol/SozeauO08}
Matthieu Sozeau and Nicolas Oury.
\newblock First-class type classes.
\newblock In {\em Theorem Proving in Higher Order Logics, 21st International
  Conference, TPHOLs 2008, Montreal, Canada, August 18-21, 2008. Proceedings},
  volume 5170 of {\em Lecture Notes in Computer Science}, pages 278--293.
  Springer, 2008.
\newblock \href {https://doi.org/10.1007/978-3-540-71067-7_23}
  {\path{doi:10.1007/978-3-540-71067-7_23}}.

\bibitem{DBLP:conf/itp/SozeauT14}
Matthieu Sozeau and Nicolas Tabareau.
\newblock Universe polymorphism in coq.
\newblock In Gerwin Klein and Ruben Gamboa, editors, {\em Interactive Theorem
  Proving - 5th International Conference, {ITP} 2014, Held as Part of the
  Vienna Summer of Logic, {VSL} 2014, Vienna, Austria, July 14-17, 2014.
  Proceedings}, volume 8558 of {\em Lecture Notes in Computer Science}, pages
  499--514. Springer, 2014.
\newblock \href {https://doi.org/10.1007/978-3-319-08970-6_32}
  {\path{doi:10.1007/978-3-319-08970-6_32}}.

\bibitem{DBLP:journals/mscs/SpittersW11}
Bas Spitters and Eelis van~der Weegen.
\newblock Type classes for mathematics in type theory.
\newblock {\em Math. Struct. Comput. Sci.}, 21(4):795--825, 2011.
\newblock \href {https://doi.org/10.1017/S0960129511000119}
  {\path{doi:10.1017/S0960129511000119}}.

\bibitem{DBLP:conf/lics/SterlingA21}
Jonathan Sterling and Carlo Angiuli.
\newblock Normalization for cubical type theory.
\newblock In {\em 36th Annual {ACM/IEEE} Symposium on Logic in Computer
  Science, {LICS} 2021, Rome, Italy, June 29 - July 2, 2021}, pages 1--15.
  {IEEE}, 2021.
\newblock \href {https://doi.org/10.1109/LICS52264.2021.9470719}
  {\path{doi:10.1109/LICS52264.2021.9470719}}.

\bibitem{agda}
{The Agda Team}.
\newblock Agda 2.8.0, 2025.

\bibitem{DBLP:conf/cpp/X20}
{The mathlib Community}.
\newblock The lean mathematical library.
\newblock In Jasmin Blanchette and Catalin Hritcu, editors, {\em Proceedings of
  the 9th {ACM} {SIGPLAN} International Conference on Certified Programs and
  Proofs, {CPP} 2020, New Orleans, LA, USA, January 20-21, 2020}, pages
  367--381. {ACM}, 2020.
\newblock \href {https://doi.org/10.1145/3372885.3373824}
  {\path{doi:10.1145/3372885.3373824}}.

\bibitem{rocq}
{The Rocq Development Team}.
\newblock The rocq prover, September 2025.
\newblock \href {https://doi.org/10.5281/zenodo.17473943}
  {\path{doi:10.5281/zenodo.17473943}}.

\bibitem{DBLP:journals/corr/abs-1710-03912}
Amin Timany and Matthieu Sozeau.
\newblock Consistency of the predicative calculus of cumulative inductive
  constructions (pcuic).
\newblock {\em CoRR}, abs/1710.03912, 2017.
\newblock URL: \url{https://doi.org/10.48550/arXiv.1710.03912}, \href
  {https://arxiv.org/abs/1710.03912} {\path{arXiv:1710.03912}}, \href
  {https://doi.org/10.48550/ARXIV.1710.03912}
  {\path{doi:10.48550/ARXIV.1710.03912}}.

\bibitem{DBLP:conf/rta/TimanyS18}
Amin Timany and Matthieu Sozeau.
\newblock Cumulative inductive types in coq.
\newblock In {\em 3rd International Conference on Formal Structures for
  Computation and Deduction, FSCD 2018, Oxford, UK, July 9-12, 2018}, volume
  108 of {\em LIPIcs}, pages 29:1--29:16. Schloss Dagstuhl - Leibniz-Zentrum
  f{\"{u}}r Informatik, 2018.
\newblock \href {https://doi.org/10.4230/LIPICS.FSCD.2018.29}
  {\path{doi:10.4230/LIPICS.FSCD.2018.29}}.

\bibitem{DBLP:conf/popl/WadlerB89}
Philip Wadler and Stephen Blott.
\newblock How to make ad-hoc polymorphism less ad-hoc.
\newblock In {\em Conference Record of the Sixteenth Annual {ACM} Symposium on
  Principles of Programming Languages, Austin, Texas, USA, January 11-13,
  1989}, pages 60--76. {ACM} Press, 1989.
\newblock \href {https://doi.org/10.1145/75277.75283}
  {\path{doi:10.1145/75277.75283}}.

\bibitem{DBLP:conf/cpp/WieczorekB18}
Pawel Wieczorek and Dariusz Biernacki.
\newblock A coq formalization of normalization by evaluation for
  martin-l{\"{o}}f type theory.
\newblock In June Andronick and Amy~P. Felty, editors, {\em Proceedings of the
  7th {ACM} {SIGPLAN} International Conference on Certified Programs and
  Proofs, {CPP} 2018, Los Angeles, CA, USA, January 8-9, 2018}, pages 266--279.
  {ACM}, 2018.
\newblock \href {https://doi.org/10.1145/3167091} {\path{doi:10.1145/3167091}}.

\bibitem{DBLP:conf/cpp/WoosWATEA16}
Doug Woos, James~R. Wilcox, Steve Anton, Zachary Tatlock, Michael~D. Ernst, and
  Thomas~E. Anderson.
\newblock Planning for change in a formal verification of the raft consensus
  protocol.
\newblock In Jeremy Avigad and Adam Chlipala, editors, {\em Proceedings of the
  5th {ACM} {SIGPLAN} Conference on Certified Programs and Proofs, Saint
  Petersburg, FL, USA, January 20-22, 2016}, pages 154--165. {ACM}, 2016.
\newblock \href {https://doi.org/10.1145/2854065.2854081}
  {\path{doi:10.1145/2854065.2854081}}.

\end{thebibliography}

\end{document}